\documentclass[10pt,pre,twocolumn,tightenlines,longbibliography,notitlepage,superscriptaddress,nofootinbib]{revtex4-2}
\pdfoutput=1

\usepackage{xcolor}
\usepackage{verbatim}
\usepackage{graphicx}
\usepackage{natbib}
\usepackage{siunitx}
\usepackage{float}
\usepackage{xr}
\usepackage{pifont}
\usepackage{amssymb}
\usepackage[textsize=tiny]{todonotes}
\usepackage{amsmath}
\usepackage{upgreek}
\usepackage{mhchem}
 
\makeatletter
\newcommand*{\addFileDependency}[1]{
  \typeout{(#1)}
  \@addtofilelist{#1}
  \IfFileExists{#1}{}{\typeout{No file #1.}}
}
\makeatother

\newcommand*{\rom}[1]{\uppercase\expandafter{\romannumeral #1\relax}}

\begin{document}
\title{Equilibrium and Kinetics of DNA Origami Self-Association  Measured by Gel Electrophoresis}

\author{Rupam Saha}
\affiliation{Martin A. Fisher School of Physics, Brandeis University, Waltham, Massachusetts 02453, USA}
\author{Wei-Shao Wei}
\affiliation{Martin A. Fisher School of Physics, Brandeis University, Waltham, Massachusetts 02453, USA}
\author{Hope Zhou}
\affiliation{Martin A. Fisher School of Physics, Brandeis University, Waltham, Massachusetts 02453, USA}
\author{Michael M. Norton}
\affiliation{Martin A. Fisher School of Physics, Brandeis University, Waltham, Massachusetts 02453, USA}
\author{Seth Fraden}
\email{fraden@brandeis.edu}
\affiliation{Martin A. Fisher School of Physics, Brandeis University, Waltham, Massachusetts 02453, USA}

\begin{abstract}

We investigate the equilibrium and kinetic parameters governing the self-association of DNA origami building blocks inside agarose gel using temperature-controlled, load-and-run electrophoresis. By analyzing the time evolution of monomer and dimer band intensity profiles, we extract the binding free energy ($\Delta G_a^0$), forward ($k_f$), and reverse ($k_r$) rate constants inside the gel using a reaction-diffusion–advection framework that incorporates reversible monomer-dimer interconversion, diffusion and electrophoretic migration.
The parameters obtained from gel electrophoresis are directly compared with independent measurements taken in the same buffer, but outside the gel, using static light scattering over a temperature range of $26^{\circ}$C - $32^{\circ}$C. We find that the binding free energy extracted from the gel closely agrees with solution-phase measurements, while both the association and dissociation rate constants are reduced by more than an order of magnitude in the gel. In both environments, the dissociation rate increases with temperature, whereas the association rate exhibits a comparatively weak temperature dependence.  These results demonstrate that for the DNA origami system studied here, gel electrophoresis provides a quantitative and accessible platform for determining equilibrium thermodynamics in solution while simultaneously enabling the measurement of kinetic parameters in confined, porous environments. 


\end{abstract}

\maketitle
\section{Introduction}
The engineering of designed self-assembled nanobiomaterials, including de novo protein assemblies~\cite{wang2026novo, lee2026design, shen2018novo} and DNA origami architectures~\cite{rothemund2006folding, douglas2009self, sigl2021programmable, hayakawa2022geometrically, saha2025modular, wei2025economical, price2025toroids}, requires quantitative control over the thermodynamics and kinetics of intermolecular association. Most experimental methods either measure equilibrium properties under well-defined solution conditions or probe kinetics through controlled nonequilibrium perturbations. Equilibrium solution methods such as static light scattering~\cite{Some2013LightScatteringBiomolecularInteractions,AttriMinton2005CompositionGradientSLS, wei2024hierarchical} and analytical ultracentrifugation\cite{Schuck2013AUC} are widely used to quantify binding thermodynamics, while complementary nonequilibrium approaches, including chromatographic methods, probe binding, transport, and relaxation under flow or perturbation conditions~\cite{beeckmans1999chromatographic,hage1997recent}.

Gel electrophoresis separates molecular species by electrophoretic mobility, enabling resolution by size, charge, and conformation. Beyond its traditional qualitative use, electrophoretic mobility shift assays have long been used to measure equilibrium and kinetic parameters for reversible biomolecular association, including protein--DNA binding and macromolecular self-association\cite{fried1981equilibria,fried1989measurement,gerstle1993measurement, fried1998electrophoretic, hellman2007electrophoretic, jarmoskaite2020measure, seo2019label,lee2024simple}. In conventional analyses, the gel is often treated as a passive readout of a pre-equilibrated bulk solution. This interpretation is most reliable when association and dissociation are sufficiently slow that the species distribution remains effectively unchanged during loading and migration. Gel electrophoresis has also been used to infer monomer--dimer equilibrium constants from resolved band intensities. When monomer and dimer remain distinguishable during migration and their apparent populations vary smoothly at short times, load-and-run measurements can recover the composition at gel entry by extrapolation to zero electrophoresis time\cite{shubsda1999}.

Our system lies outside the regime assumed by these existing band-area methods. The DNA origami monomer--dimer mixture equilibrates rapidly in the loading well, and although both association and dissociation slow markedly after the sample enters the agarose matrix, the in-gel reaction remains significant on the electrophoretic timescale. Thus, the composition established in the well is not frozen during migration, while the evolving monomer and dimer contributions cannot be resolved over a sufficiently short time interval for reliable zero-time extrapolation. We therefore analyze the complete time-dependent concentration profiles using a coupled reaction--diffusion--advection model, rather than inferring equilibrium from separated band intensities alone.


Continued interconversion during migration leaves characteristic spatial signatures in the electrophoretic profiles, including asymmetric peaks, shoulders, intensity between the monomer and dimer bands, and, in the fast-exchange limit, a single merged peak\cite{shubsda1999,shunong1991gel,cann1996theory,cann1998theoretical,kleinschmidt1991computer}. These features arise because monomers that associate partway through migration slow down, whereas dimers that dissociate accelerate. Rather than treating these distortions as undesirable artifacts to be avoided, we exploit their evolution as a quantitative record of reaction kinetics within the gel. This approach allows us to determine the in-gel binding free energy and rate constants and to compare them with bulk-solution measurements obtained under matched buffer and temperature conditions.

To enable such measurements, we use ARTGEL, a temperature-regulated electrophoresis platform that provides independent control of gel temperature and electric field while maintaining stable buffer composition and electrode conditions over extended runs\cite{saha2026artgel}. Under these conditions, fluorescence intensity profiles measured at multiple electrophoresis times can be analyzed using a reaction--diffusion--advection model. A detailed description of the instrument design and performance is provided elsewhere\cite{saha2026artgel}.

The competition between reaction and electrophoretic transport can be characterized by the Damk\"ohler number,
\begin{equation}
Da = \frac{k_r L}{v_M}
= \frac{t_{\mathrm{transport}}}{t_{\mathrm{reaction}}},
\label{eq:damkohler_intro}
\end{equation}
where $L/v_M$ is the characteristic migration time and $1/k_r$ is the dissociation time. When $Da \ll 1$, reaction is slow compared with migration, and monomer and dimer separate as nearly noninteracting species. When $Da \gg 1$, rapid interconversion causes the species to migrate with an effectively averaged mobility. The greatest sensitivity to the kinetic parameters occurs in the intermediate, or ``Goldilocks,'' regime, $Da \sim 1$, where reaction and transport compete and the resulting band distortions encode both association and dissociation rates. Our experiments operate in this intermediate regime.

In this work, we measure reversible dimerization of DNA origami building blocks in agarose gels using temperature-controlled load-and-run electrophoresis. We first calibrate transport using nonreactive monomer and permanently bound dimer standards, and then analyze reactive samples in which monomer and dimer populations interconvert during migration. By globally fitting time-resolved electrophoretic profiles, we extract the in-gel binding free energy, association rate constant, and dissociation rate constant. Comparison with static light-scattering measurements performed under matched buffer and temperature conditions shows that the equilibrium free energy is preserved, while both forward and reverse rates are strongly suppressed in the gel, isolating the effects of confinement on reaction kinetics.

\begin{figure*}[th!]
 \centering
 \includegraphics[width=\textwidth]{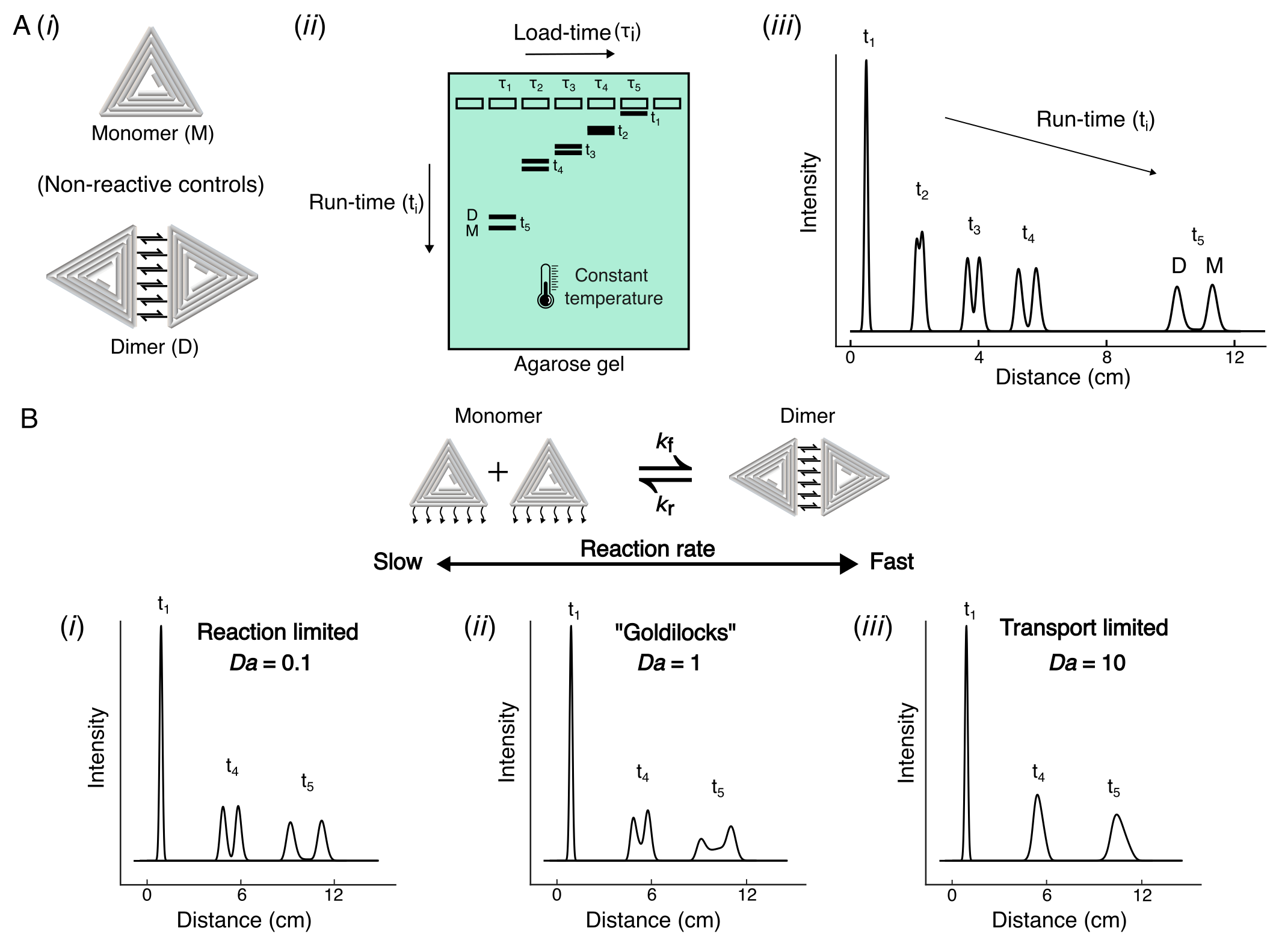}
 \caption{ \textbf{Schematic of the analysis of kinetics of DNA origami dimerization in agarose gel.} 
A(\emph{i})  Schematic of DNA origami monomer and  dimer non-reactive standards. A(\emph{ii})  Schematic of a scanned gel after load-and-run electrophoresis at constant temperature with sequential running times ($t_{1}$ to $t_{5}$) of monomer and dimer standards. The electrophoresis load time for each lane is indicated with $\tau_{i}$. A(\emph{iii})   The intensity profiles of all five lanes are plotted on the same graph. The profiles show spatial separation of non-reactive monomer and dimer bands at late times. (B) Load-and-run intensity profiles plotted on the same graph. The samples contain a single reactive monomer species that dimerizes in situ. Representative intensity profiles for different run times, $t_1$, $t_4$ and $t_5$, for samples with Damköhler numbers $Da = 0.1, 1~ \text{and} ~10$ and $k_r = 10^{-6}, 10^{-5}$, and $10^{-4}$~s$^{-1}$, respectively. The monomer fraction at the earliest measured or shortest run profile ($t_1$) is 50\% for all three cases. 
}
 \label{fig:1}
\end{figure*}
\section{Theory}

We study the reversible self-association of DNA origami monomers inside an agarose gel. Two identical monomers, $M$, bearing complementary sticky-end interactions reversibly associate to form a dimer, $D$:
\begin{equation}
2M \rightleftharpoons D .
\label{eq:dimerization_reaction}
\end{equation}

During electrophoresis, three coupled processes occur simultaneously in the gel: velocity dependent \emph{diffusion}, electrophoretic \emph{advection}, and \emph{reaction} caused by monomer and dimer chemical interconversion. Because the monomer and dimer have different electrophoretic mobilities, they migrate at different velocities. At the same time, monomer association and dimer dissociation occur during migration, so the evolving band shapes reflect the coupled effects of transport and reaction.

Let $\rho_M(x,t)$ and $\rho_D(x,t)$ denote the local molar concentrations of monomer and dimer, respectively. We describe their evolution using a one-dimensional diffusion--advection--reaction model:
\begin{align}
\frac{\partial \rho_M}{\partial t}
&=
D_M \frac{\partial^2 \rho_M}{\partial x^2}
-
v_M \frac{\partial \rho_M}{\partial x}
-
2 k_f \rho_M^2
+
2 k_r \rho_D ,
\label{eq:monomer_pde}
\\[1ex]
\frac{\partial \rho_D}{\partial t}
&=
D_D \frac{\partial^2 \rho_D}{\partial x^2}
-
v_D \frac{\partial \rho_D}{\partial x}
+
k_f \rho_M^2
-
k_r \rho_D .
\label{eq:dimer_pde}
\end{align}

Here $D_M$ and $D_D$ are the effective velocity-dependent diffusion coefficients of monomer and dimer in the gel, $v_M$ and $v_D$ are their electrophoretic drift velocities, and $k_f$ and $k_r$ are the forward association and reverse dissociation rate constants, respectively. The local reaction rate is defined by
\begin{equation}
\frac{d\rho_D}{dt}
=
k_f \rho_M^2
-
k_r \rho_D .
\label{eq:local_reaction_rate}
\end{equation}

With this convention, $k_f$ has units of $\mathrm{M}^{-1}\mathrm{s}^{-1}$, and $k_r$ has units of $\mathrm{s}^{-1}$. The factors of $2$ in Eq.~\eqref{eq:monomer_pde} arise because each dimerization event consumes two monomers, while each dissociation event produces two monomers.

At local chemical equilibrium, the net reaction rate vanishes:
\begin{equation}
0
=
k_f \rho_M^2
-
k_r \rho_D .
\label{eq:local_equilibrium}
\end{equation}

Therefore,
\begin{equation}
\frac{\rho_D}{\rho_M^2}
=
\frac{k_f}{k_r}
\equiv K_a ,
\label{eq:association_constant}
\end{equation}
where $K_a$ is the association equilibrium constant. The corresponding standard free energy of association is
\begin{equation}
\frac{\Delta G_a^0}{k_B T}
=
-\ln\!\left(\Gamma K_a\right)
=
-\ln\!\left(
\Gamma \frac{k_f}{k_r}
\right),
\label{eq:association_free_energy}
\end{equation}
where $\Gamma$ is the standard reference concentration, taken to be $1\,\mathrm{M}$. Thus, the equilibrium free energy is controlled by the ratio $k_f/k_r$, while the absolute magnitudes of $k_f$ and $k_r$ determine the relaxation timescale.

The model conserves the total amount of DNA origami subunits in the absence of boundary fluxes. Defining the local total subunit concentration as
\begin{equation}
\rho_{\mathrm{tot}}(x,t)
=
\rho_M(x,t)
+
2\rho_D(x,t),
\label{eq:total_subunit_concentration}
\end{equation}
the reaction terms cancel in the evolution of $\rho_{\mathrm{tot}}$. Reaction redistributes material between monomer and dimer, but does not create or destroy DNA origami subunits. In experiments, all monomers are assumed to carry equal fluorescence, so the observed quantity will be $\rho_{\mathrm{tot}}$.

The initial condition represents the earliest measured profile, obtained after 45 minutes of electrophoresis. For simulations and fitting, the initial monomer and dimer profiles are modeled as localized concentration distributions,
\begin{align}
\rho_M(x,0)
&=
\rho_{M,0}(x),
\label{eq:initial_monomer_profile}
\\[1ex]
\rho_D(x,0)
&=
\rho_{D,0}(x),
\label{eq:initial_dimer_profile}
\end{align}
with total monomer and dimer amounts determined by the sample composition at the earliest measured profile. In practice, the monomer and dimer components of this profile are represented by fitted Gaussian distributions with independently optimized centers and widths. 

The coupled equations describe three limiting regimes. If reaction is slow compared with electrophoretic migration, monomer and dimer migrate as nearly independent species and the band pattern is weakly sensitive to $k_f$ and $k_r$. If reaction is fast compared with migration, monomer and dimer rapidly interconvert and migrate with an effective averaged mobility, again reducing kinetic sensitivity. The most informative regime occurs when reaction and transport occur on comparable timescales. In this intermediate (Goldilocks) regime, association and dissociation during migration generate asymmetric peaks, shoulders, and intensity between the monomer and dimer bands. These features provide the information needed to extract $k_f$, $k_r$, and $\Delta G_a^0$ from time-resolved electrophoretic profiles.




\section{Simulation results}

To establish the sensitivity of the diffusion-transport-reaction framework, we solve the coupled PDEs (equations~\ref{eq:monomer_pde}  and~\ref{eq:dimer_pde}) using realistic parameters obtained from experiments. The electrophoretic velocities of the 50~nm monomer and dimer are set to $12.5 \times 10^{-5}$ cm/s and $11.2\times10^{-5}$ cm/s, respectively. Diffusion coefficients are taken as $10 \times 10^{-8}$ cm$^{2}$/s for both monomer and dimer. These coefficients are consistent with the measurements at 50~V (see transport data in Fig.~\ref{fig:3a} and Table~IV in SI).   The total monomer concentration is set to 9~nM with an initial monomer fraction of 0.5, corresponding to a binding free energy of $-18.4~k_{B}T$.

Figure~\ref{fig:1}A illustrates the corresponding nonreactive load-and-run experiment used to calibrate transport in the absence of chemical interconversion. In Fig.~\ref{fig:1}A(\emph{i}), the two control species are a passivated monomer, which lacks reactive complementary ssDNA strands, and an effectively permanently bound dimer, purified from highly reactive monomers. These standards provide nonreactive reference bands for determining the electrophoretic velocities and effective diffusion coefficients of monomer-sized and dimer-sized DNA origami species. 

Figure~\ref{fig:1}A(\emph{ii}) schematizes the load-and-run gel geometry. Samples are introduced into wells at the top of the gel at different ``load-times'' and migrate downward under the applied electric field for a corresponding ``run-time''. Different lanes correspond to different run-times, denoted $t_i$, with running time increasing from right to left, and loading time, $\tau_i$ increasing in the opposite direction, from left to right. The run times are indexed from shortest to longest, $t_1 < t_2 < \cdots < t_n$, while the load times are indexed chronologically, $\tau_1 < \tau_2 < \cdots < \tau_n$.  
All lanes are imaged at the same final time \(T=\tau_n+t_1\), where \(t_1\) is the run time of the last-loaded sample. The \(i\)th shortest run time corresponds to the sample loaded at \(\tau_{n+1-i}\) and is therefore
\begin{equation}
t_i=T-\tau_{n+1-i}=t_1+\tau_n-\tau_{n+1-i},
\qquad i=1,\ldots,n .
\end{equation}
Thus, the earliest-loaded sample, $\tau_1$, experiences the longest run-time, $t_n$, and migrates farthest, whereas the latest-loaded sample, $\tau_n$,  experiences the shortest run-time, $t_1$, and remains closest to the wells. 

Figure~\ref{fig:1}A(\emph{iii}) shows the resulting one-dimensional intensity profiles for mixtures of the nonreactive monomer and dimer standards at five loading times. At short run-times, the monomer and dimer peaks remain partially overlapped. At longer run-times, the two species separate into approximately Gaussian peaks with negligible intensity between them, as expected for noninterconverting species.

In our simulations, we varied the dissociation rate constant over two orders of magnitude, $k_r = 10^{-6}, 10^{-5}$, and $10^{-4}$~s$^{-1}$. We fixed $\Delta G_a^0 = -18.4~k_{B}T$, a value consistent with experiment. The forward rate constant was then determined by detailed balance, since $\Delta G_a^0$ depends on the ratio $k_{f}/k_{r}$~(eq.~\ref{eq:association_free_energy}).

Using the Damk\"ohler number defined in Eq.~\ref{eq:damkohler_intro} ($Da = {k_r L}/{v_M}$), we quantify the relative importance of reaction and electrophoretic transport under our experimental conditions. Here, $L$ is the characteristic migration length of the gel, $v_M$ is the monomer electrophoretic velocity, and $1/k_r$ is the characteristic dissociation time. 

For the present system we take $L = 12.5$~cm, giving a characteristic transport time 

\begin{align}
t_{\text{transport}} = \frac{L}{v_{M}} = 10^{5} \text{s} \approx 28~\text{hour}
\end{align}

Thus, the three dissociation rates considered correspond to Damköhler numbers, $Da = 0.1, 1, 10$ for $k_r = 10^{-6}, 10^{-5}$, and $10^{-4}$~s$^{-1}$ respectively. These values span regimes where transport dominates, reaction and transport are comparable, and reaction dominates. See SI section~VE for the derivation of Damköhler number. 

Three distinct dynamical regimes therefore emerge:

(i) \textbf{Reaction-Limited Regime ($Da = 0.1$).} When reaction rates  are slow ($k_{r}=10^{-6}$~s$^{-1}$) relative to transport, monomer and dimer distributions behave as non-reactive. Band shapes evolve as Gaussians. They widen but separate over time, eventually leaving little concentration between  two distinct peaks. In this regime, the model shows limited sensitivity to kinetic parameters~(Fig.~\ref{fig:1}B(\emph{i})).

(ii) \textbf{Transport-Limited Regime ($Da = 10$).} When reaction rates are rapid ($k_{r}=10^{-4}$~s$^{-1}$) compared to migration, monomer and dimer quickly interconvert and migrate together with an effective averaged velocity. The monomer and dimers propagate as a single peak, which limits parameter sensitivity~(Fig.~\ref{fig:1}B(\emph{iii})).

(iii) \textbf{Goldilocks Regime ($Da \sim1$).}
Between these extremes ($k_{r}=10^{-5}$~s$^{-1}$), reaction and transport occur on comparable timescales. Peak shoulders develop between the monomer and dimer bands and the spatial profiles evolve asymmetrically over time. In this regime, band distortions are highly sensitive to the kinetic parameters, enabling reliable extraction of the association and dissociation rates from the evolving intensity profiles~(Fig.~\ref{fig:1}B(\emph{ii})).

To assess parameter sensitivity and practical identifiability, we fitted synthetic electrophoretic profiles generated with known parameters across dissociation rates of \(10^{-6}\)–\(10^{-4}\,\mathrm{s}^{-1}\), spanning from reaction-limited regime to transport-limited regime with added Gaussian noise at 1\% and 5\% of each profile’s peak intensity. Ten noise realizations were analyzed for each rate and noise level, allowing all 17 model parameters to vary during fitting. Recovery of the dissociation rate was most precise at intermediate rates (Goldilocks regime), where reaction and transport occur on comparable timescales. More detailed discussion of the results is included in SI Section~VIA. An independent assessment of systematic experimental uncertainties was obtained by fitting the reaction model to nonreactive controls, as described in SI Section~VI~C.
    
\section{Results and discussion}

\subsection{Origami monomers and dimers}

\begin{figure*}[th!]
 \centering
 \includegraphics[width=\textwidth]{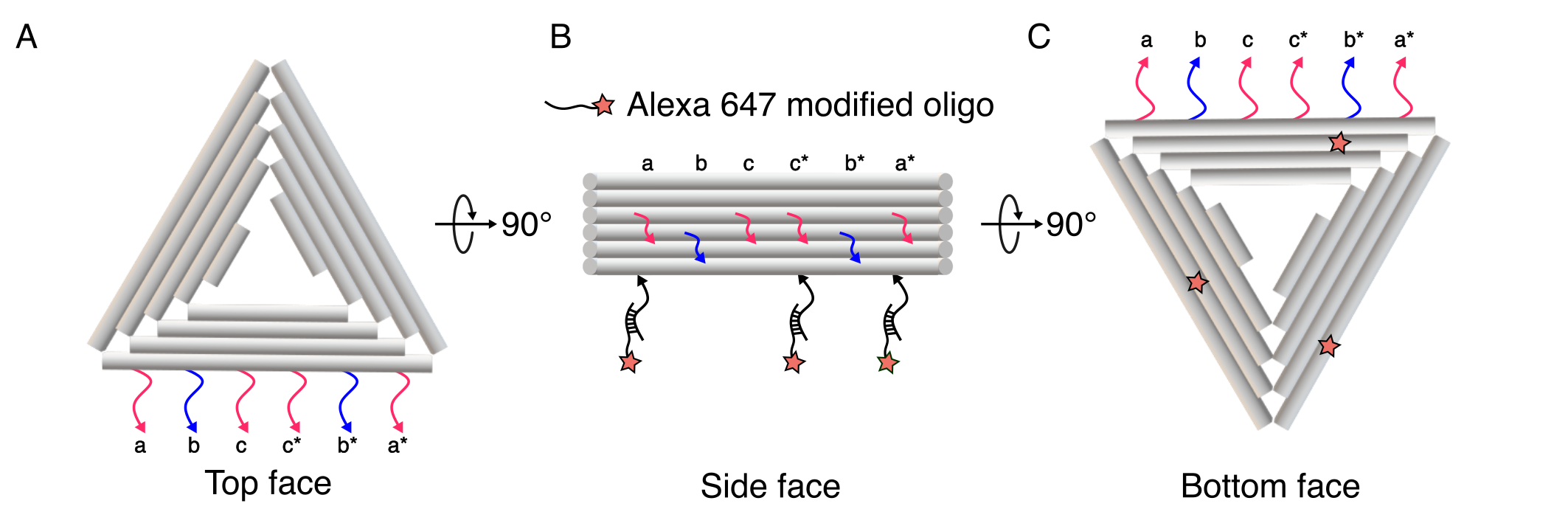}
 \caption{\textbf{Architecture of the DNA origami monomer.}
(A) Top view of the monomer showing six single-stranded overhangs. (B)  Side view highlighting the vertical arrangement of helices. Red overhangs extend from the third helix from the top, while blue overhangs extend from the fourth helix. From the bottom face, additional overhangs oriented toward the 5-prime end hybridize with Alexa647-modified complementary strands. (C) Bottom view indicating the spatial distribution of Alexa647 fluorophores on the monomer. 
}
 \label{fig:2}
\end{figure*}

We use DNA origami in the shape of equilateral triangular prisms as monomeric building blocks, with a characteristic edge length of approximately 50~nm. Multiple ssDNA oligonucleotide overhangs can be extruded from each edge of the triangle to make the structures reactive~\cite{saha2025modular, wei2025economical}. For reference measurements, we use  triangles with no ssDNA overhangs as monomer standards. Since this study focuses solely on dimerization, we activate only one side of the triangle (Fig.~\ref{fig:2}A).

Six single-stranded overhangs are extruded from the activated edge, each oriented with the 3-prime end outward. Each overhang contains two thymine bases to provide some local flexibility, followed by a six-nucleotide binding domain that hybridizes with its complementary sequence. The sequences are designed such that the monomers are self-complementary: domains a, b, and c bind to a*, b*, and c*, respectively. The overhangs are positioned on the middle two layers of the structure—red overhangs from the third helix and blue overhangs from the fourth helix—to promote in-plane bonding (Fig.~\ref{fig:2}B). This design is adapted from previously demonstrated DNA origami assemblies~\cite{Hayakawa2024Mar, videbaek2023economical}.

Monomers with six-nucleotide binding domains undergo reversible dimerization, forming six double-stranded DNA duplexes, each containing six base pairs.  The stability of these dimers depends sensitively on temperature and \ce{MgCl2} concentration. In all experiments, the \ce{MgCl2} concentration is maintained at 20~mM. For calibration, we also design dimer standards containing 12-nucleotide overhangs that hybridize strongly with their complements. These standards remain stably dimerized across the experimental temperature range ($26^{\circ}$C - $32^{\circ}$C) at 20~mM \ce{MgCl2}. See SI section~IA for detailed discussion on the gel purification method of the monomer and dimer standard and the reactive monomer. The calculated free energies for the six and twelve nucleotide bonds are included in the supplement (SI section~IB). 

For fluorescence detection, the monomers are functionalized with Alexa 647–modified oligonucleotides. Although intercalating dyes such as SYBR Safe are commonly used for gel visualization, they gradually dissociate during long electrophoresis runs lasting tens of hours. To ensure stable fluorescence labeling, we introduce three 5-prime-oriented overhangs on the bottom face of the triangle that hybridize with Alexa 647–modified strands through a 15-nucleotide domain. The resulting 15-base-pair duplex provides sufficient stability to prevent dye dissociation under the experimental temperature conditions. See the SI section~IC for detailed discussion on Alexa647 conjugation.

\subsection{`Load-and-run' gel electrophoresis: Standards}

To characterize the electrophoretic transport properties of the DNA origami building blocks, we first perform gel electrophoresis using control samples consisting of only non-reactive monomer and dimer standards (see SI section~ID). The diffusion-advection framework is then applied to the experimental data to determine the diffusion coefficients and electrophoretic velocities of the species.

\begin{figure}[th!]
 \centering
 \includegraphics[width=\linewidth]{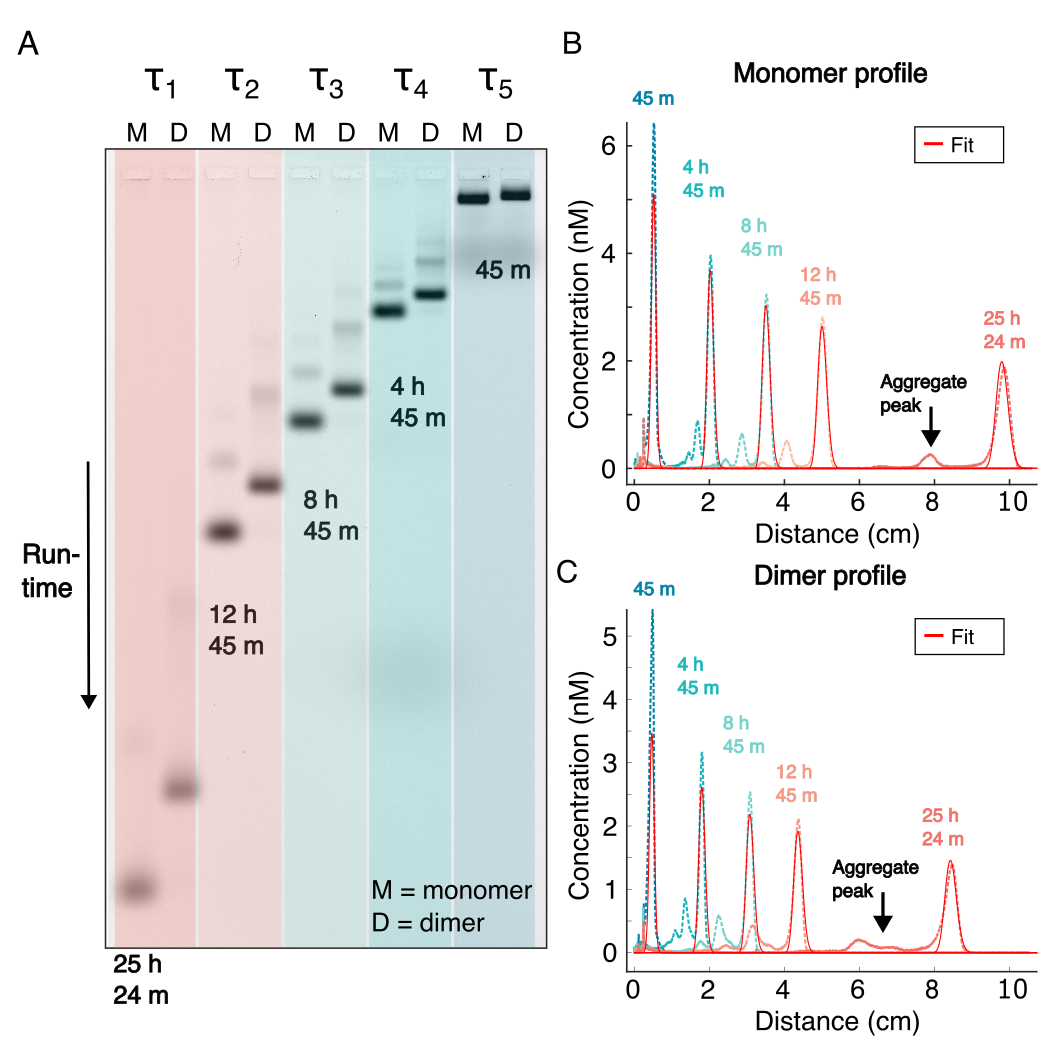}
 \caption{\textbf{Electrophoretic transport properties of DNA origami monomer and dimer standards.}
(A) Scan of a load-and-run agarose gel after approximately 25 hours of electrophoresis (1.5\% agarose, 50~V, $30^{\circ}$C) with non-reactive monomer and dimer standards loaded in adjacent lanes at each load time point. Run times are labeled in each pair of lanes. (B,C) The five concentration profiles (dotted) derived from band intensities are plotted on the same graph for the (B) monomer and (C) dimer. Aggregate peaks are visible. 
}
 \label{fig:3a}
\end{figure}

Figure~\ref{fig:3a}A shows a representative load-and-run electrophoresis experiment with monomer (M) and dimer (D) standards. A 1.5\% agarose gel containing 20~mM \ce{MgCl2} was pre-equilibrated at $30^{\circ}$C (see SI Section~II). The standards were loaded into adjacent pairs of lanes at five successive times, $\tau_1$ through $\tau_5$, with nominal loading intervals of 12~h followed by three 4~h intervals. Electrophoresis was performed at 50~V and a constant temperature of $30^{\circ}$C and terminated 45~min after the final loading. In the experiment shown in Fig.~\ref{fig:3a}A, the run times ranged from 25~h 24~min for the first-loaded samples to 45~min for the last-loaded samples. The actual run times, indicated in the figures, were used in the analysis.

After electrophoresis is completed, the gel is scanned and one-dimensional intensity profiles are extracted from each lane, Fig.~\ref{fig:3a}B. We use a GE Typhoon FLA 9500 scanner because of its high dynamic range, linearity and  uniform spatial gain. These features are necessary for accurate background subtraction and conversion of intensity to concentration profiles, which correspond to $\rho_{\mathrm{tot}}$ (SI section~III). The standards provide a direct calibration of transport in the absence of chemical interconversion (see SI section~IVA). The spatiotemporal evolution of the concentration profiles is well described by the advection-diffusion equation. Under the standard operating condition, used for the reactive experiments, 1.5\% agarose, 20~mM \ce{MgCl2}, 50~V, and $30^{\circ}$C, the fitted velocities are approximately
$v_M = 10.4\times10^{-5}~\mathrm{cm\,s^{-1}}$ and
$v_D = 8.9\times10^{-5}~\mathrm{cm\,s^{-1}}$.
Thus the monomer migrates about 15\% faster than the dimer, providing the spatial separation required to resolve reaction-dependent band distortions in the reactive samples.

The same fits also determine the effective longitudinal broadening of the standards. In the absence of an electric field, diffusion in the gel is substantially slower than in solution: the monomer diffusion coefficient decreases from approximately $1.3\times10^{-7}~\mathrm{cm^2\,s^{-1}}$ in solution to $0.3\times10^{-7}~\mathrm{cm^2\,s^{-1}}$ in the gel, while the dimer decreases from approximately $0.8\times10^{-7}$ to $0.2\times10^{-7}~\mathrm{cm^2\,s^{-1}}$. During electrophoresis, however, the apparent diffusion coefficients extracted from band broadening are larger, reaching approximately $D_M = 1.2\times10^{-7}$ and $D_D = 1.0\times10^{-7}~\mathrm{cm^2\,s^{-1}}$ at 50~V. These finite-field values should therefore be interpreted as effective longitudinal dispersion coefficients rather than purely thermal diffusion constants.

\begin{figure}[th!]
 \centering
 \includegraphics[width=0.95\linewidth]{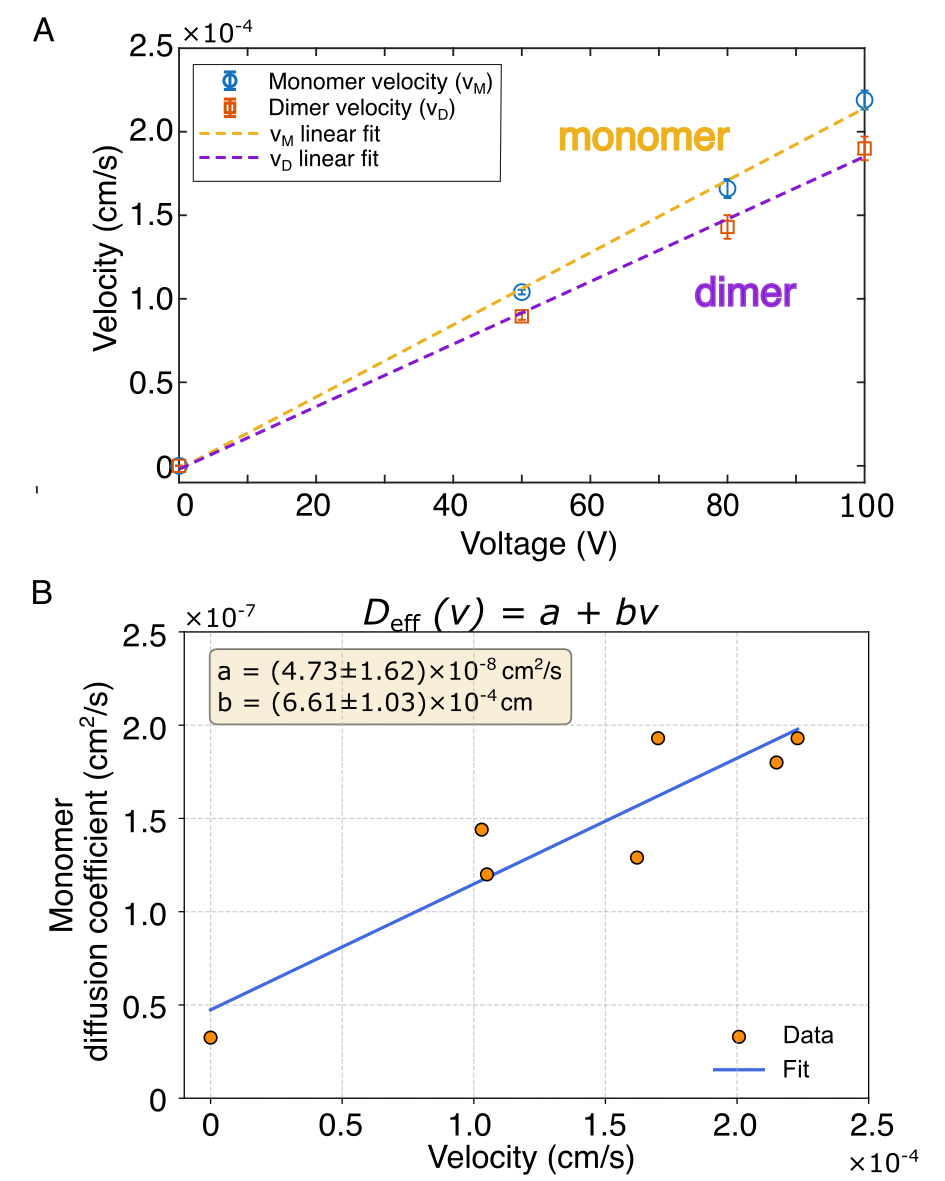}
 \caption{\textbf{Voltage dependence of monomer and dimer standards.} 
(A) Voltage dependence of electrophoretic velocities for monomer and dimer extracted from time-resolved intensity profiles. (B) Diffusion coefficient of the monomer as a function of migration velocity.
}
 \label{fig:3b}
\end{figure}

To determine the origin of this enhancement, we repeated the standards experiment at several voltages. The electrophoretic velocities increase linearly with applied voltage, while the effective diffusion coefficients that characterize band broadening are affine with applied voltage, Fig. \ref{fig:3b}.  The measured broadening can be described empirically as
\[
D_{\mathrm{eff}}(v) = D_0 + \alpha v ,
\]
where $D_0$ represents hindered molecular diffusion in the agarose matrix at zero velocity and the velocity-dependent term represents field-induced longitudinal dispersion through the heterogeneous gel network (SI section~IVB). We interpret the velocity dependent band dispersion in terms of the classical van Deemter theory of chromatography~\cite{giddings1965}, which ascribes dispersion that grows linearly with velocity as arising from molecules moving between streamlines that travel paths of different lengths through the porous medium. The transport parameters measured under the standard 50~V condition are used as the reference values for the subsequent analysis of reactive monomer--dimer samples.

The standard lanes  contain weak secondary bands that migrate more slowly than the primary monomer and dimer peaks, Fig.~\ref{fig:3a}. These features are attributed to nonspecific higher-order assemblies formed during sample preparation or pre-equilibration. Additionally, there are secondary bands that migrate more rapidly than the monomer and dimer peaks, attributed to the fluorescent dye that did not bind to the monomer. Because these species are not included in the model of the monomer--dimer reaction, they are treated as nonreactive side populations and are excluded from the transport calibration and reactive-species normalization using the mass correction procedure described in the Supplement (SI section~VC). Basically, we exclude data from the fit of the reactive monomers and dimers that is slower than the dimer standard and faster than the monomer standard. This constraint greatly improves the fitted monomer and dimer transport and reaction parameters. Additionally, we tested how an unmodeled aggregate component affects the parameter recovery using synthetic datasets. See SI section~VII

\subsection{Temperature dependent analysis of reactive samples} 

\begin{figure*}[th!]
 \centering
 \includegraphics[width=\textwidth]{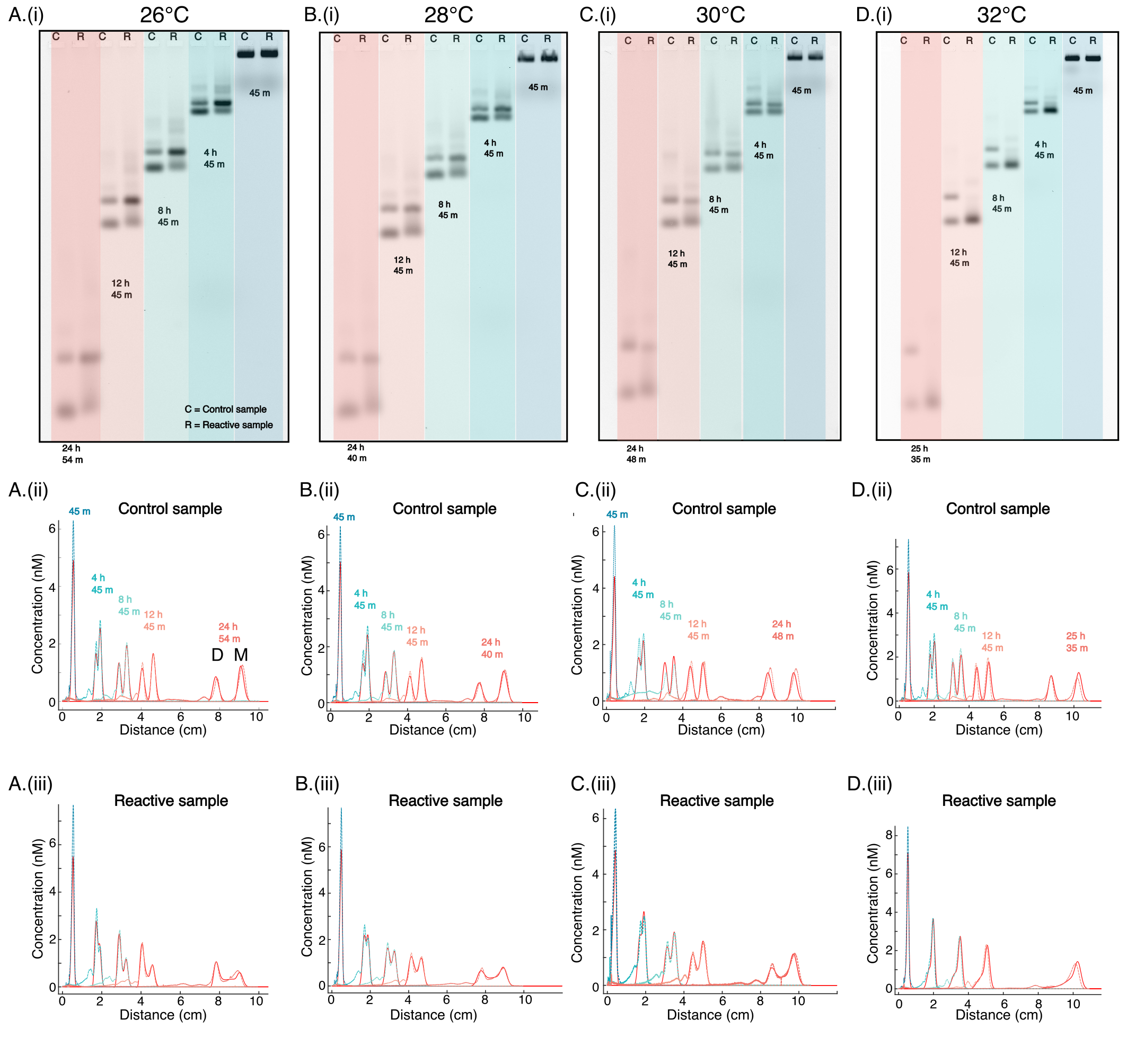}
 \caption{\textbf{Temperature-dependent load-and-run gel electrophoresis of DNA origami reactive samples.}
Control (non-reactive) and reactive samples are loaded in adjacent lanes at each time point. For each temperature—$26^{\circ}$C (A), $28^{\circ}$C (B), $30^{\circ}$C (C), and $32^{\circ}$C (D)—the figure shows: (i) laser-scanned gel micrograph, (ii) concentration profiles of control samples derived from band intensities, and (iii) concentration profiles of reactive samples derived from band intensities. Dotted profiles show the data; solid red profiles show the fits. The evolution of band positions and peak shapes reflects the temperature dependence of dimerization kinetics during electrophoretic migration.
}
 \label{fig:4}
\end{figure*}

We next used temperature-controlled load-and-run electrophoresis to determine the in-gel binding free energy and kinetic rate constants for reversible DNA origami dimerization. For each temperature, we prepared two samples under matched buffer conditions: a control sample containing a mixture of nonreactive monomer and permanently bound dimer standards, and a reactive sample containing monomers bearing six-nucleotide complementary sticky-end domains. All samples were pre-equilibrated at the electrophoresis temperature before loading, as described in the supplement (SI section~ID), so that the loaded reactive sample began from the appropriate monomer--dimer equilibrium state.

These experiments require the gel to remain a controlled reaction environment for more than 24~h. We therefore performed the measurements using ARTGEL, a temperature-regulated electrophoresis platform that provides independent control of gel temperature and electric field~\cite{saha2026artgel}. Briefly, ARTGEL combines a heated circulating buffer reservoir, thermoelectric regulation of the gel under proportional--integral feedback, and automated electrode wiping to suppress \ce{Mg(OH)2} deposition and stabilize the current during long high-salt runs. This combination is essential because reaction rates and binding equilibria are temperature sensitive, while the drift velocities used in the transport model depend directly on the electric field. More details on temperature-controlled load-and-run gel electrophoresis method can be found in SI section~II. 

Figure~\ref{fig:4} shows temperature-dependent load-and-run electrophoresis measurements from $26^{\circ}$C to $32^{\circ}$C. In each panel, the control lanes define the nonreactive monomer and dimer mobilities, whereas the reactive lanes report monomer--dimer interconversion during migration. As temperature increases, the reactive profiles shift systematically toward the monomer position, demonstrating that dimerization becomes thermodynamically less favorable. At long run times, the reactive profiles are not simply a linear combination of the control monomer and dimer peaks. Instead, they exhibit shoulders and skewed intensity between the monomer and dimer positions. These distortions are the direct signature of ongoing association and dissociation during electrophoresis: monomers that associate during migration slow down, while dimers that dissociate accelerate. The experiment is therefore in the intermediate regime, $Da \sim1$, where reaction and transport occur on comparable timescales, making the band shapes sensitive to both $k_f$ and $k_r$.

We globally fitted the reactive intensity profiles using the reaction--diffusion--advection model described above. At each temperature, the intensity profile from the lane run for 45 minutes served as the initial condition (\(t=0\)). The four subsequent profiles were fitted at elapsed times of 240, 480, 720, and approximately 1440 minutes relative to that initial profile. The transport parameters including the finite-field diffusion coefficients  and the monomer and dimer drift velocities were constrained by the adjacent control lanes. The independent reaction parameters were the monomer fraction at the first measured profile, $\alpha$, and the reverse rate constant, $k_r$. 
In the fit, we impose
\[
K_a=\frac{[D]_0}{[M]_0^2}=\frac{k_f}{k_r},
\]
where \([M]_0\) and \([D]_0\) are the monomer and dimer concentrations inferred from the 45-minute lane. This constraint assumes that the inferred composition is sufficiently close to equilibrium for the same rate ratio that governs the subsequent in-gel evolution. The fitted monomer fraction \(\alpha\) determines the initial composition and hence \(K_a\), which fixes \(k_f=K_a k_r\).

The fitted dissociation times, \(1/k_r\), range from approximately 8 to 52 h. The 45-minute run is short on this timescale, making it plausible that the initially equilibrated sample composition in the solution changed negligibly before the first measured profile.

\begin{table}[h!]
\centering
\caption{Temperature-dependent thermodynamic and kinetic parameters estimated from reactive load-and-run gel electrophoresis in 1.5\% agarose at 50~V in 20~mM \ce{MgCl2}. Two independent gel experiments
were performed at each temperature. The intensity profiles from each
experiment were refitted three times, each time using an independent realization of multiplicative Gaussian noise. Values are reported as the mean $\pm$ standard deviation across the six fits per
temperature. This spread reflects both differences between the two experiments and sensitivity to the imposed profile noise. The forward and reverse rate constants follow the reaction convention in
Eqs.~\ref{eq:monomer_pde}--\ref{eq:dimer_pde}.}
\label{tab:temperature_gel_fit}
\begin{tabular}{cccc}
\hline
Temperature & $\Delta G_a^0$ & $k_f$ & $k_r$ \\
($^{\circ}$C) & ($k_BT$) & ($10^{3}\,\mathrm{M^{-1}\,s^{-1}}$) & ($10^{-6}\,\mathrm{s^{-1}}$) \\
\hline
26 & $-19.6 \pm 0.2$ & $(1.8 \pm 0.98)$ & $5.3 \pm 1.7$ \\
28 & $-19.4 \pm 0.2$ & $(2.8 \pm 1.0)$ & $10 \pm 2.5$ \\
30 & $-18.4 \pm 0.4$ & $(1.3 \pm 0.83)$ & $11 \pm 2.9$ \\
32 & $-17.6 \pm 0.2$ & $(1.5 \pm 0.18)$ & $33 \pm 4.0$ \\
\hline
\end{tabular}
\end{table}



Between $26^{\circ}$C and $32^{\circ}$C, the standard association free energy increases from $-19.6\,k_BT$ to $-17.6\,k_BT$, corresponding to a weakening of the interaction by $2\,k_BT$ (Table~\ref{tab:temperature_gel_fit}). This trend is also evident in Fig.~\ref{fig:4}, where increasing temperature produces stronger monomer bands and weaker dimer bands in the reactive lanes.

Over the same temperature range, the reverse rate constant $k_r$ increases approximately sixfold, from $5.3\times10^{-6}$ to $3.3\times10^{-5}~\mathrm{s^{-1}}$, whereas the forward rate constant $k_f$ decreases by only a factor of 1.2, from $1.8\times10^{3}$ to $1.5\times10^{3}~\mathrm{M^{-1}s^{-1}}$ (Table~\ref{tab:temperature_gel_fit}). Within experimental uncertainty, $k_f$ exhibits no systematic temperature dependence. Thus, the weakening of dimerization with increasing temperature arises predominantly from an increase in the dissociation rate.


The same fitted parameters are compared with solution-phase light-scattering measurements in Fig.~\ref{fig:6}, enabling separation of two effects: the temperature dependence of dissociation intrinsic to the sticky-end-mediated dimerization reaction, and the overall kinetic slowdown imposed by the agarose gel environment.

\subsection{Static Light Scattering}

To independently determine the thermodynamic and kinetic parameters of DNA origami dimerization, we perform static light scattering measurements on the DNA origami samples and compare the results with those obtained from gel electrophoresis. DNA origami sample preparation method is discussed in detail in SI section~IE. A key advantage of light scattering is that the reaction is monitored \emph{in situ} in solution, allowing the association and dissociation dynamics to be followed in real time under the same conditions used for assembling higher-order DNA origami structures.

\begin{figure}[th!]
 \centering
 \includegraphics[width=\linewidth]{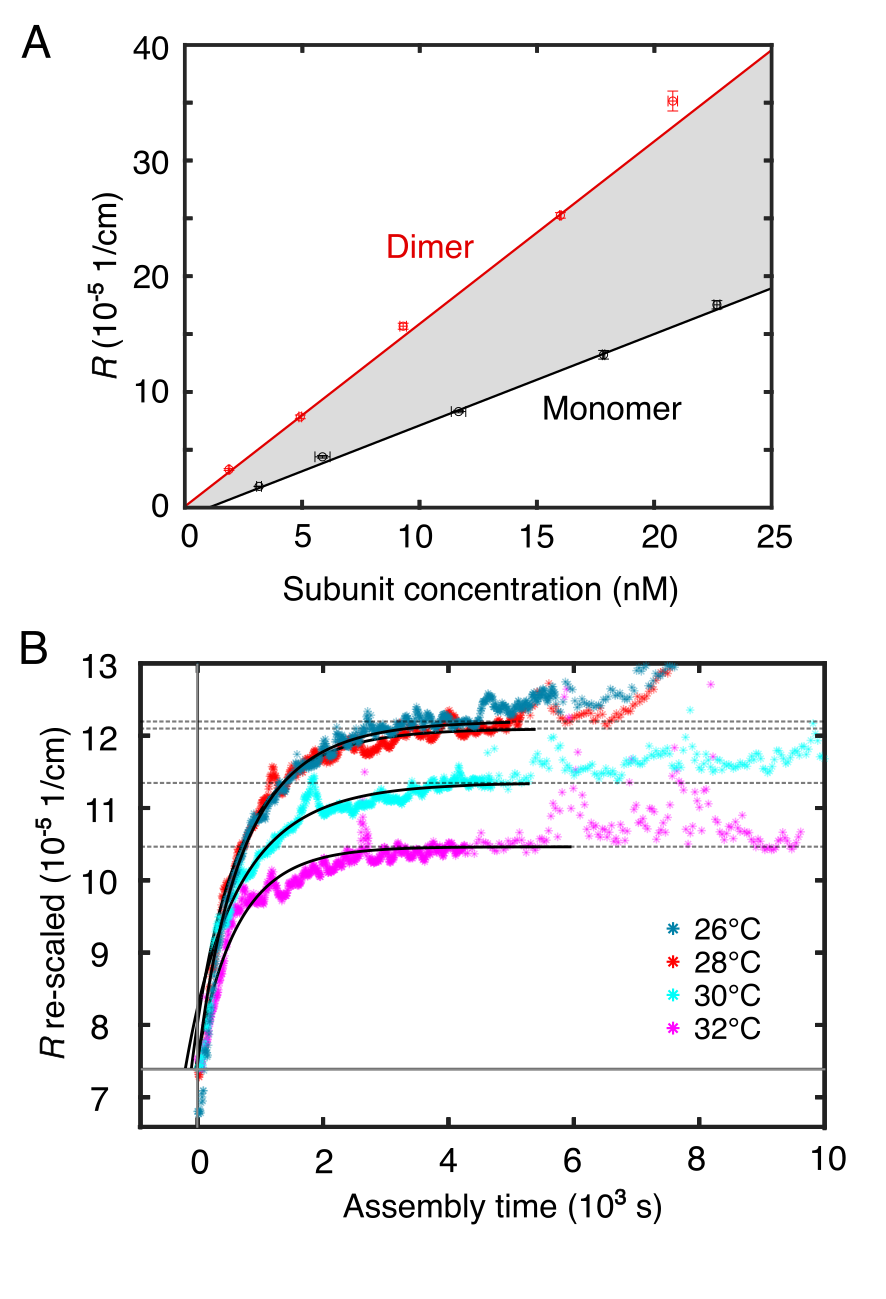}
 \caption{\textbf{Light scattering analysis of DNA origami dimerization kinetics.}
(A) Rayleigh ratio ($R$) as a function of concentration for monomer and dimer standards, establishing calibration of scattering intensity with molecular state. 
(B) Time-dependent corrected Rayleigh ratio for reactive samples measured at temperatures ranging from $26^{\circ}$C to $32^{\circ}$C, showing the temperature dependence of assembly kinetics.
}
 \label{fig:5}
\end{figure}

To determine the standard Gibbs free energy of association $\Delta G_{a}^{0}$, we first calibrate the scattering intensity as a function of mass concentration using the same monomer and dimer standards used in electrophoresis, Fig.~\ref{fig:5}. The Rayleigh approximation provides an estimate of what scattering signal to expect from solutions of equal mass concentrations. A solution containing 100\% dimers produces approximately twice the scattered intensity of a solution containing 100\% monomers because one dimer scatters four times that of a monomer, but there are half as many dimers as monomers. The measured scattering roughly follows the Rayleigh expectation, but we use the measured calibration curve to calculate the equilibrium monomer and dimer fractions from reactive samples. We then apply the law of mass action to determine $\Delta G_{a}^{0}$. The analysis of light scattering data is discussed in detail in SI section~VIII.

Because the DNA origami dimerization reaction is strongly temperature dependent, the samples are first heated to $40^{\circ}$C, a temperature at which the light-scattering signal decreased to near the monomer standard. Furthermore, increasing the temperature past $40^{\circ}$C did not decrease the intensity, so we concluded that the sample was fully monomeric at $40^{\circ}$C. After the system reaches the monomeric state, the sample is rapidly quenched to the desired experimental temperature and allowed to re-equilibrate. During this relaxation process, the time-dependent scattered intensity is recorded continuously. The temporal evolution of the signal provides information about the association and dissociation kinetics, while the final equilibrium intensity can be used to determine the binding free energy.

The light scattering experiments are performed at a monomer concentration of 10~nM and over the same temperature range ($26^{\circ}$C--$32^{\circ}$C) as used in the gel electrophoresis measurements. Using the calibration curve, the measured scattering intensities are converted to the Rayleigh ratio ($R$), and the time evolution of $R$ is analyzed to determine the equilibrium and kinetic parameters. From this analysis, the binding free energy is found to vary from approximately $-17\,k_{B}T$ to $-19\,k_{B}T$ over the investigated temperature range. The association rate constant is on the order of $k_f\sim3\times10^{4}\,\mathrm{M^{-1}\,s^{-1}}$, while the dissociation rate constant is $k_r\sim4\times10^{-4}\,\mathrm{s^{-1}}$. 

\subsection{Comparison of Gel Electrophoresis and Light Scattering Measurements}

Static light scattering and load-and-run gel electrophoresis provide complementary measurements of the same reversible DNA-origami dimerization reaction. Light scattering measures the reaction in bulk solution, without spatial confinement or electrophoretic transport. Gel electrophoresis measures the reaction inside an agarose matrix while monomer and dimer are simultaneously migrating, dispersing, associating, and dissociating. The agreement between the two measurements of the binding free energy is therefore the central thermodynamic result of the comparison.

For the reaction
\[
2M \rightleftharpoons D,
\]
the standard association free energy is
\[
\Delta G_a^0 = \mu_D^0 - 2\mu_M^0 .
\]
To compare solution and gel measurements, it is useful to separate the chemical potential of each species into a solution contribution and a gel-induced contribution,
\[
\mu_{i,\mathrm{gel}}^0
=
\mu_{i,\mathrm{sol}}^0
+
\Delta \mu_{i,\mathrm{gel}}^0 ,
\]
where
\[
\Delta \mu_{i,\mathrm{gel}}^0
\equiv
\mu_{i,\mathrm{gel}}^0-\mu_{i,\mathrm{sol}}^0
\]
is the change in standard chemical potential caused by transferring species \(i\) from bulk solution into the agarose gel. This term includes steric exclusion from the gel pores, nonspecific interactions with the agarose matrix, electrostatic or ionic-environment changes, and any mechanical strain imposed by confinement.

The difference between the association free energy measured in the gel and in solution is therefore
\[
\begin{aligned}
\Delta \Delta G_a^0
&=
\Delta G_{a,\mathrm{gel}}^0
-
\Delta G_{a,\mathrm{sol}}^0  \\
&=
\Delta \mu_{D,\mathrm{gel}}^0
-
2\Delta \mu_{M,\mathrm{gel}}^0 .
\end{aligned}
\]
Thus, the binding free energy is preserved when the gel-induced free-energy cost of placing one dimer in the agarose matrix is approximately equal to the cost of placing two monomers in the same matrix,
\[
\Delta \mu_{D,\mathrm{gel}}^0
\approx
2\Delta \mu_{M,\mathrm{gel}}^0 .
\]
 This cancellation is expected when the gel acts primarily as an inert porous medium, with pores large compared with the origami, weak nonspecific interactions with agarose, and a local ionic environment that does not alter sticky-end hybridization.  We expect the pore size to be large compared to the dimers, as the same gels allow the transport of icosahedra (T=1) and even larger capsids (T=4)~\cite{sigl2021programmable}. In contrast, the measured association free energy would shift if the gel preferentially partitions monomer or dimer, sterically excludes the dimer more strongly than two monomers, adsorbs one species more strongly than the other, or mechanically strains the bound state. An estimate of configurational penalties in origami dimerization is reported in SI section~IXB.

\begin{figure*}[th!]
 \centering
 \includegraphics[width=\textwidth]{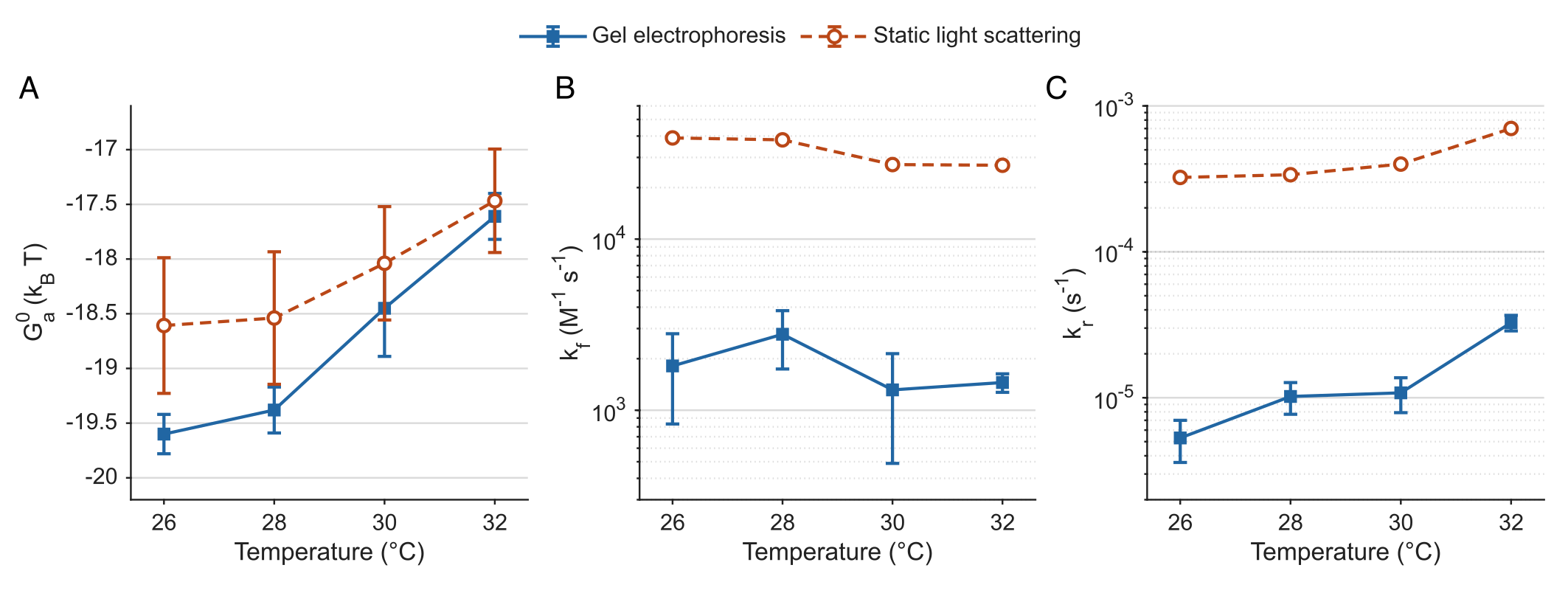}
\caption{
\textbf{Comparison of kinetic and thermodynamic parameters obtained from gel electrophoresis and static light scattering.}
Temperature dependence of (A) binding free energy, (B) association rate constant ($k_{\mathrm{f}}$), and (C) dissociation rate constant ($k_{\mathrm{r}}$). Parameters extracted from gel electrophoresis are shown in blue, and those obtained from static light scattering are shown in red. Gel electrophoresis error bars show standard deviations across the six fits at each temperature (Table~\ref{tab:temperature_gel_fit}). Static light scattering error bars in panel A show propagated standard deviations from plateau signal variability, calibration uncertainty, and concentration uncertainty. The static light scattering rates in panels B and C are point estimates. Their uncertainties were not evaluated.
}
 \label{fig:6}
\end{figure*}

As shown in Fig.~\ref{fig:6}, the binding free energies measured by light scattering and gel electrophoresis agree within $1~k_{\text{B}}T$ over the full temperature range. Both methods show that the magnitude of $\Delta G_a^0$ decreases with increasing temperature. This trend is also visible directly in the gel data in Fig.~\ref{fig:4}, where increasing temperature shifts the reactive profiles toward the monomer position. The agreement of $\Delta G_a^0$ indicates that, for this DNA-origami system, the agarose gel does not appreciably change the relative free energy of the dimer and two monomers.

The kinetic comparison is qualitatively different. The solution-phase measurements give rates of order $k_f\sim 10^4~\mathrm{M^{-1}s^{-1}}$ and $k_r\sim 10^{-4}$--$10^{-3}~\mathrm{s^{-1}}$, whereas the gel measurements give $k_f\sim 10^3~\mathrm{M^{-1}s^{-1}}$ and $k_r\sim 10^{-5}~\mathrm{s^{-1}}$. Thus, both association and dissociation are slowed by more than an order of magnitude in the gel, even though their ratio---and therefore $\Delta G_a^0$---is approximately unchanged. The gel therefore changes the kinetic pathways connecting monomer and dimer more strongly than it changes the relative stability of the two states.

The reduction in $k_f$ in the gel compared to the solution cannot be explained by hindered translational diffusion alone. The zero-field diffusion coefficient in the gel is reduced relative to solution by only a factor of approximately $3$--$4$, and this zero-field value is the relevant diffusivity for molecular encounters. By contrast, the larger effective diffusion coefficient obtained from electrophoretic band broadening reflects longitudinal dispersion during migration and should not be interpreted as enhanced microscopic encounter diffusion. If association were limited only by translational diffusion, the gel would reduce $k_f$ by only a few-fold. The observed $10$--$20$-fold reduction therefore implies an additional confinement factor of about 0.25, consistent with reduced orientational sampling, restricted pore accessibility, and transient interactions with the agarose matrix.

The reduction in $k_r$ can be understood in the same physical picture. After sticky-end rupture, a dissociated pair inside a pore may remain locally confined long enough to rebind before the monomers fully separate. The measured $k_r$ in the gel is therefore an apparent escape rate from the bound state and its local cage, rather than simply the microscopic sticky-end rupture rate. In this view, agarose confinement suppresses both productive encounters and successful escapes, reducing $k_f$ and $k_r$ while leaving $\Delta G_a^0$ nearly unchanged.

This separation between local hybridization free energy and origami-scale association free energy is already evident in solution. DINAMelt calculations for the six 6-base pairs sticky-end duplexes predict a total hybridization free energy of approximately $-46\,k_BT$ at $30^\circ\mathrm{C}$~\cite{markham2005dinamelt}, whereas the measured origami dimerization free energy is only about $-18\,k_BT$. Thus, most of the chemical hybridization free energy is offset by configurational, geometric, electrostatic, and elastic penalties associated with bringing two large origami objects into edge-to-edge registry. The gel does not measurably change this net association free energy, but it further restricts the pathways for productive encounter and complete dissociation. Together, the light-scattering and gel-electrophoresis measurements show that agarose leaves $\Delta G_a^0$ approximately unchanged while reducing both $k_f$ and $k_r$ by more than an order of magnitude.


\section{Discussion}

Static light scattering and gel electrophoresis provide complementary views of reversible DNA-origami association. Static light scattering monitors the reaction directly in bulk solution and is therefore well suited for measuring solution-phase equilibration and relaxation kinetics. Its limitation is that it is a bulk-averaged measurement and because scattering intensity scales strongly with molecular mass, small amounts of dust, aggregates, or higher-order assemblies can disproportionately affect the signal. A shortcoming of light scattering is that it is exceedingly difficult to estimate and correct for aggregates. In contrast, gel electrophoresis excels at characterizing aggregates. It physically separates molecular populations by electrophoretic mobility, allowing monomers, dimers, and higher-order species to be distinguished in a single experiment. This separation makes gel electrophoresis particularly useful for heterogeneous DNA-origami samples, where the presence of side products is often as important as the mean association state. However, in contrast to light scattering, the gel alters the reaction rates and has the potential to also alter the binding free energy.

The broader significance of the present work is that gel electrophoresis can be used not only as a qualitative assay of assembly state, but as a quantitative measurement of binding free energies and kinetic rate constants. This is possible when the gel is treated as a controlled reaction environment rather than as a kinetically silent readout of a pre-equilibrated solution. In the load-and-run protocol, time-dependent band shapes contain information about both transport and reaction. By calibrating monomer and dimer mobilities with nonreactive standards and fitting the reactive profiles with a reaction--diffusion--advection model, we extract $\Delta G_a^0$, $k_f$, and $k_r$ from spatially resolved electrophoretic data. Because gel electrophoresis is widely available and already used for purification and characterization of DNA nanostructures, this approach provides a practical route to quantitative measurements of reversible self-assembly in systems where specialized bulk methods may be difficult to apply~\cite{saha2025modular,wei2025economical}.

The comparison with light scattering establishes the main physical result. For the DNA origami system studied here, the gel-derived standard association free energy agrees with the independent bulk-solution estimate from static light scattering within approximately \(1\,k_\mathrm{B}T\) over 26–32 °C (Fig. 7A). The gel estimate assumes that the monomer–dimer composition inferred from the first profile, acquired after 45 min of electrophoresis, remains close to the pre-loading solution equilibrium composition and approximates the in-gel equilibrium composition under the run conditions. Under this assumption, the observed agreement is consistent with a small gel-induced shift in association free energy. Both effective rate constants, \(k_f\) and \(k_r\), are reduced by more than an order of magnitude in the gel. The gel therefore changes the kinetic pathway by which equilibrium is reached, rather than the equilibrium free energy itself. This distinction is important for interpreting electrophoretic mobility-shift experiments and related gel-based assays: agreement in equilibrium populations does not imply that the in-gel reaction proceeds with solution-like kinetics.

The observed kinetic slowdown is larger than expected from the reduction in zero-field translational diffusion alone. This suggests that local confinement, restricted orientational sampling, transient matrix interactions, and pore-scale caging all contribute to the apparent in-gel rate constants. In this picture, association is slowed because productive encounters require not only translational contact but also proper alignment of the reactive edges. Dissociation is slowed because, after sticky-end rupture, the two monomers may remain locally confined and rebind before fully escaping from one another. Thus, the fitted rate constants should be interpreted as effective in-gel association and escape rates, not simply as the microscopic sticky-end hybridization and rupture rates.

These results support a general strategy for using electrophoresis to study reversible biomolecular assembly in porous media. The gel-resolved profiles provide information that is inaccessible to bulk-averaged measurements, while comparison with solution methods separates intrinsic association thermodynamics from confinement-modified kinetics. Future work can use this framework to vary pore size (SI section~IXA), field strength, ionic conditions, and DNA-origami geometry systematically, thereby testing how transport, orientational constraints, and local confinement control the kinetics of nanoscale self-assembly.

\begin{acknowledgments}
This work is supported by the Brandeis University Materials Research Science and Engineering Center, which is funded by the National Science Foundation under award number DMR-2011846. We gratefully acknowledge Francisco Mello Jr. for his mechanical and technical expertise and for providing machine-shop support. We acknowledge Amir Moore, Joshua Hall, Akshit Aggarwal, Katsu Nishiyama, Pragya Arora and Quang Tran for the helpful discussions. 
\end{acknowledgments}

\bibliography{main.bib}

\end{document}


\title{Supplemental Information for ``Equilibrium and Kinetics of DNA Origami Self-Association Measured by Gel Electrophoresis''}

\author{Rupam Saha}
\affiliation{Martin A. Fisher School of Physics, Brandeis University, Waltham, Massachusetts 02453, USA}
\author{Wei-Shao Wei}
\affiliation{Martin A. Fisher School of Physics, Brandeis University, Waltham, Massachusetts 02453, USA}
\author{Hope Zhou}
\affiliation{Martin A. Fisher School of Physics, Brandeis University, Waltham, Massachusetts 02453, USA}
\author{Michael M. Norton}
\affiliation{Martin A. Fisher School of Physics, Brandeis University, Waltham, Massachusetts 02453, USA}
\author{Seth Fraden}
\email{fraden@brandeis.edu}
\affiliation{Martin A. Fisher School of Physics, Brandeis University, Waltham, Massachusetts 02453, USA}

\maketitle

\section{DNA origami constructs, standards, and labeling} \label{sec:methods}

\subsection{Origami monomer design, folding, purification, and concentration measurement} 
\begin{figure*}[h!]
 \centering
 \includegraphics[width=\textwidth]{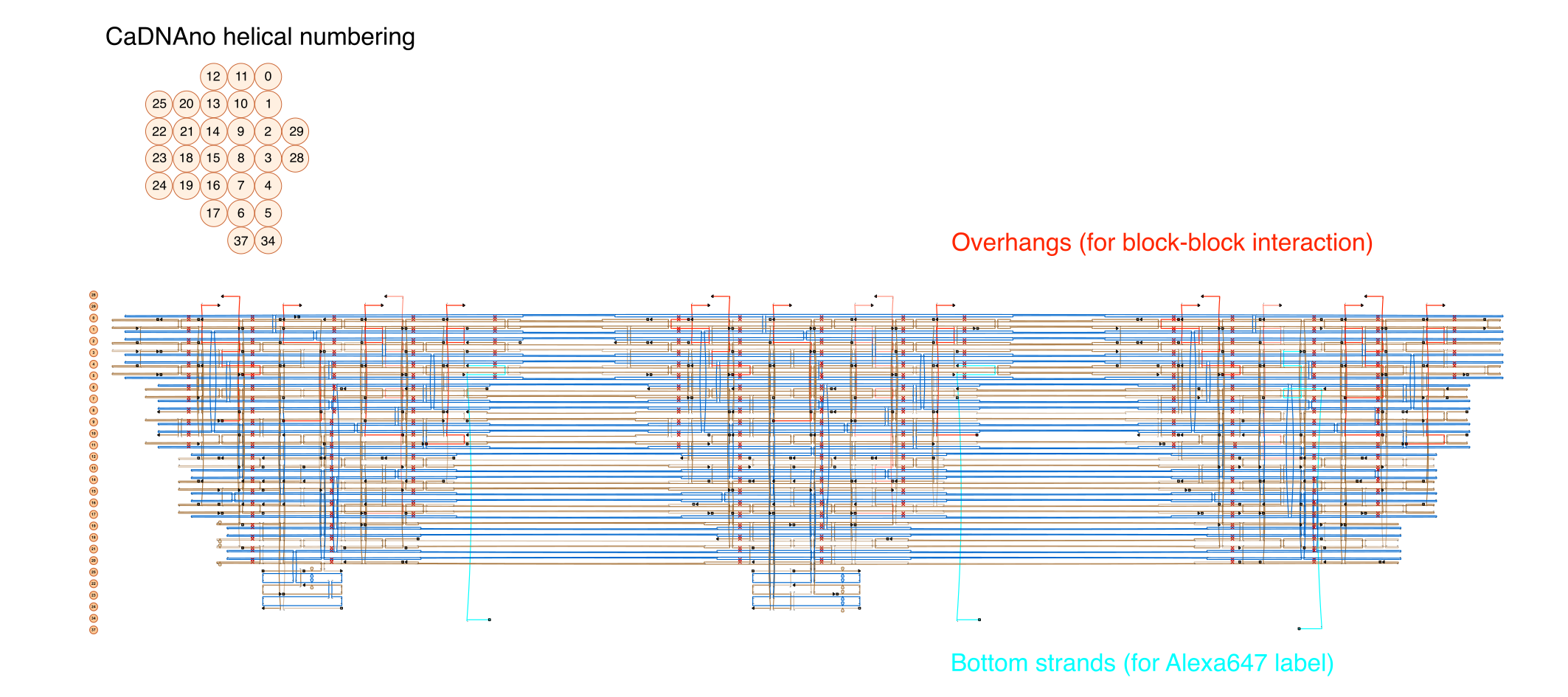}
 \caption{ \textbf{CaDNAno design of DNA origami triangle with helical numbering. } 
The scaffold design and staple sequences can be found in the supplementary file.
}
 \label{SIfig:cadnano}
\end{figure*}

The equilateral DNA origami subunits were designed using caDNAno~\cite{douglas2009rapid} based on a right triangular prism design (Fig.~\ref{SIfig:cadnano}). Each DNA origami monomer was folded by mixing 50 nM p8064 scaffold DNA (Tilibit) with 200 nM of each staple strand (204 unique staples) in folding buffer containing 5 mM Tris base, 1 mM EDTA, 5 mM NaCl, and 15~mM \ce{MgCl2}. Samples were annealed in a Tetrad thermocycler (Bio-Rad) using the following program: 65~$^{\circ}$C for 15 min, followed by a ramp from 58 to 50~$^{\circ}$C at $-1~^{\circ}$C h$^{-1}$.

Folding products were analyzed by agarose gel electrophoresis. Gels were prepared by dissolving 1.5\% (w/w) agarose in 0.5x Tris-borate-EDTA  (TBE) buffer, heating to boiling, and cooling to 60~$^{\circ}$C. MgCl$_2$ and SYBR Safe (Invitrogen) were then added to final concentrations of 5.5 mM and 0.5x, respectively. The solution was cast in a gel tray (Thermo Scientific™ Owl™ EasyCast™ B1 Mini Gel Electrophoresis System) and cooled to room temperature. Running buffer was made of 0.5x TBE  and 5.5 mM \ce{MgCl2}. Electrophoresis was carried out at 90 V for 1.5 h at room temperature, and gels were imaged using a Typhoon FLA 9500 scanner (GE Healthcare).

Folded monomers were purified by agarose gel extraction to remove excess staples and misfolded aggregates. Samples were loaded into a custom comb (capacity $\sim$200 $\mu$L per well) and separated on agarose gels containing 1x SYBR Safe for visualization. The monomer band was identified on a blue-light transilluminator, excised with a razor blade, fragmented by syringe extrusion, and transferred to a Freeze 'N Squeeze spin column (Bio-Rad). Gel fragments were frozen at $-20~^{\circ}$C for 1~hour, thawed at room temperature, and centrifuged for 5 min at 13 krcf.

Purified samples were concentrated by ultrafiltration \cite{wagenbauer2017we}. A 0.5 mL Amicon 100 kDa filter was first equilibrated with 0.5 mL folding buffer (5~mM \ce{Mg^{2+}}) by centrifugation at 5 krcf for 7 min. The DNA origami solution was then brought to 0.5 mL and spun at 14 krcf for 15 min. Concentrated sample was recovered by inverting the filter into a fresh tube and centrifuging at 1 krcf for 2 min. Final monomer concentration was measured by NanoDrop (Thermo Fisher), assuming each particle contains 8064 base pairs. The extracted monomer concentration was typically in the range of 80--150~nM.

\subsection{Reactive monomer and dimer standard interfaces, dimer purification, and calculated duplex free energies}
\label{}

Table~\ref{tab:Monomer_seq} has the sequence of the reactive monomer. One side of the triangle had six ssDNA strands extruding outwards designed to hybridize with an identical triangle (main Fig.~2). The other two sides lacked extruding ssDNA.

Table~\ref{tab:Dimer_seq} has the sequence of the dimer standard. It is designed so that once bound, the off-rate is negligible. Dimer standards were prepared from two separately folded DNA origami monomer species,  each displaying six 12-nucleotide single-stranded overhangs on one edge of the triangular origami, while the other two sides lacked extruding ssDNA. The overhangs on one were fully complementary to those on the other, so that mixing the two species produced a strongly bound heterodimer.

\begin{table}[h!]
\centering
\begin{tabular}{|c|c|}
\hline
Overhang label & Sequence ($5'\rightarrow 3'$)\\
\hline
a & ACTAGC \\
b & TAGTCT \\
c & AGTTAC \\
c' & GTAACT \\
b' & AGACTA \\
a' & GCTAGT \\
\hline 
\end{tabular}
\caption{\textbf{Overhang sequence of the reactive monomer} 
}
\label{tab:Monomer_seq}
\end{table}

\begin{table}[h!]
\centering
\begin{tabular}{|c|c|c|c|}
\hline
Overhang label & Sequence ($5'\rightarrow 3'$) & Overhang label & Sequence ($5'\rightarrow 3'$)\\
\hline
a & TAACAGAGTATC & f' & TGGACGCTGACT \\
b & AACCTATTCCAT & e' & TGAGAAGATGTG \\
c & AGAGATACTAAC & d' & GGAACTAGATGC \\
d & GCATCTAGTTCC & c' & GTTAGTATCTCT \\
e & CACATCTTCTCA & b' & ATGGAATAGGTT \\
f & AGTCAGCGTCCA & a' & GATACTCTGTTA \\
\hline
\end{tabular}
\caption{\textbf{Overhang sequence of the dimer standard.}}
\label{tab:Dimer_seq}
\end{table}

\begin{table}[h!]
\centering
\caption{
DINAMelt calculated duplex hybridization free energies for the sticky-end sequences
used in the reversible 6-nt monomer interface and the 12-nt tightly bound dimer
standard
at 30$^\circ$C with 10 mM Na$^+$ and 20 mM Mg$^{2+}$.
Free energies are reported both in $\mathrm{kcal\,mol^{-1}}$ and in units of $k_BT$. The 6-nt reversible interface
contains two copies each of the $a/a'$, $b/b'$, and $c/c'$ duplexes, whereas the
12-nt permanent dimer standard contains one copy each of the six listed duplexes.
}
\label{tab:dinamelt}
\begin{tabular}{lllrr}
\hline
Interface & Pair & Duplex sequence ($5'\rightarrow 3'$) & $\Delta G$ (kcal/mol) & $\Delta G/k_BT$ \\
\hline
6-nt reversible & $a/a'$ & ACTAGC / GCTAGT & -5.2 & -8.6 \\
6-nt reversible & $b/b'$ & TAGTCT / AGACTA & -4.7 & -7.8 \\
6-nt reversible & $c/c'$ & AGTTAC / GTAACT & -4.1 & -6.8 \\
\hline
6-nt reversible, full interface & $2a+2b+2c$ & six duplexes total & -28.0 & -46.5 \\
\hline
12-nt permanent & $a/a'$ & TAACAGAGTATC / GATACTCTGTTA & -11.9 & -19.8 \\
12-nt permanent & $b/b'$ & AACCTATTCCAT / ATGGAATAGGTT & -12.1 & -20.1 \\
12-nt permanent & $c/c'$ & AGAGATACTAAC / GTTAGTATCTCT & -11.1 & -18.4 \\
12-nt permanent & $d/d'$ & GCATCTAGTTCC / GGAACTAGATGC & -13.4 & -22.3 \\
12-nt permanent & $e/e'$ & CACATCTTCTCA / TGAGAAGATGTG & -13.0 & -21.6 \\
12-nt permanent & $f/f'$ & AGTCAGCGTCCA / TGGACGCTGACT & -16.0 & -26.6 \\
\hline
12-nt permanent, full interface & $a+b+c+d+e+f$ & six duplexes total & -77.5 & -128.7 \\
\hline
\end{tabular}
\end{table}

Table~\ref{tab:dinamelt} contains calculated duplex hybridization free energies for the sticky-end sequences
used in the reversible 6-nt monomer interface and the 12-nt tightly bound dimer
standard. Calculations were performed using the DINAMelt two-state hybridization server
(\url{https://www.unafold.org/hybrid2.php})
at 30$^\circ$C with 10 mM Na$^+$ and 20 mM Mg$^{2+}$~\cite{markham2005dinamelt}. These DINAMelt values estimate only the hybridization free energy of isolated
sticky-end duplexes. They therefore should not be interpreted as the full
origami--origami binding free energy. The measured association free energy of
the reversible 6-nt origami interface is substantially less favorable than the
sum of the six isolated sticky-end duplexes because dimer formation also incurs
large non-hybridization penalties. These include loss of translational and
rotational entropy when two $\sim 50$ nm origami bodies are brought into the
correct edge-to-edge registry, steric and electrostatic repulsion between the
origami bodies, elastic strain from imperfect alignment of the interface, and
the possibility that not all six sticky-end duplexes are simultaneously formed.
Thus, the isolated-duplex calculation gives the chemical driving force available
from sticky-end hybridization, whereas the measured origami-scale free energy
reflects the net result of hybridization plus configurational, geometric, and
mechanical penalties.


\subsection{Alexa647 fluorescent labeling for long-duration gel electrophoresis}

\begin{figure*}[h!]
 \centering
 \includegraphics[width=0.9\textwidth]{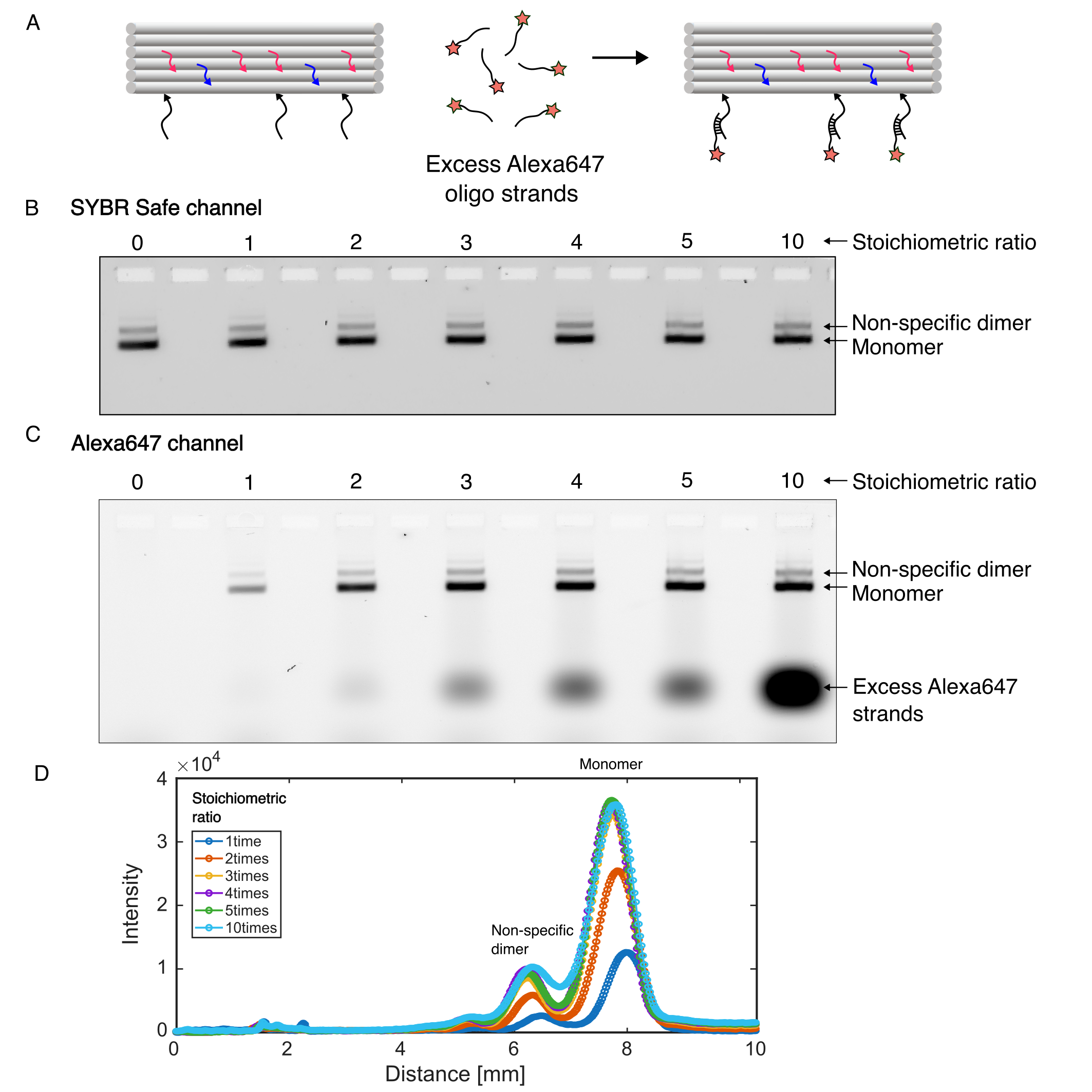}
 \caption{ \textbf{Conjugation of Alexa647 oligo strands to monomer.} 
 (A) Alexa647 oligo strands bind to the overhangs at the bottom face of monomer. (B) Laser-scanned image of the gel in SYBR Safe channel and in (C) Alexa647 channel. The stoichiometric ratio implies the number of dye oligos per overhang on the bottom face. (D) Intensity profiles of Alexa647-conjugated DNA. The intensity saturates at a stoichiometric ratio of 3:1. 
}
 \label{SIfig:alexa647}
\end{figure*}

We extrude three overhangs from the bottom face of the monomer, each  17~nucleotides long. Alexa647-conjugated oligonucleotides, purchased from IDT, were designed to be complementary to these overhangs. Dye oligos were added to monomer solutions containing 5 mM \ce{MgCl2} at a 5:1 molar excess per overhang (Fig.~\ref{SIfig:alexa647}). Samples were incubated at room temperature for 30 min, then washed twice by ultrafiltration using a 100 kDa Amicon filter following the procedure described above. The sequences were

Bottom strand: 5/ATTGGAGTGTAGGTATT/3[core staple]

Alexa647 strand: 5/TACCTACACTCCAATTT/3A647

\subsection{Standard and reactive sample preparation for long-Duration gel electrophoresis}

Standard samples (a passivated monomer for the monomer standard and two complementary monomers for dimer standard formation) and reactive samples were purified by agarose gel extraction following the protocol described in SI Section~IA. After purification, the samples were conjugated with Alexa647 oligos and washed twice.

The monomer standard was diluted to 5--10~nM in a buffer containing 20~mM \ce{Mg^{2+}} to a final volume of 50~$\mu$L. Similarly, the reactive sample was diluted to 10~nM in 20~mM \ce{Mg^{2+}} buffer with a final volume of 50~$\mu$L.

For dimer standard preparation, the two complementary monomer samples were separately diluted to 10--20~nM in buffer containing 20~mM \ce{Mg^{2+}}, followed by mixing at a 1:1 stoichiometric ratio to obtain a final volume of 50~$\mu$L.

Both monomer and dimer standard samples were incubated at 34~$^\circ$C for at least 3~h prior to gel electrophoresis measurements. The reactive samples were similarly incubated at the desired temperature for at least 3~h before starting the experiment.

\subsection{Standard and reactive sample preparation for static light scattering}

To quantify subunit interactions using Static Light Scattering (SLS), we prepared calibration standards containing either pure monomers or pure dimers and reactive samples. The same standard and reactive samples used for gel electrophoresis experiments (main Fig.~1A\textit{(i)} and Fig.~2) were also used for SLS measurements. However, unlike the gel electrophoresis samples, the SLS samples did not contain the bottom-face overhangs used for Alexa647-oligo labeling (main Fig.~2), since SLS is a label-free technique and the presence of bottom strands increased nonspecific aggregation.

The monomer standards and reactive building blocks were purified by agarose gel extraction as described in SI section~IA, with two additional purification steps introduced to remove residual agarose fibers and large aggregates. After the initial centrifugation step (5~min at 13~krcf), the filter was removed and the sample was transferred back into the same dolphin tube, followed by centrifugation at 17~krcf for 5~min. The supernatant was then collected and passed through a 0.22~$\mu$m spin filter tube pre-equilibrated with 0.5~mL folding buffer containing 5~mM \ce{Mg^{2+}}. Filtration was performed by centrifugation at 5~krcf for 5~min. The filtered sample was subsequently transferred to a 0.5~mL Amicon 100~kDa filter and concentrated following the protocol described in SI section~IA.

After concentration measurement by NanoDrop, the monomer standard and reactive samples were diluted using low-salt buffer containing 5~mM \ce{Mg^{2+}}. Monomer standard aliquots (20~$\mu$L each) were prepared at concentrations ranging from 2.5--20~nM. In parallel, the reactive sample was adjusted to 10~nM monomer concentration in a total volume of 100~$\mu$L containing 20~mM \ce{Mg^{2+}}.

To prepare the dimer standard, two complementary monomers were purified separately and diluted to 40~nM monomer concentration in buffer containing 20~mM \ce{Mg^{2+}}. The two samples were then mixed at a 1:1 stoichiometric ratio and incubated at 30~$^\circ$C for 3~h to allow dimer formation. Finally, aliquots of the dimer standard (20~$\mu$L each) were prepared at monomer-equivalent concentrations ranging from 2.5--20~nM in buffer containing 20~mM \ce{Mg^{2+}}.

\clearpage
\section{Temperature-controlled load-and-run gel electrophoresis} \label{sec:artgel_method}

Reactive monomer samples were prepared at 10 nM monomer concentration in 20 mM MgCl$_2$. Monomer and dimer control samples were mixed at 5--10 nM under the same buffer conditions. All reactive samples were pre-incubated for 3 h at the target temperature $T$ in a thermocycler.

During incubation, agarose gels and running buffer containing 20 mM MgCl$_2$ were prepared. For 24 h experiments, the running buffer was divided into two 7.2 L batches. Each batch was preheated to $(T+1)~^{\circ}$C before use. The custom made electrophoresis system is described in another manuscript~\cite{saha2026artgel}.  Buffer was continuously circulated at 30 mL min$^{-1}$ using a peristaltic pump, while gel temperature was monitored throughout the run.  Joule heating during electrophoresis increased gel temperature, which was regulated to $T_\text{set}$ using a PI-controlled thermoelectric module.

Once the gel reached the target temperature, samples were loaded into the wells (5 $\mu$L sample + 1 $\mu$L loading dye per lane). After the initial loading, the gel was run for 12 h. During this period, the second buffer batch was maintained at $(T+1)~^{\circ}$C in an incubator. After 12 h, the buffer was replaced and fresh samples were loaded every 4 h. The final loading was run for 45 min. 


During the electrophoresis process, the gel temperature and circuit current were continuously monitored. When the electrophoresis power supply is operational, Joule heating generated by ionic current flow increases the gel temperature. A PI controller responds to this thermal perturbation by dynamically adjusting the thermoelectric cooling power. The electrophoresis power was temporarily switched off during each sample-loading step. While the power was off, the gel temperature typically decreased by approximately $0.5^\circ$C due to the interruption of Joule heating. Consequently, the PI controller integral term  evolves rapidly in response to the transient temperature deviation, producing a temporary spike in the control signal  as the system restores the gel temperature to the set point. Overall, we see gel temperature stays constant at the target temperature during the entire experiment. See the detailed discussion on PI controller and controller tuning in another manuscript~\cite{saha2026artgel}.

Under high-salt electrophoresis conditions, insoluble \ce{Mg(OH)2} deposits gradually accumulated on the negative electrode, increasing the electrode resistance and reducing the circuit current. This process lowers the effective voltage drop across the gel and can alter the electrophoretic migration velocity. Since our reaction--diffusion--advection framework assumes constant electrophoretic velocities, we implemented an automated electrode-wiping mechanism using a linear actuator that periodically scraped the electrode surface (one wiping stroke every 5--7~s) to remove electrochemical deposits and maintain stable operating conditions. Additional details of the instrument design are described elsewhere~\cite{saha2026artgel}.

\clearpage
\section{Gel image processing and conversion to concentration profiles} \label{sec:image_processing}

\subsection{Gel scanning, lane extraction, and background subtraction}

The gel scanner produces a two-dimensional fluorescence image, $I_{\mathrm{raw}}(x,y)$,
where \(x\) is the electrophoretic migration coordinate, parallel to the applied electric field, and \(y\) is the transverse coordinate across a lane. Each pixel value is a dimensionless 16-bit number proportional to the fluorescence emitted from a small volume of the gel. After subtracting a local background image or background profile, we write the corrected image as
\begin{align}
I(x,y)=I_{\mathrm{raw}}(x,y)-I_{\mathrm{bg}}(x,y).
\end{align}

Negative pixel values arising from background subtraction were set to zero. 

To suppress low-intensity trailing signal beyond the principal monomer band, an empirical cutoff position ($x_{\mathrm{cutoff}}$) was selected. For ($x>x_{\mathrm{cutoff}}$), the measured intensity profile was replaced by a smoothly matched exponential decay,

\begin{align}
I(x,y)=I(x_{\mathrm{cutoff}},y)\exp[-k(x-x_{\mathrm{cutoff}})]
\end{align}

where (k) is an empirically chosen decay constant. This procedure effectively forces the signal to approach zero downstream of the monomer peak while preserving continuity of the profile at the cutoff position.

For each lane, the one-dimensional fluorescence profile is obtained by averaging the corrected image over the lane width,
\begin{align}
\overline{I}(x)
=
\frac{1}{w}
\int_{\mathrm{lane}} I(x,y)\,dy .
\label{eq:lane_average_intensity}
\end{align}
Here the lane width is
\begin{align}
w=4~\mathrm{mm}=0.40~\mathrm{cm}.
\end{align}

\begin{figure*}[h!]
 \centering
 \includegraphics[width=\textwidth]{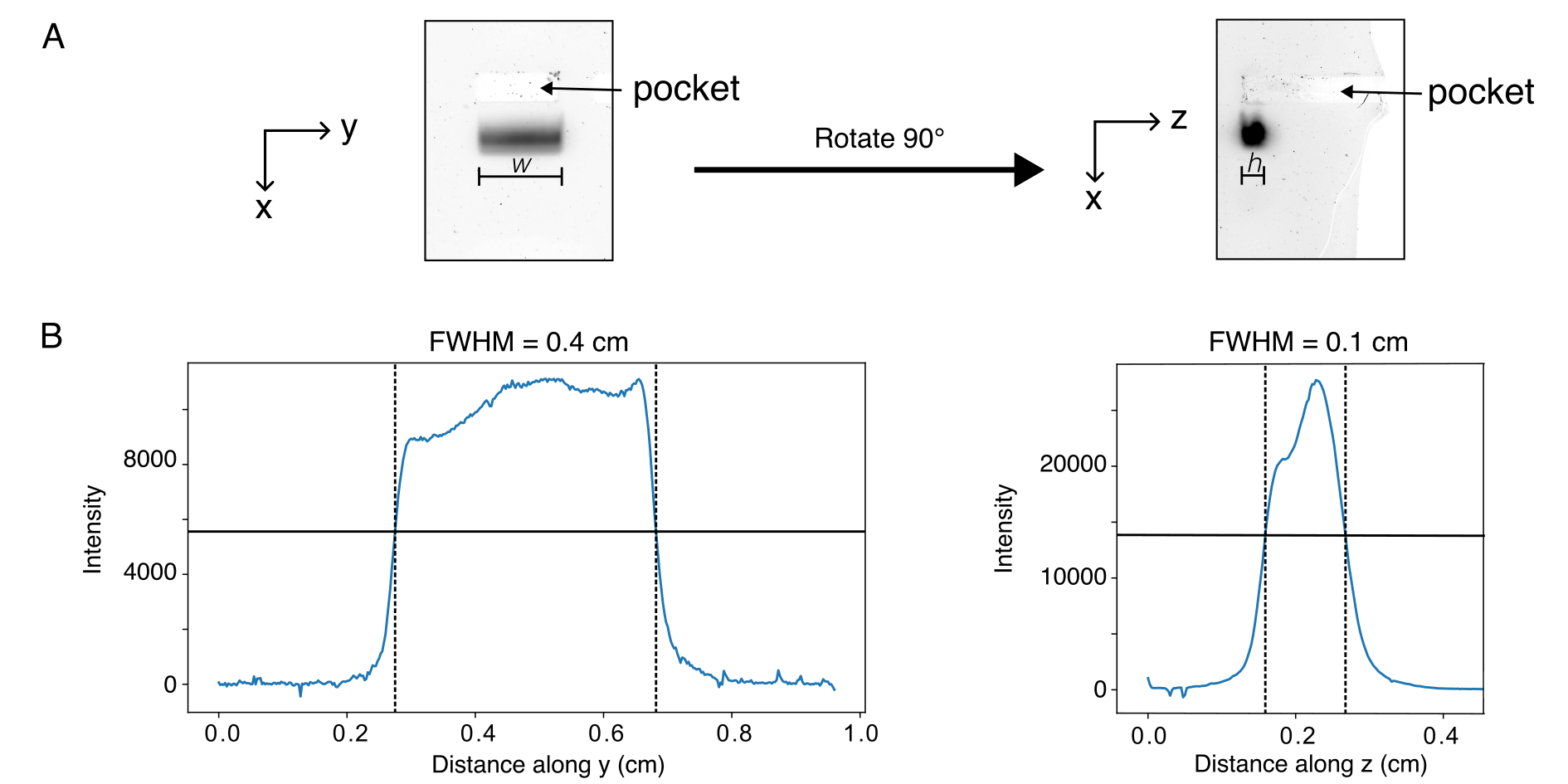}
 \caption{\textbf{Measurement of sample width and depth within the gel well}
  (A) Gel image of a DNA origami monomer sample after loading 6~$\mu$L into the well. The band width ($w$) was measured directly from the gel image (left). To determine the band depth ($h$), the gel strip containing the sample was excised, rotated by 90°, and rescanned (right), providing a cross-sectional view of the sample distribution within the well.
(B) Intensity profiles obtained from the y and z directions for width and depth, respectively, after background subtraction. The full-width at half-maximum (FWHM) was determined from each profile and used as a quantitative measure of the sample width and depth. 
}
 \label{SIfig:width_depth}
\end{figure*}

The scanner collects fluorescence integrated through the optical depth of the gel. The fluorescent DNA origami is not assumed to be uniformly distributed through the full gel thickness. Instead, based on side-view fluorescence observations of excised gel slices (Fig.~\ref{SIfig:width_depth}), we use an effective sample height
\begin{align}
h=1~\mathrm{mm}=0.10~\mathrm{cm}.
\end{align}
Thus the effective cross-sectional area associated with the one-dimensional concentration profile is
\begin{align}
A_{\mathrm{eff}}
=
wh
=
(0.40~\mathrm{cm})(0.10~\mathrm{cm})
=
0.04~\mathrm{cm^2}.
\end{align}

The lane-averaged fluorescence intensity is proportional to the total local concentration of fluorescent DNA origami, expressed in monomer-equivalent units,
\begin{align}
\overline{I}(x,t)=\gamma \rho_{\mathrm{data}}(x,t),
\label{eq:intensity_concentration_gamma}
\end{align}
where \(\gamma\) is an experimental proportionality constant that includes the scanner gain, fluorescence quantum yield, optical collection efficiency, pixel size, and effective optical sampling geometry. The concentration profile \(\rho_{\mathrm{data}}(x,t)\) has units of nM and represents the total fluorescent DNA-origami material observed in the lane.

The proportionality constant \(\gamma\) does not need to be known independently. It is eliminated by normalizing the measured fluorescence profile to the known amount of DNA origami loaded into the lane. If a sample of volume
\begin{align}
V_0=6~\mu\mathrm{L}
=
6.0\times10^{-3}~\mathrm{cm^3}
\end{align}
and total DNA-origami subunit concentration \(C_0\), in nM, is loaded into the well, then the total loaded amount of origami, expressed in monomer equivalents, is $C_0V_0$.

Because \(\rho_{\mathrm{data}}(x,t)\) is a three-dimensional concentration averaged over the effective lane cross-section, conservation of total loaded material gives
\begin{align}
wh\int \rho_{\mathrm{data}}(x,t)\,dx
=
C_0V_0.
\label{eq:loaded_mass_conservation_data}
\end{align}
Combining Eq.~\ref{eq:intensity_concentration_gamma} with Eq.~\ref{eq:loaded_mass_conservation_data} gives the conversion from scanned fluorescence intensity to total monomer-equivalent concentration:
\begin{align}
\rho_{\mathrm{data}}(x,t)
=
\frac{C_0V_0}{wh}
\frac{\overline{I}(x,t)}
{\int \overline{I}(x',t)\,dx'}.
\label{eq:intensity_to_data_concentration}
\end{align}

This expression has the correct units. The integral $\int \overline{I}(x',t)\,dx'$ has units of intensity times length, so the ratio $\frac{\overline{I}(x,t)}
{\int \overline{I}(x',t)\,dx'}$ has units of inverse length. The prefactor $\frac{C_0V_0}{wh}$ has units of concentration times length. Therefore \(\rho_{\mathrm{data}}(x,t)\) has units of concentration.

Using
\begin{align}
w=0.40~\mathrm{cm},
\qquad
h=0.10~\mathrm{cm},
\qquad
V_0=6.0\times10^{-3}~\mathrm{cm^3},
\end{align}
we obtain
\begin{align}
\frac{V_0}{wh}
=
\frac{6.0\times10^{-3}~\mathrm{cm^3}}
{(0.40~\mathrm{cm})(0.10~\mathrm{cm})}
=
0.15~\mathrm{cm}.
\end{align}
Thus, when \(x\) is measured in cm and \(C_0\) is measured in nM,
\begin{align}
\rho_{\mathrm{data}}(x,t)
=
\left(0.15~\mathrm{cm}\right)
C_0
\frac{\overline{I}(x,t)}
{\int \overline{I}(x',t)\,dx'}
\label{eq:numerical_intensity_to_concentration}
\end{align}
returns \(\rho_{\mathrm{data}}(x,t)\) in nM.

The measured concentration profile contains all fluorescent material in the lane. Physically, the data contain reactive monomer, reactive dimer, and nonreactive aggregates or other side populations. Therefore,
\begin{align}
\rho_{\mathrm{data}}(x,t)
=
\rho_M^{\mathrm{true}}(x,t)
+
2\rho_D^{\mathrm{true}}(x,t)
+
\rho_A^{\mathrm{true}}(x,t),
\label{eq:data_contains_monomer_dimer_aggregate}
\end{align}
where \(\rho_M^{\mathrm{true}}\) is the monomer particle concentration, \(\rho_D^{\mathrm{true}}\) is the dimer particle concentration, and \(\rho_A^{\mathrm{true}}\) is the aggregate contribution expressed in monomer-equivalent concentration units. The factor of 2 appears because each dimer contains two monomeric origami subunits.

The reaction--diffusion--advection fit, however, does not explicitly model the aggregate as a third transported species. The fitted model contains only the reactive monomer and dimer populations,
\begin{align}
\rho_{\mathrm{fit}}(x,t)
=
\rho_M(x,t)+2\rho_D(x,t).
\label{eq:fit_reactive_only}
\end{align}
Thus, the fit is not expected to reproduce all of \(\rho_{\mathrm{data}}(x,t)\) at every position and time. The residual
\begin{align}
\rho_{\mathrm{data}}(x,t)-\rho_{\mathrm{fit}}(x,t)
\end{align}
contains the aggregate contribution, measurement noise, and any imperfections of the monomer--dimer model.

This distinction is crucial. At the earliest run times, the monomer, dimer, and aggregate populations have not yet separated spatially. The measured profile may therefore appear as one large Gaussian-like peak. The fit, however, represents only the reactive monomer--dimer fraction of that peak. Consequently, the fitted profile can be systematically smaller than the measured profile at early times. This mismatch is not an error in the concentration conversion. It reflects the fact that part of the observed fluorescence belongs to aggregates that are not included in the reactive model.

At later run times, the monomer, dimer, and aggregate populations separate because they have different electrophoretic mobilities and dispersive broadening. In this regime, the fitted monomer and dimer profiles should overlap the monomer and dimer portions of the data, while the aggregate peak remains as residual intensity. If the fit were forced to match the full early-time intensity, then the reactive monomer and dimer amplitudes would incorrectly include aggregate material. At later times, the fitted monomer and dimer peaks would then be too large. The global fit therefore chooses the reactive amplitude that best describes the monomer and dimer portions of the full spatiotemporal data set, even though this leaves a nonzero residual where aggregate fluorescence contributes.

We parameterize the fraction of the loaded fluorescent material assigned to the reactive monomer--dimer system by $\beta$. Thus, in this convention,
\begin{align}
\beta
=
\text{reactive monomer--dimer mass fraction},
\end{align}
and the fraction of loaded material assigned to aggregates or other nonreactive side populations is $1-\beta$.

The parameter \(\beta\) is not obtained by manually subtracting an aggregate peak from each lane. It is also not obtained by propagating an explicit aggregate species in the reaction--diffusion--advection model. Instead, \(\beta\) enters as a mass correction factor on the total reactive monomer--dimer amplitude. It is determined by the global fit because the fitted monomer and dimer amplitudes must be consistent across all run times.

The initial monomer and dimer profiles are modeled as Gaussians, but they are not constrained to be identical. In particular, the initial monomer and dimer profiles can have different amplitudes, centers, and widths. We write normalized Gaussian profiles
\begin{align}
g_M(x)
=
\frac{1}{\sqrt{2\pi}\sigma_M}
\exp\left[
-\frac{(x-x_M^0)^2}{2\sigma_M^2}
\right],
\end{align}
and
\begin{align}
g_D(x)
=
\frac{1}{\sqrt{2\pi}\sigma_D}
\exp\left[
-\frac{(x-x_D^0)^2}{2\sigma_D^2}
\right],
\end{align}
with
\begin{align}
\int g_M(x)\,dx=1,
\qquad
\int g_D(x)\,dx=1.
\end{align}
The parameters
\begin{align}
x_M^0,
\quad
\sigma_M,
\quad
x_D^0,
\quad
\sigma_D
\end{align}
are allowed to differ.

The initial monomer fraction is denoted by
$\alpha$. Here \(\alpha\) is defined as the fraction of the reactive monomer--dimer subunits initially assigned to monomers. The remaining fraction, $1-\alpha$, is assigned to dimer subunits. With these definitions, the initial conditions for the fitted reactive model are
\begin{align}
\rho_M(x,0)
=
\alpha\beta
\frac{C_0V_0}{wh}
g_M(x),
\label{eq:initial_monomer_with_beta}
\end{align}
and
\begin{align}
\rho_D(x,0)
=
\frac{1-\alpha}{2}
\beta
\frac{C_0V_0}{wh}
g_D(x).
\label{eq:initial_dimer_with_beta}
\end{align}
The factor of \(1/2\) appears because \(\rho_D\) is the concentration of dimer particles, whereas \(1-\alpha\) refers to the fraction of reactive subunits contained in dimers.

These definitions ensure that the total amount of reactive material included in the fitted model is
\begin{align}
wh\int
\left[
\rho_M(x,0)+2\rho_D(x,0)
\right]dx
=
\beta C_0V_0.
\label{eq:reactive_material_conservation}
\end{align}
The remaining amount, $(1-\beta)C_0V_0$
corresponds to fluorescent aggregate or other nonreactive material that is present in the data but omitted from the reactive monomer--dimer model.

Thus, the concentration conversion and the reaction--diffusion--advection fit play distinct roles. The conversion from \(\overline{I}(x,t)\) to \(\rho_{\mathrm{data}}(x,t)\) normalizes the full measured fluorescence signal to the total loaded DNA-origami material. The fit then uses a reactive-only model,
\begin{align}
\rho_{\mathrm{fit}}(x,t)=\rho_M(x,t)+2\rho_D(x,t),
\end{align}
whose total initial amplitude is reduced by the factor $\beta$.

This procedure allows the monomer and dimer peaks to be fitted quantitatively without incorrectly assigning aggregate fluorescence to the reactive monomer--dimer population.

\subsection{Experimental data weighting and aggregate de-weighting}

\begin{figure*}[h!]
 \centering
 \includegraphics[width=0.75\textwidth]{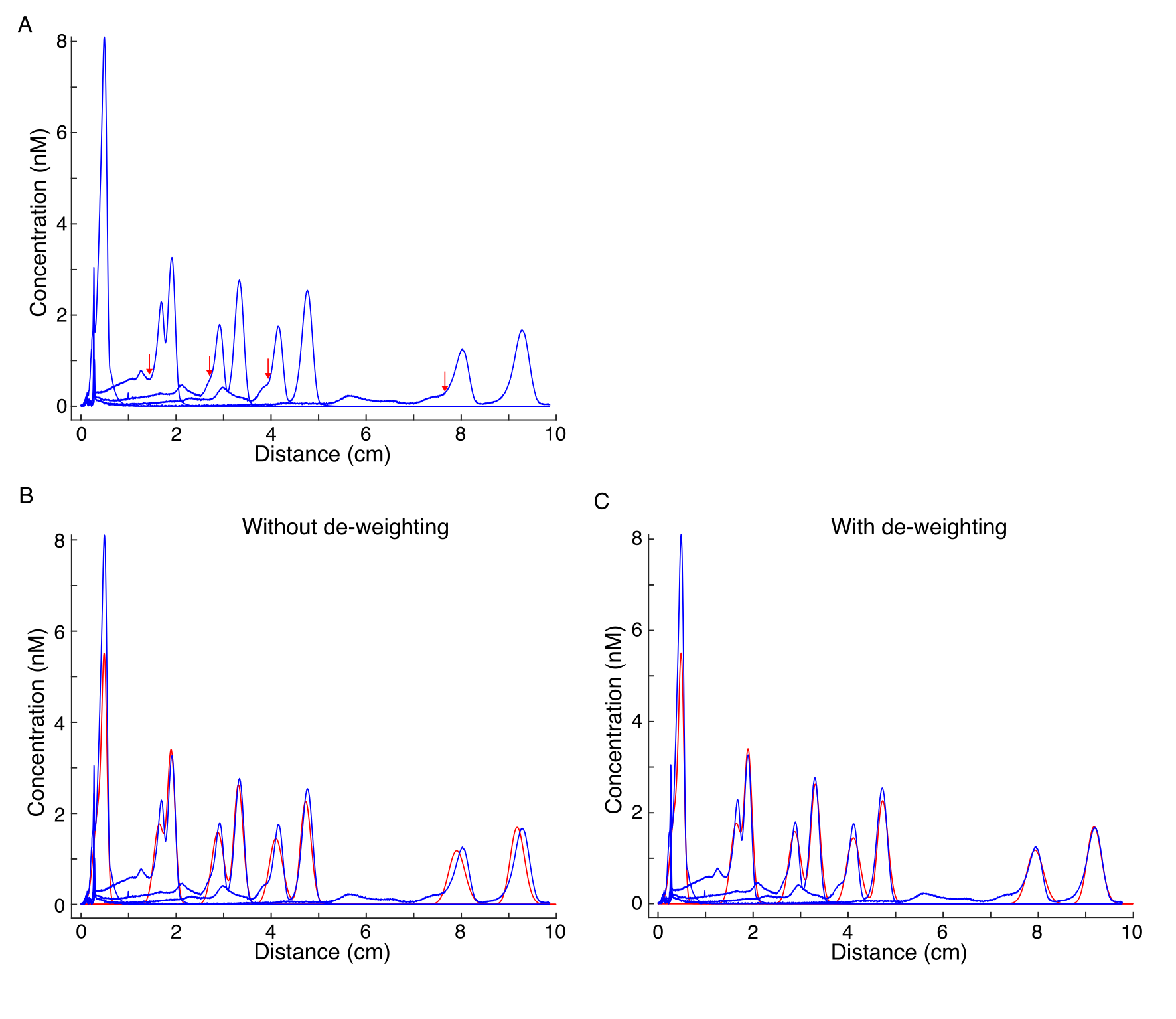}
 \caption{\textbf{Cutoff points used to de-weight higher-order aggregate peaks.}
(A) Concentration profile of the DNA origami control sample at $28^\circ$C. Red arrows indicate the empirically selected cutoff points used to de-weight higher-order aggregate peaks.
(B) and (C) show the concentration profiles (blue) fitted with the diffusion--advection model (red) without and with de-weighting applied, respectively. 
}
 \label{SIfig:spatial_cutoff}
\end{figure*}

Although the parameter ($\beta$) accounts for the total fraction of reactive monomer--dimer material, small discrepancies remain between the fitted and experimental concentration profiles. In particular, SI Fig.~\ref{SIfig:spatial_cutoff}B shows that, for the last three time points, the fitted dimer profile is slightly shifted toward the aggregate peak. This behavior arises because the aggregate population is not explicitly included as a transported species in the diffusion--advection model, yet still contributes intensity to the measured concentration profile.

To reduce the influence of these aggregate-dominated regions on the fit, we apply a spatial weighting procedure during the residual calculation. Rather than explicitly subtracting aggregate peaks from the experimental data, the aggregate-rich regions are smoothly de-weighted within the objective function. This approach allows the optimization to primarily fit the monomer and dimer portions of the concentration profile while minimizing bias introduced by unresolved aggregate fluorescence.

For each experimental time point ($t_{i}$), an empirical cutoff position
\begin{align}
x_{\mathrm{cutoff}}(t_i)
\end{align}
is chosen from the measured concentration profile (SI Fig.~\ref{SIfig:spatial_cutoff}A). Positions satisfying
\begin{align}
x < x_{\mathrm{cutoff}}(t_i)
\end{align}
are identified as aggregate-dominated regions. A smooth exponential weighting mask is then applied:
\begin{align}
W(x,t_i) =
\begin{cases}
\exp\!\left[
\dfrac{x-x_{\mathrm{cutoff}}(t_i)}
{\lambda}
\right],
&
x<x_{\mathrm{cutoff}}(t_i),
\\
1,
&
x\ge x_{\mathrm{cutoff}}(t_i),
\end{cases}
\end{align}
where $\lambda$ is the characteristic decay length controlling how rapidly the weighting decreases inside the aggregate region. In the present analysis,
\begin{align}
\lambda = 0.1~\mathrm{cm}.
\end{align}

The weighting function equals unity in the monomer--dimer migration region and decreases smoothly toward smaller migration distances where aggregate fluorescence dominates. This avoids introducing discontinuities in the residual function while suppressing the influence of aggregate peaks on the optimization.

At each time point, the simulated concentration profile $\rho_{\mathrm{fit}}(x,t_i)$ is interpolated onto the experimental spatial grid, and the weighted residual is computed as

\begin{equation}
r(x,t_i) = W(x,t_i) \left[
\rho_{\mathrm{data}}(x,t_i) -\rho_{\mathrm{fit}}(x,t_i)
\right].
\label{eq:weighted_residual_definition}
\end{equation}

This procedure preserves the experimentally measured concentration profiles while preventing nonreactive aggregate peaks from dominating the fit. Importantly, the aggregate fluorescence is not removed from the data itself; rather, its contribution to the optimization objective is reduced. The fitted monomer and dimer parameters are therefore determined primarily by the regions of the data that are physically represented by the reactive transport model.

Notably, we observed that applying spatial de-weighting to the experimentally measured concentration profiles produced no significant change in the fitted parameter values compared to fits performed without de-weighting. This indicates that the fitting framework is inherently robust against moderate aggregate contributions. Therefore, for similar datasets, the spatial de-weighting procedure may be omitted without substantially affecting the fitted results.

\clearpage

\section{Transport calibration using nonreactive standards} \label{sec: transport_calibration}

Independent measurements of nonreactive monomer and tightly bound dimer standards provide reference or guess values for the electrophoretic velocities, $v_M$ and $v_D$, and diffusion coefficients, $D_M$ and $D_D$. These transport parameters constrain the subsequent analysis of reactive samples, allowing changes in band shape caused by monomer--dimer interconversion to be distinguished from those caused by migration and diffusion. Standards were measured 
from the same gel where reactive samples were present.

\subsection{Advection--diffusion calibration of monomer and dimer standards}

The passivated monomer standard lacks complementary sticky ends, while the dimer standard remains tightly bound over the experimental timescale. Their concentration profiles therefore evolve without appreciable chemical interconversion. Setting the reaction terms to zero gives the one-dimensional advection--diffusion equation for each species:
\begin{equation}
    \frac{\partial \rho_i}{\partial t}
    =
    D_i \frac{\partial^2 \rho_i}{\partial x^2}
    -
    v_i \frac{\partial \rho_i}{\partial x},
    \qquad i \in \{M,D\},
\end{equation}
where $x$ is the migration coordinate, $v_i$ is the electrophoretic drift velocity, and $D_i$ describes diffusion coefficient.

For an initially Gaussian band, sufficiently far from the gel boundaries, the corresponding profile is
\begin{equation}
    \rho_i(x,t)
    =
    \frac{A_i}{\sqrt{2\pi(\sigma_{i,0}^2+2D_i t)}}
    \exp\left[
        -\frac{(x-x_{i,0}-v_i t)^2}
        {2(\sigma_{i,0}^2+2D_i t)}
    \right],
\end{equation}
where $A_i$ is the integrated concentration profile, $x_{i,0}$ is the initial band center, and $\sigma_{i,0}$ is the initial width. Thus, migration shifts the band center according to
\begin{equation}
    \overline{x}_i(t)=x_{i,0}+v_i t,
\end{equation}
while diffusion increases its variance according to
\begin{equation}
    \sigma_i^2(t)=\sigma_{i,0}^2+2D_i t.
\end{equation}
These relations show how the time-dependent band positions and widths constrain velocity and dispersion independently.

Fluorescence profiles from the standard lanes were converted to concentration profiles using the procedure described in Section~III and fitted with the nonreactive transport model. Each lane was assigned its elapsed electrophoresis time, determined from the loading schedule as described in the main text. The fitted transport parameters were then used to constrain the corresponding parameters in the reactive-sample analysis. Adjacent standard lanes also provided references for lane-dependent variations in migration velocity.

At finite applied voltage, $D_i$ includes dispersion arising from heterogeneous migration through the agarose network and should not be interpreted solely as a molecular diffusion coefficient. The voltage dependence of this effective dispersion is examined below.

\subsection{Voltage dependence of the effective diffusion coefficient} 

The diffusion coefficient extracted from electrophoretic band broadening is an effective longitudinal dispersion coefficient, not simply the molecular diffusion coefficient of the DNA origami in the gel. In chromatography and porous-media transport, band broadening is commonly described in terms of the plate height, \(H\), which measures the increase in spatial variance per distance migrated \cite{giddings1965}. For a band with spatial variance \(\sigma_x^2\) that has migrated a distance \(L\),
\begin{align}
H = \frac{\sigma_x^2}{L}.
\end{align}
If the same band broadening is described by an effective longitudinal diffusion coefficient \(D_{\mathrm{eff}}\), then
\begin{align}
\sigma_x^2 = 2D_{\mathrm{eff}}t,
\end{align}
where \(t\) is the migration time. Since the band migrates a distance
\begin{align}
L = vt,
\end{align}
where \(v\) is the electrophoretic migration velocity, the plate height and effective diffusion coefficient are related by
\begin{align}
H = \frac{2D_{\mathrm{eff}}}{v},
\end{align}
or equivalently
\begin{align}
D_{\mathrm{eff}} = \frac{vH}{2}.
\label{eq:deff_from_plate_height}
\end{align}

The classical van Deemter form for the velocity dependence of the plate height is
\begin{align}
H = A + \frac{B}{v} + Cv,
\label{eq:vandeemter_H}
\end{align}
where the three terms represent distinct physical mechanisms of band broadening \cite{giddings1965}. Substituting Eq.~\ref{eq:vandeemter_H} into Eq.~\ref{eq:deff_from_plate_height} gives
\begin{align}
D_{\mathrm{eff}}(v)
=
\frac{B}{2}
+
\frac{A}{2}v
+
\frac{C}{2}v^2.
\end{align}
Thus, in terms of an effective diffusion coefficient, the van Deemter form can be written as
\begin{align}
D_{\mathrm{eff}}(v) = a + bv + cv^2,
\label{eq:deff_vandeemter}
\end{align}
where
\begin{align}
a = \frac{B}{2},
\qquad
b = \frac{A}{2},
\qquad
c = \frac{C}{2}.
\end{align}

In this form, the constant term \(a\) is the zero-velocity molecular diffusion contribution. For DNA origami in agarose, this value is expected to be smaller than the free-solution diffusion coefficient because translational diffusion is hindered by confinement in the gel network. The linear term \(bv\) corresponds to multipath or eddy dispersion. In the gel, molecules migrate through different microscopic paths with different local resistances, and therefore different local drift speeds. Random sampling of these faster and slower paths broadens the band by an amount proportional to the mean migration velocity. The quadratic term \(cv^2\) corresponds to velocity-dependent retention or mass-transfer effects. In the present context, this term would arise if a fraction of the molecules were transiently trapped, adsorbed, or immobilized by the gel matrix, so that fluctuations in residence time produced an additional dispersive contribution that grows as \(v^2\).

To determine which terms are relevant for DNA origami migration under our experimental conditions, we performed load-and-run agarose gel electrophoresis of monomer and dimer standards at four applied voltages, 0, 50, 80, and 100~V. The run duration was reduced at higher voltage so that the total migration distances remained comparable. For each voltage, the diffusion--transport model was fit to the time-resolved band profiles to extract both the electrophoretic velocity and the effective diffusion coefficient.

\begin{figure*}[h!]
 \centering
 \includegraphics[width=0.9\textwidth]{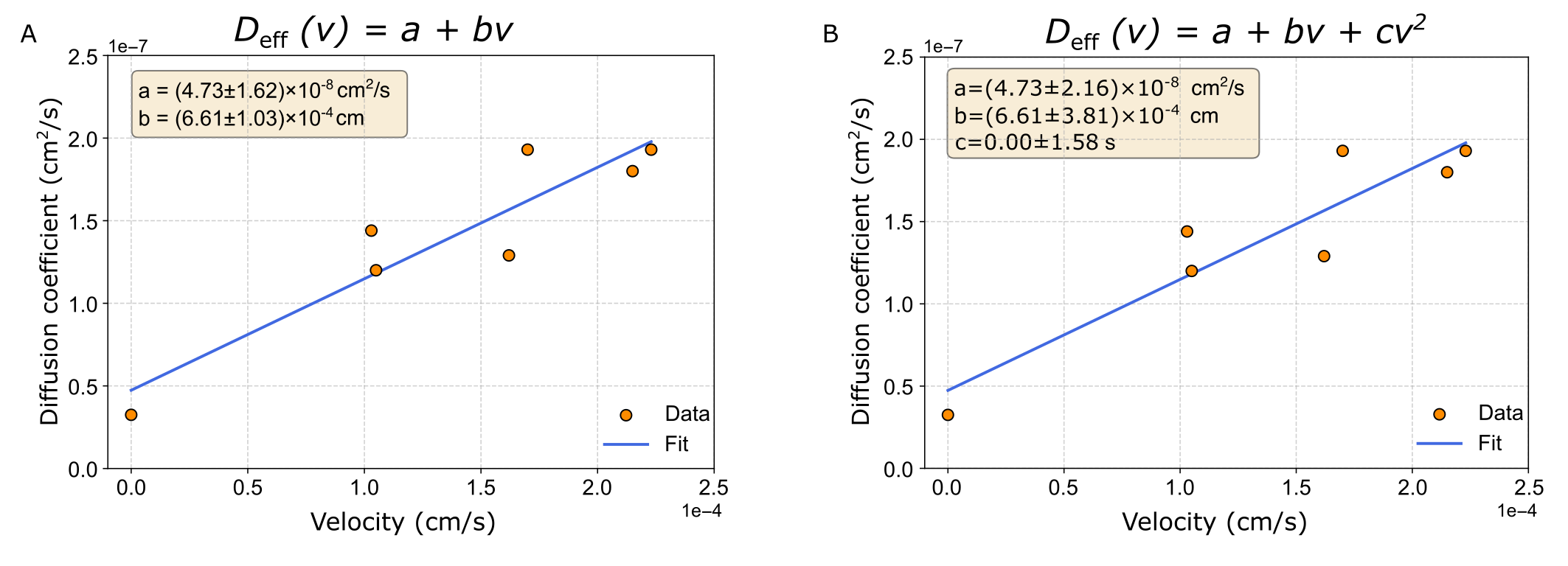}
 \caption{\textbf{Effective diffusion coefficient of the monomer as a function of migration velocity.} 
 (A) Diffusion coefficients of monomer fitted as \(D_{\mathrm{eff}} = a + bv\).  (B) Diffusion coefficients of monomer fitted as \(D_{\mathrm{eff}} = a + bv + cv^2\).
 Four applied voltages were used; 0, 50, 80, and 100~V. See Figs. \ref{SIfig:control50V}, \ref{SIfig:control80V}, \ref{SIfig:control100V}, and \ref{SIfig:monomer_diffusion}. The effective diffusion coefficient increases linearly with electrophoretic migration velocity, consistent with
 \(D_{\mathrm{eff}} = a + bv\). The intercept represents hindered molecular diffusion in the agarose gel, while the linear velocity-dependent contribution reflects multipath dispersion through heterogeneous migration paths in the gel matrix.}
 \label{sfig:voltage_dep}
\end{figure*}

Figure~\ref{sfig:voltage_dep} shows the monomer effective diffusion coefficient as a function of migration velocity. The data are well described by a linear relation,
\begin{align}
D_{\mathrm{eff}}(v) = a + bv,
\label{eq:deff_linear}
\end{align}
with no detectable need for a quadratic contribution over the velocity range studied. Thus, within experimental uncertainty, the observed band broadening is accounted for by two contributions: hindered molecular diffusion in the gel, represented by the intercept \(a\), and velocity-dependent multipath dispersion through the heterogeneous agarose network, represented by the slope \(b\). The absence of a resolvable \(v^2\) term indicates that stochastic trapping, adsorption, or long-lived immobilization events do not dominate the dispersion of these compact DNA origami monomers under these electrophoresis conditions.

\begin{figure*}[h!]
 \centering
 \includegraphics[width=\textwidth]{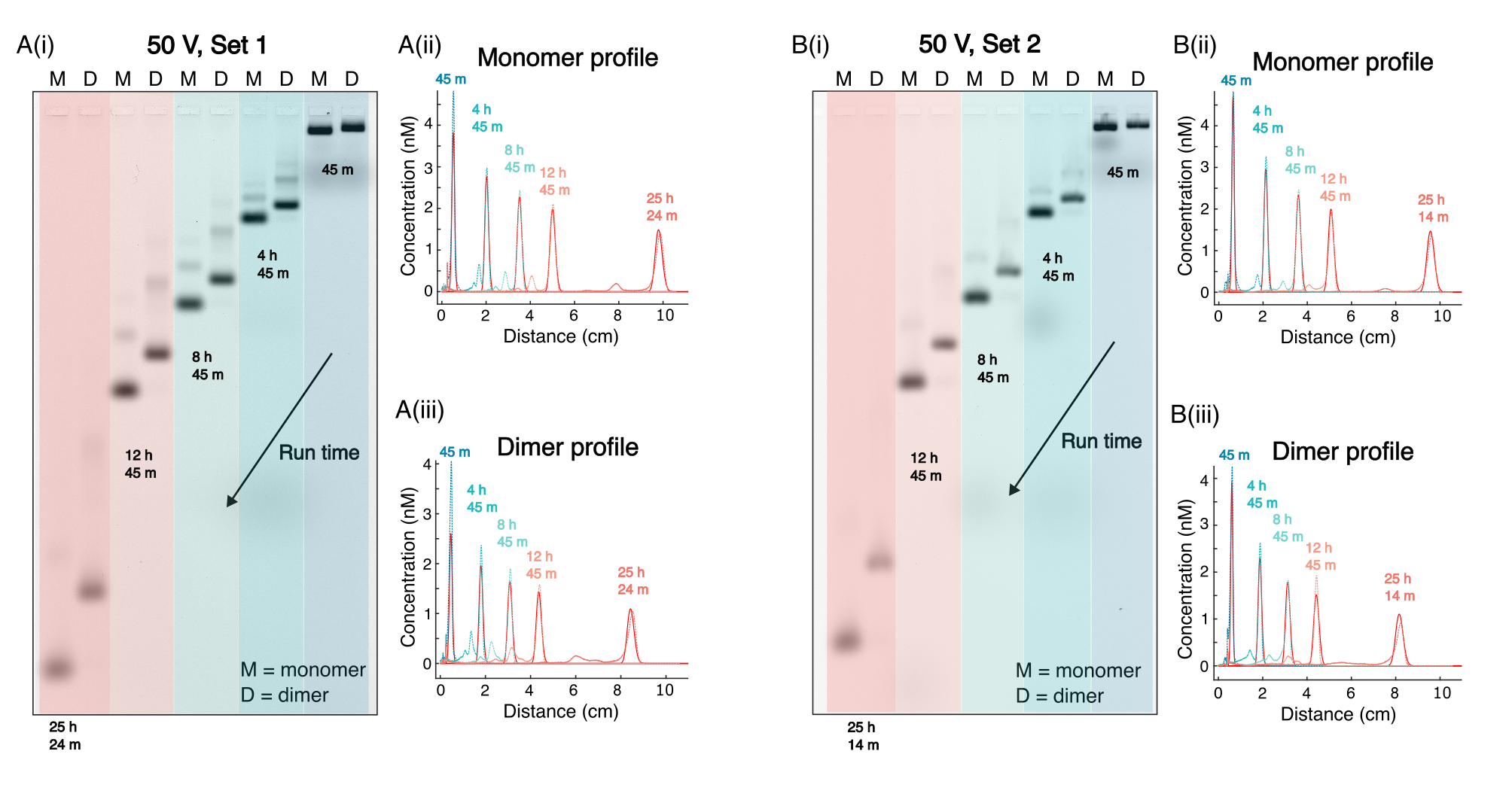}
 \caption{\textbf{Gel electrophoresis of monomer and dimer standards at 50~V.}
}
 \label{SIfig:control50V}
\end{figure*}

\begin{figure*}[h!]
 \centering
 \includegraphics[width=\textwidth]{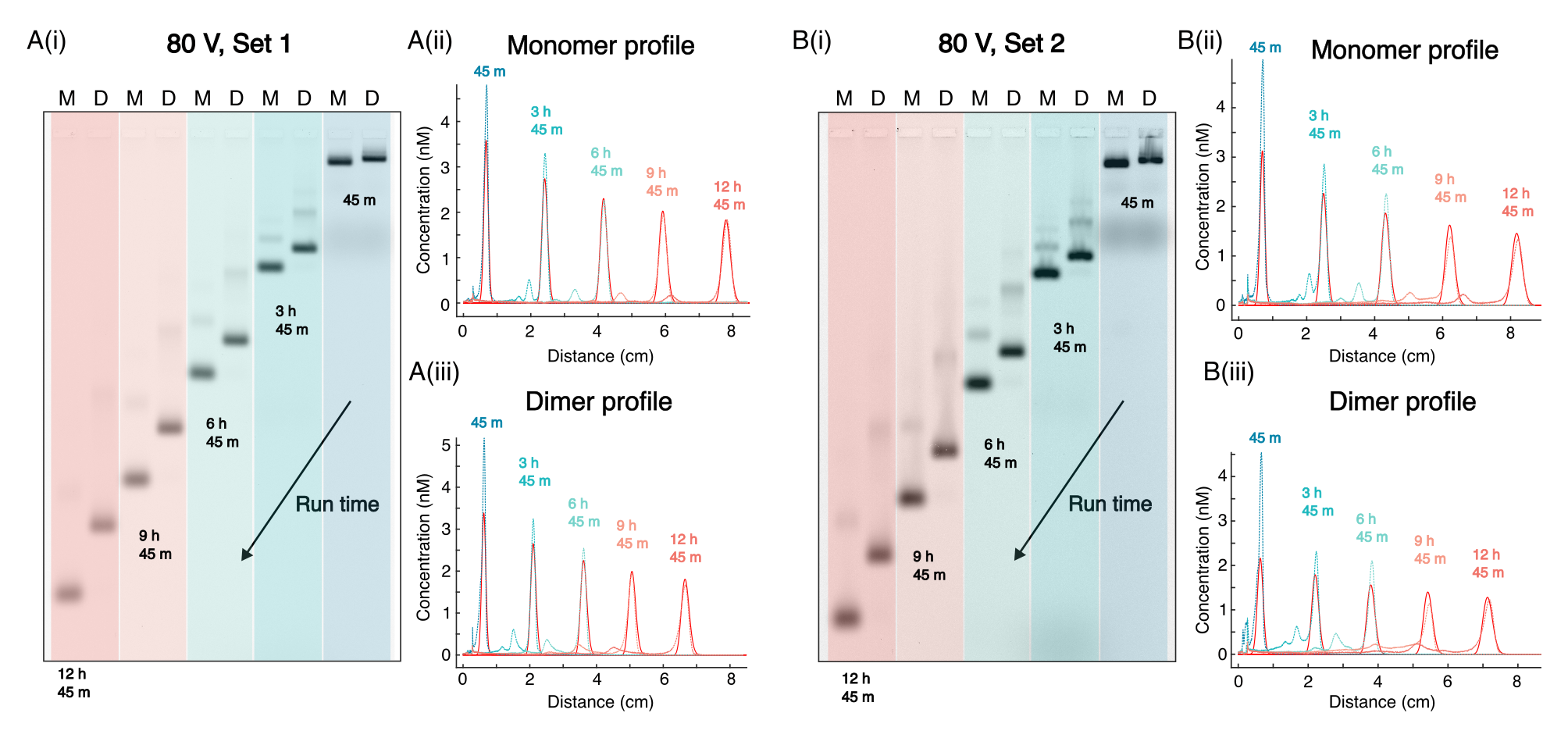}
 \caption{\textbf{Gel electrophoresis of monomer and dimer standards at 80~V.} 
}
 \label{SIfig:control80V}
\end{figure*}

\begin{figure*}[h!]
 \centering
 \includegraphics[width=\textwidth]{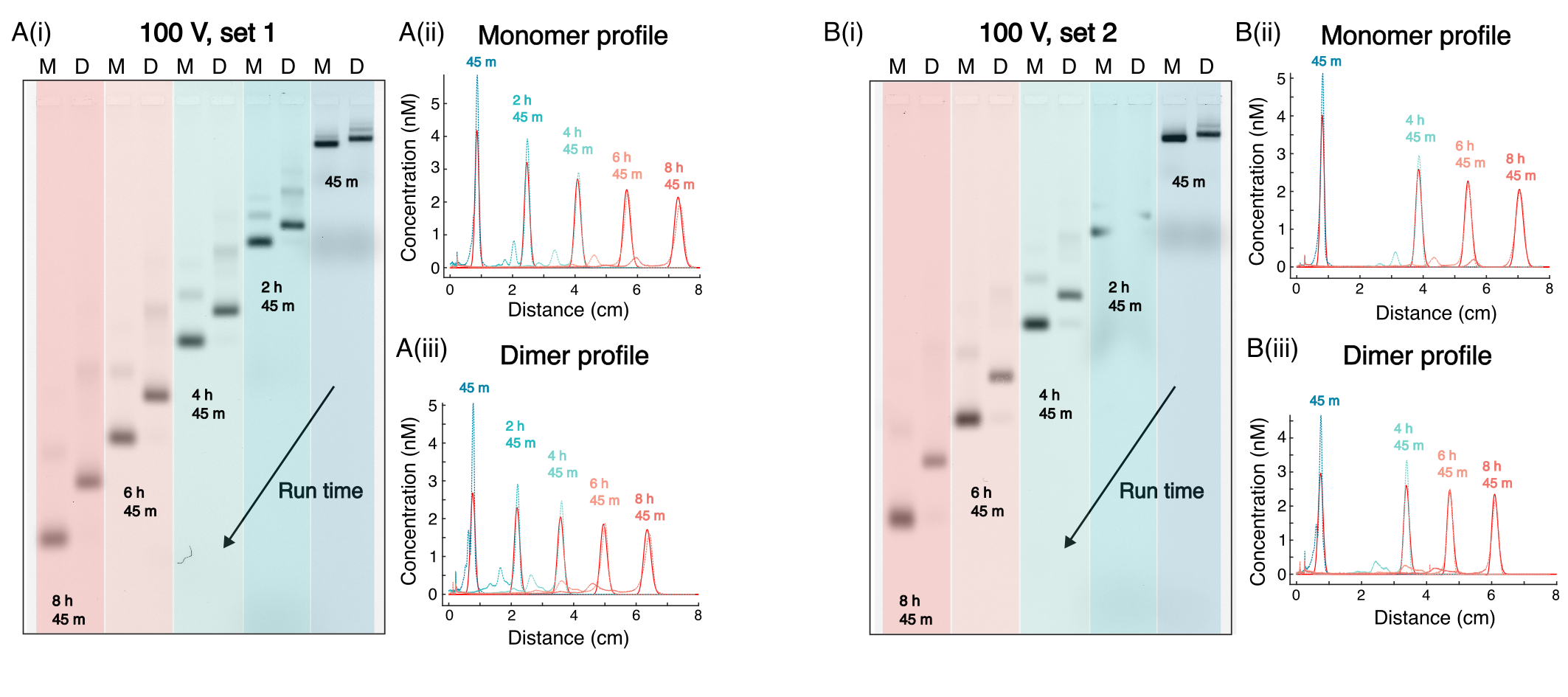}
 \caption{\textbf{Gel electrophoresis of monomer and dimer standards at 100~V.} 
}
 \label{SIfig:control100V}
\end{figure*}

\clearpage

\begin{figure*}[h!]
 \centering
  \includegraphics[width=\textwidth]{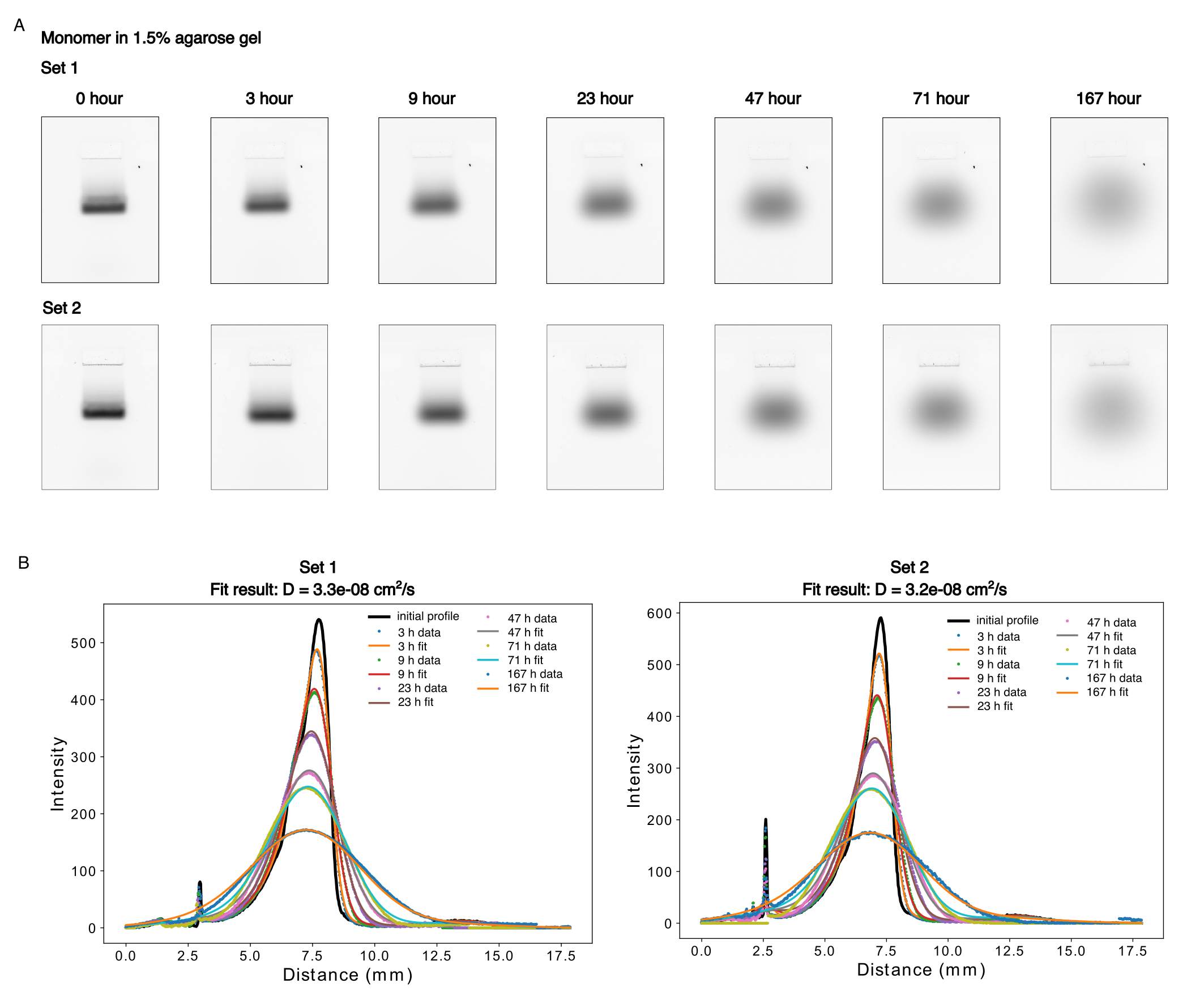}
 \caption{\textbf{Measurement of diffusion coefficient of monomer without electric field.} 
 (A) Snapshots of 1.5\% w/w agarose gel with a monomer standard band at different time points. Set~1 and set~2 represents two different lanes of the same gel. (B) Intensity profiles are fitted using diffusion equation. Solid lines and dotted lines indicate experimental profiles and fitted profiles respectively.
}
 \label{SIfig:monomer_diffusion}
\end{figure*}

\begin{figure*}[h!]
 \centering
 \includegraphics[width=\textwidth]{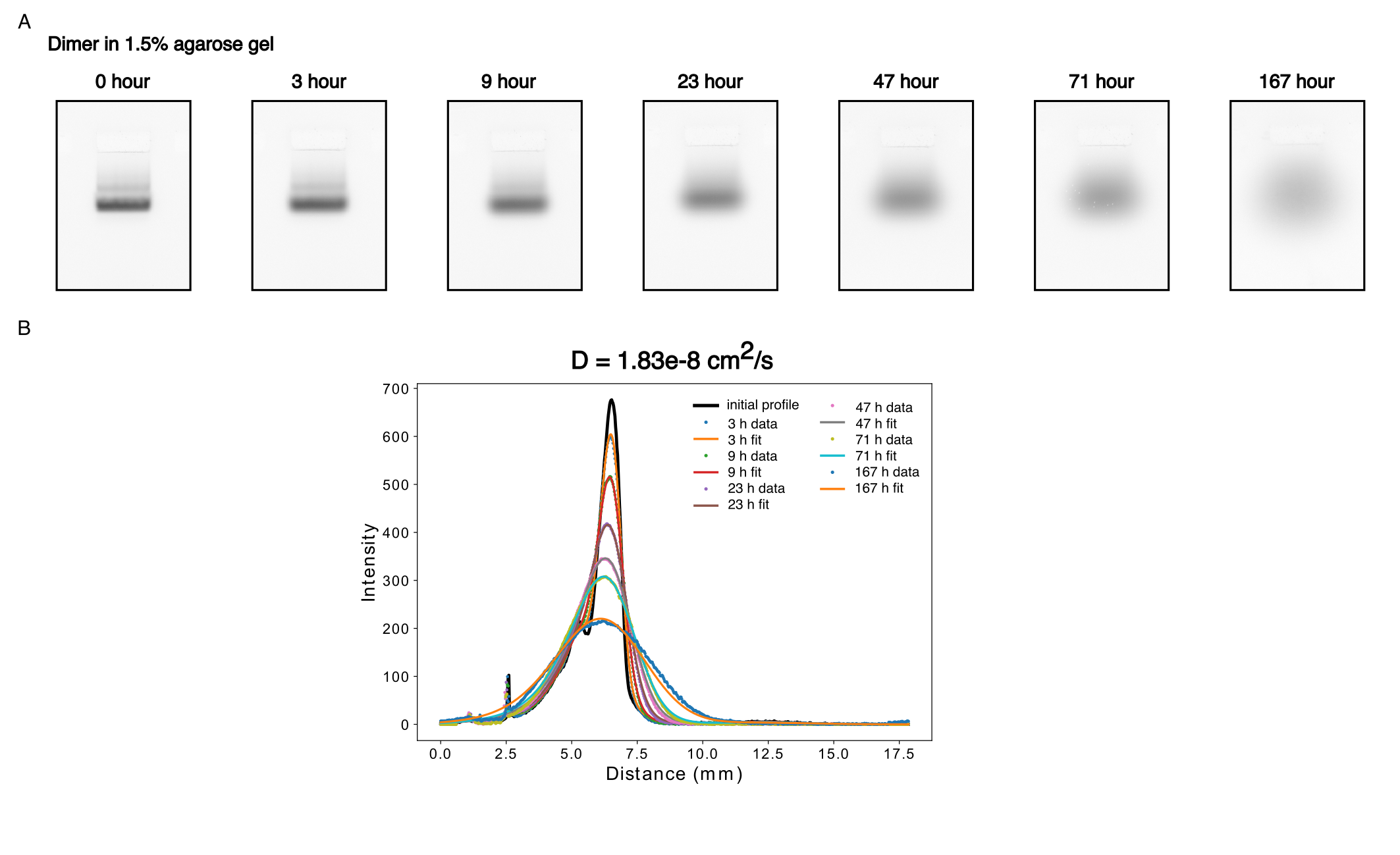}
 \caption{\textbf{Measurement of diffusion coefficient of dimer without electric field.} 
 (A) Snapshots of 1.5\% w/w agarose gel with a Dimer standard band at different time points. (B) Corresponding fluorescence intensity profiles and fits to a one-dimensional diffusion model. The black curve shows the initial profile, colored points represent subsequent measurements, and colored solid curves show the fits. The fitted diffusion coefficient is $D = 1.83 \times 10^{-8}\,\mathrm{cm^2\,s^{-1}}$. A secondary peak at smaller migration distances may arise from aggregates; the fitting model treats the signal as a single diffusing species and does not separately resolve this contribution.
}
 \label{SIfig:dimer_diffusion}
\end{figure*}


\begin{table}[h!]
\centering
\caption{
Transport parameters of monomer and dimer standards under solution, gel, and electrophoretic conditions. Solution measurements are collected using Dynamic light scattering.
The zero-field gel measurements report confined thermal diffusion in the agarose matrix, whereas the finite-voltage measurements report effective longitudinal dispersion during electrophoretic migration. Diffusion coefficients are reported in units of $10^{-7}\,\mathrm{cm^2\,s^{-1}}$ and velocities in units of $10^{-5}\,\mathrm{cm\,s^{-1}}$.
}
\label{tab:control_transport_parameters}
\begin{tabular}{|lccccc|}
\hline
Condition & Voltage (V) & $D_M$ & $D_D$ & $v_M$ & $v_D$ \\
\hline
Solution, no gel & --  & 1.3 & 0.8 & -- & -- \\
Gel, no field    & 0  & 0.3 & 0.2 & -- & -- \\
Gel electrophoresis & 50  & 1.2 & 1.0 & 10.4 & 8.9 \\
Gel electrophoresis & 80  & 1.6 & 1.4 & 16.6 & 14.3 \\
Gel electrophoresis & 100 & 1.8 & 1.1 & 21.9 & 19.0 \\
\hline
\end{tabular}
\end{table}


\clearpage
\section{Reaction--diffusion--advection model for reversible dimerization}\label{sec:Model}

\subsection{Governing PDEs}
The spatiotemporal evolution of the monomer $\rho_\text{M}(x,t)$ and dimer $\rho_\text{D}(x,t)$ concentration profiles, is described by coupled partial differential equations (PDEs):

\begin{align} \label{Eq:PDE_M}
\frac{\partial \rho_\text{M}(x,t)}{\partial t} &= D_M \frac{\partial^2 \rho_\text{M}(x,t)}{\partial x^2} - v_M \frac{\partial \rho_\text{M}(x,t)}{\partial x} - 2k_f \rho_\text{M}(x,t)^2 + 2k_r \rho_\text{D}(x,t) 
\end{align}
\begin{align} \label{Eq:PDE_D}
\frac{\partial \rho_\text{D}(x,t)}{\partial t} &= D_D \frac{\partial^2 \rho_\text{D}(x,t)}{\partial x^2} - v_D \frac{\partial \rho_\text{D}(x,t)}{\partial x} + k_f \rho_\text{M}(x,t)^2 - k_r \rho_\text{D}(x,t)
\end{align}

Here:
\begin{itemize}
\item$D_{M}$ and $D_{D}$: diffusion coefficients, 
\item$v_{M}$ and $v_{D}$: drift velocities, 
\item$k_{f}$, $k_{r}$: forward association rate constant and reverse dissociation rate constant of the dimerization reaction. 
\end{itemize}

The equations are solved numerically using a finite-difference Leapfrog scheme. Homogeneous Neumann (zero concentration-gradient) boundary conditions were applied at the computational endpoints.

\subsection{Reaction convention, equilibrium constant, and standard free energy}
The dimerization reaction is:

\begin{align}
2M \rightleftharpoons D
\end{align}

with the corresponding rate equation

\begin{align}
\frac{d\rho_\text{D}}{dt} = k_{f} \times \rho_\text{M}^2 - k_{r}\times\rho_\text{D}
\end{align}

\subsection{Mass conservation and reactive mass fraction}
Let $\rho_\text{tot}$ denote the total initial monomer concentration. Conservation requires:

\begin{align} \label{eq:mass_cons}
\rho_\text{M} + 2\times\rho_\text{D}=\rho_\text{tot}
\end{align}

To account for the presence of higher-order assemblies,  we introduce a mass correction factor, $\beta$, which we define as the fraction of $\rho_\text{tot}$ that contributes to the monomer-dimer reaction. Hence, the equation~\ref{eq:mass_cons} can be rewritten as 

\begin{align} 
\rho_\text{M} + 2\times\rho_\text{D}=\beta\rho_\text{tot}
\end{align}

If $\alpha_\text{M}$ is the monomer fraction, then:  

\begin{align}
\rho_\text{M} = \alpha_\text{M}\beta\rho_\text{tot}, \hspace{0.4in} \rho_\text{D} = (1-\alpha_\text{M})\beta \times \frac{\rho_\text{tot}}{2}
\end{align}

The equilibrium binding free energy is then expressed as:

\begin{align}
\frac{\Delta G}{k_BT}=-ln(\Gamma\times\frac{\rho_\text{D}}{\rho_\text{M}^2})
\end{align}
where $\Gamma$ is the standard reference concentration.

\subsection{Initial condition parameterization}

The model time origin (\(t=0\)) is defined by the concentration profile from the 45-minute lane. This profile is used to parameterize the initial monomer and dimer distributions. Relative to this baseline, the four later profiles correspond to nominal elapsed times of 240, 480, 720, and 1440 min.

At $t=0$, the spatial concentration profile is modeled as the sum of Gaussian peaks representing monomer and dimer populations:

\begin{align}
\rho_\text{M}(x,0)&= \frac{A_M}{\sqrt{2\pi}\sigma_M} \exp\left( -\frac{(x - x_{0,M})^2}{2\sigma_M^2} \right) \\
\rho_\text{D}(x,0) &= \frac{A_D}{\sqrt{2\pi}\sigma_D} \exp\left( -\frac{(x - x_{0,D})^2}{2\sigma_D^2} \right)
\end{align}

The Gaussian factors in Eqs. (53) and (54) are normalized to unit area, so \(A_M\) and \(A_D\) are the integrated monomer and dimer particle concentrations, respectively. Let \(Q_0=C_0V_0/(wh)\) be the total loaded monomer-equivalent amount per unit lane cross-sectional area. The fraction \(\beta\) assigns \(\beta Q_0\) to the reactive monomer–dimer population, and \(\alpha\) assigns a fraction of that reactive material to monomers. The initial Gaussian areas are therefore
\[
A_M=\alpha\beta Q_0,\qquad
A_D=\frac{(1-\alpha)\beta Q_0}{2}.
\]
The factor of \(1/2\) converts the monomer-equivalent amount assigned to dimers into dimer particle amount. Thus, the area of the total monomer-equivalent profile, \(\rho_M+2\rho_D\), is \(A_M+2A_D=\beta Q_0\).


\subsection{Nondimensionalization and Damk\"ohler number} 

To quantify the relative importance of chemical reaction and electrophoretic transport during DNA origami dimerization in agarose gels, we analyze the governing diffusion--transport--reaction equations in dimensionless form (equations~\ref{Eq:PDE_M} and \ref{Eq:PDE_D}).


To analyze the relative importance of reaction and transport processes, we introduce characteristic scales for length and time.

Let $L$ denote a characteristic migration length (for example the typical separation distance of bands in the gel). A natural transport timescale is the electrophoretic migration time

\begin{equation}
t_c = \frac{L}{v},
\end{equation}

where $v$ is a characteristic electrophoretic velocity (taken here as the monomer velocity).

We define dimensionless variables

\begin{equation}
x = L\tilde{x}, \qquad
t = \frac{L}{v}\tilde{t}.
\end{equation}

\subsubsection{Transformation of Derivatives}

Using the chain rule, the spatial and temporal derivatives transform as

\begin{equation}
\frac{\partial}{\partial x}
=
\frac{1}{L}
\frac{\partial}{\partial \tilde{x}},
\end{equation}

\begin{equation}
\frac{\partial^2}{\partial x^2}
=
\frac{1}{L^2}
\frac{\partial^2}{\partial \tilde{x}^2},
\end{equation}

\begin{equation}
\frac{\partial}{\partial t}
=
\frac{v}{L}
\frac{\partial}{\partial \tilde{t}}.
\end{equation}

\subsubsection{Dimensionless Form of the RDM Equation}

Substituting these transformations into the dimer equation gives

\begin{equation}
\frac{v}{L}\frac{\partial D}{\partial \tilde{t}}
=
D_D \frac{1}{L^2}\frac{\partial^2 D}{\partial \tilde{x}^2}
-
v_D \frac{1}{L}\frac{\partial D}{\partial \tilde{x}}
+
k_f M^2
-
k_r D .
\end{equation}

Multiplying the equation by $L/v$ yields

\begin{equation}
\frac{\partial D}{\partial \tilde{t}}
=
\frac{D_D}{vL}
\frac{\partial^2 D}{\partial \tilde{x}^2}
-
\frac{v_D}{v}
\frac{\partial D}{\partial \tilde{x}}
+
\frac{k_f L}{v} M^2
-
\frac{k_r L}{v} D .
\end{equation}

No new dimensionless quantities arise when we use monomer equation.

\subsubsection{Emergence of Dimensionless Groups}

From the dimensionless equation, several important dimensionless parameters naturally arise.

The ratio of diffusive transport to electrophoretic drift is

\begin{equation}
\frac{D_D}{vL} = \frac{1}{Pe},
\end{equation}

where $Pe = vL/D_D$ is the Péclet number.

The ratio of reaction rate to electrophoretic transport introduces the Damköhler number,

\begin{equation}
Da = \frac{k_r L}{v}.
\end{equation}
Under our experimental conditions, the effective diffusion coefficient is small compared with the product of migration velocity and gel length: $D_D \sim 10^{-7}\,\mathrm{cm^2\,s^{-1}}$, whereas $vL \sim 10^{-3}\,\mathrm{cm^2\,s^{-1}}$. Consequently, $Pe \sim 10^4 \gg 1$, indicating that electrophoretic drift dominates diffusive spreading over the characteristic migration length. In this drift-dominated regime, the Damk\"ohler number is the principal parameter used to characterize the competition between reaction and migration. Diffusion nevertheless remains important for band broadening and is retained in the fitting model. Other parameters, including the monomer--dimer velocity ratio and the equilibrium composition, also influence the profiles.

\subsubsection{Physical Interpretation}

The Damköhler number compares the characteristic timescales of reaction and transport. The electrophoretic migration time is

\begin{equation}
t_{\text{transport}} = \frac{L}{v},
\end{equation}

while the characteristic dissociation time is

\begin{equation}
t_{\text{reaction}} = \frac{1}{k_r}.
\end{equation}

Therefore

\begin{equation}
Da
=
\frac{t_{\text{transport}}}{t_{\text{reaction}}}
=
\frac{L/v}{1/k_r}
=
\frac{k_r L}{v}.
\end{equation}

This dimensionless number determines the dominant physical regime.

\begin{itemize}
\item $Da \ll 1$ : reaction-limited regime, where transport is faster than reaction and monomer and dimer peaks separate.
\item $Da \gg 1$ : transport-limited regime, where rapid interconversion causes the species to migrate with an averaged velocity.
\item $Da \sim 1$ : intermediate (Goldilocks) regime where reaction and migration occur on comparable timescales, producing band distortions that are sensitive to kinetic parameters.
\end{itemize}

This intermediate regime provides the highest sensitivity for extracting reaction kinetics from electrophoretic band evolution.

\clearpage

\section{Fitting strategy, constraints, and parameter identifiability} \label{Sec:sensitivity}

A total of 17 parameters are simultaneously fitted using MATLAB's lsqnonlin, including:
\begin{itemize}
    \item 8: Drift velocities $v_{M}(t_{i})$,  $v_{D}(t_{i})$ at four run-time points,
    \item 2: Diffusion coefficients $D_{M}$, $D_{D}$,
    \item 4: Initial condition parameters $x_{0}$, $\sigma$ for both monomer and dimer,
    \item 1: Mass correction factor $\beta$,    \item 2: Monomer fraction $\alpha_\text{M}$ and reverse rate constant $k_{r}$.
\end{itemize}

The optimization minimizes residuals between model predictions and experimental concentration profiles, producing best-fit kinetic and transport parameters.

John von Neumann is quoted as saying, ``With four parameters I can fit an elephant, and with five I can make him wiggle his trunk,'' hence it is reasonable that the reader feels that 17 fitting parameters is excessive and it is sensible to question the sensitivity of our results. Here we describe how we chose what to fit and how we think about the results.

The data set consists of a set of concentration profiles $\rho(x_j,t_i)$ with $j \in \{1,2,\ldots,1000\}$ and $i \in \{1,2,3,4\}$. Not all these data points represent independent features to be fitted.  A conservative approximation is that 10 - 50 spatial points are needed to define a feature, whether it be a peak or other characteristic shape, which reduces the number of independent features to be fitted  from 5000 to between 100-500, which still is a lot more than 17. The point is that there are a lot of features to fit with the 17 parameters. 

Start with the 8 velocities, arising from 4 non-zero time points, each with a monomer and dimer velocity. Each one of these is constrained by the controls, which are run alongside each sample. So independent of the fit, we have a very good a priori guess about the monomer and dimer diffusions and velocities. Note that during optimization we let the velocities vary from lane to lane. This is because the velocity is a very important parameter to get correct to minimize $\chi^2$. When we forced the velocities of each species to be the same in all lanes, the $\chi^2$ became large. Small inhomogeneities in the electric field in the gel lead to small speed variations lane to lane, justifying the need to optimize the velocity in each lane rather than globally. The situation is less severe for the diffusion constants because the chemical reaction distorts the monomer and dimer peaks more than diffusion. Thus we don't account for lane variations to the diffusion constant. Thus the use of standards put tight a priori constraints on the fitting range for 10 of the 17 fitting parameters. 

The next 4 fitting parameters are the positions and widths of the monomer and dimer at the beginning of the experiment. We feel there isn't a lot of wiggle room here. Basically the monomer and dimer sit on top of each other and have similar widths. 

The mass correction factor, $\beta$, accounts for the aggregates. The reaction-diffusion-advection model accounts for the monomer-dimer but does not include an unknown amount of aggregates. It is impossible to tell how much aggregates there are in the concentration profile of the earliest time trace, but by the last time trace, the aggregates have separated from the monomers and dimers. Thus the fit can sensitively estimate $\beta$.

Finally, the model must use just two parameters, monomer fraction $\alpha_\text{M}$ and reverse rate constant $k_{r}$, to fit all the features associated with reaction, which are very clearly evident in the late time profiles by qualitatively comparing the profiles of the non-reactive controls against the reactive samples.

\begin{table}[h!]
\centering
\begin{tabular}{|c|c|c|}
\hline
\textbf{Fitting parameters} & \textbf{Control} & \textbf{Reactive} \\
\hline
$D_{M}$ (cm\textsuperscript{2}/s) $\times 10^{-7}$   & 1.5$^{\ast}$ & 1.2 \\
\hline
$D_{D}$ (cm\textsuperscript{2}/s) $\times 10^{-7}$   & 1.5$^{\ast}$ & 1.5$^{\ast}$ \\
\hline
$v_{M}(t_{i})$ (cm/s) $\times 10^{-5}$   & 9.8 & 9.7 \\
\hline
$v_{M}(t_{ii})$ (cm/s) $\times 10^{-5}$  & 9.7 & 9.6 \\
\hline
$v_{M}(t_{iii})$ (cm/s) $\times 10^{-5}$ & 9.8 & 9.7 \\
\hline
$v_{M}(t_{iv})$ (cm/s) $\times 10^{-5}$  & 9.9 & 9.8 \\
\hline
$v_{D}(t_{i})$ (cm/s) $\times 10^{-5}$   & 8.7 & 8.6 \\
\hline
$v_{D}(t_{ii})$ (cm/s) $\times 10^{-5}$  & 8.5 & 8.5 \\
\hline
$v_{D}(t_{iii})$ (cm/s) $\times 10^{-5}$ & 8.6 & 8.5 \\
\hline
$v_{D}(t_{iv})$ (cm/s) $\times 10^{-5}$  & 8.5 & 8.5 \\
\hline
$x_{0,M}$ (cm) & 0.51 & 0.50 \\
\hline
$x_{0,D}$ (cm) & 0.43 & 0.45 \\
\hline
$\sigma_{M}$ (cm) & 0.04 & 0.04 \\
\hline
$\sigma_{D}$ (cm) & 0.05 & 0.06 \\
\hline
$\beta$ & 0.77 & 0.76 \\
\hline
$\alpha_{M}$ & 0.6 & 0.4 \\
\hline
$k_{r}$ (s\textsuperscript{-1}) $\times 10^{-6}$ & -- & 9.6 \\
\hline
\end{tabular}
\caption{\textbf{Fitting parameters for control and reactive sample using reaction-diffusion-advection model} Here we show all the fitted values of 17 parameters for a reactive and control sample at $28^\circ$C. See fitted profiles on Fig.~5B from the main text. The ${\ast}$ and ${\dag}$ symbols represent the upper bound and lower bound of the fitting range respectively.}
\label{table:fittingvelocities}
\end{table}

\newpage

\subsection{Simulation-based sensitivity and identifiability tests}

We assessed parameter identifiability by fitting synthetic
reaction--diffusion--advection profiles with known generating parameters.
Five noiseless datasets were generated with
$k_r = [1,5,10,25,100]\times10^{-6}\,\mathrm{s^{-1}}$,
monomer fraction $\alpha=0.5$, mass correction factor $\beta=0.7$,
initial concentration $C_0=9\,\mathrm{nM}$, and diffusion coefficients
$D_{\mathrm{m}}=D_{\mathrm{D}}=10^{-11}\,\mathrm{m^2\,s^{-1}}$.
Both initial Gaussian profiles had centers of $0.005\,\mathrm{m}$
and widths of $0.0005\,\mathrm{m}$. The domain length, loading volume,
and gel cross-sectional area were $0.13\,\mathrm{m}$,
$6\,\mu\mathrm{L}$, and
$(0.004\times0.001)\,\mathrm{m^2}$, respectively.
No aggregate contribution was included.

Species- and lane-specific velocities were generated with 4\% variability.
The same four-lane velocity realization was used at all five rates and
preserved across noise repeats
(Table~\ref{table:generating_velocity}).
Velocities remained free during fitting. Thus, the analysis isolates
profile-noise effects conditional on this velocity realization.

\begin{table}[h!]
\centering
\begin{tabular}{|c|c|c|}
\hline
\textbf{Lane/time} & \textbf{Monomer velocity} & \textbf{Dimer velocity} \\
\hline
1/240 min & 1.2175 & 1.1729 \\
\hline
2/480 min  & 1.2121 & 1.0702 \\
\hline
3/720 min & 1.2077 & 1.0943 \\
\hline
4/1440 min & 1.222 & 1.1280 \\
\hline
\end{tabular}
\caption{\textbf{Generating velocities shared by the five selected datasets. Values are in $10^{-6}$ m/s.} 
}
\label{table:generating_velocity}
\end{table}

Each dataset contained an initial profile and four later profiles at
nominal times of 240, 480, 720, and 1440~min, with 414 spatial observations
per profile and 2070 observations in total.
Independent, zero-mean Gaussian noise was added at every spatial position,
including the initial profile:
\begin{equation}
y_{ij}^{\mathrm{obs}}
=
y_{ij}^{0}+\sigma_j Z_{ij},
\qquad
\sigma_j=f\max_i|y_{ij}^{0}|,
\qquad
Z_{ij}\sim\mathcal{N}(0,1),
\end{equation}
where $y_{ij}^{0}$ is the noiseless intensity and
$f=0.01$ or $0.05$. Noise was therefore relative to each profile's
absolute peak, rather than its local intensity. Negative observations
were retained.

Ten independent standardized noise arrays were generated per rate.
Each array was scaled by both noise amplitudes, pairing the 1\% and
5\% comparisons. Arrays were independent across rates and repeats,
giving $5\times2\times10=100$ noisy datasets.

Seventeen parameters were fitted: two diffusion coefficients, two
initial centers, two initial widths, monomer fraction $\alpha$,
eight species- and lane-specific velocities, mass correction factor $\beta$,
and dissociation rate $k_r$. The initial concentration and loading
geometry were fixed, and the association rate was calculated from
$\alpha$, $k_r$, and $C_0$. All fits used the same starting vector and bounds
(Table~\ref{tab:initial_guesses_bounds}).

\begin{table}[h!]
\centering
\begin{tabular}{|l|c|c|c|}
\hline
\textbf{Parameter} & \textbf{Initial guess} & \textbf{Lower bound} & \textbf{Upper bound} \\
\hline
$D_{\mathrm{m}}, D_{\mathrm{D}}$ ($\mathrm{m^2\,s^{-1}}$)
& $1.0 \times 10^{-11}$ & $8.0 \times 10^{-12}$ & $1.2 \times 10^{-11}$ \\
\hline
Initial centers ($\mathrm{m}$)
& 0.005 & 0.003 & 0.008 \\
\hline
Initial widths ($\mathrm{m}$)
& 0.0005 & 0.0002 & 0.0015 \\
\hline
Monomer fraction $\alpha$
& 0.8 & 0.05 & 0.95 \\
\hline
$v_{\mathrm{m}}$ per lane ($\mathrm{m\,s^{-1}}$)
& $1.21 \times 10^{-6}$ & $1.0 \times 10^{-6}$ & $1.5 \times 10^{-6}$ \\
\hline
$v_{\mathrm{D}}$ per lane ($\mathrm{m\,s^{-1}}$)
& $1.12 \times 10^{-6}$ & $0.9 \times 10^{-6}$ & $1.34 \times 10^{-6}$ \\
\hline
mass correction factor $\beta$
& 0.8 & 0.2 & 1.0 \\
\hline
$k_r$ ($\mathrm{s^{-1}}$)
& $10^{-5}$ & $10^{-8}$ & $10^{-3}$ \\
\hline
\end{tabular}
\caption{\textbf{Common initial guesses and bounds.}
Repeated species/lane parameters share the listed settings.}
\label{tab:initial_guesses_bounds}
\end{table}

Bounded nonlinear least squares minimized
\begin{equation}
\chi^2
=
\sum_j\sum_i
\left[
\frac{y_{ij}^{\mathrm{obs}}-y_{ij}^{\mathrm{pred}}}{\sigma_j}
\right]^2,
\end{equation}
using the known noise standard deviation of each profile.
All five profiles contributed to this weighted objective.

Representative fits at 1440~min for noise repeat~1 at
$k_r=1$, $10$, and $100\times10^{-6}\,\mathrm{s^{-1}}$
are shown in
Fig.~\ref{SIfig:sensitivity_profile}.
These examples were selected in advance to span the rate range.
Observations were neither averaged nor smoothed.

\begin{figure*}[h!]
 \centering
 \includegraphics[width=0.9\textwidth]{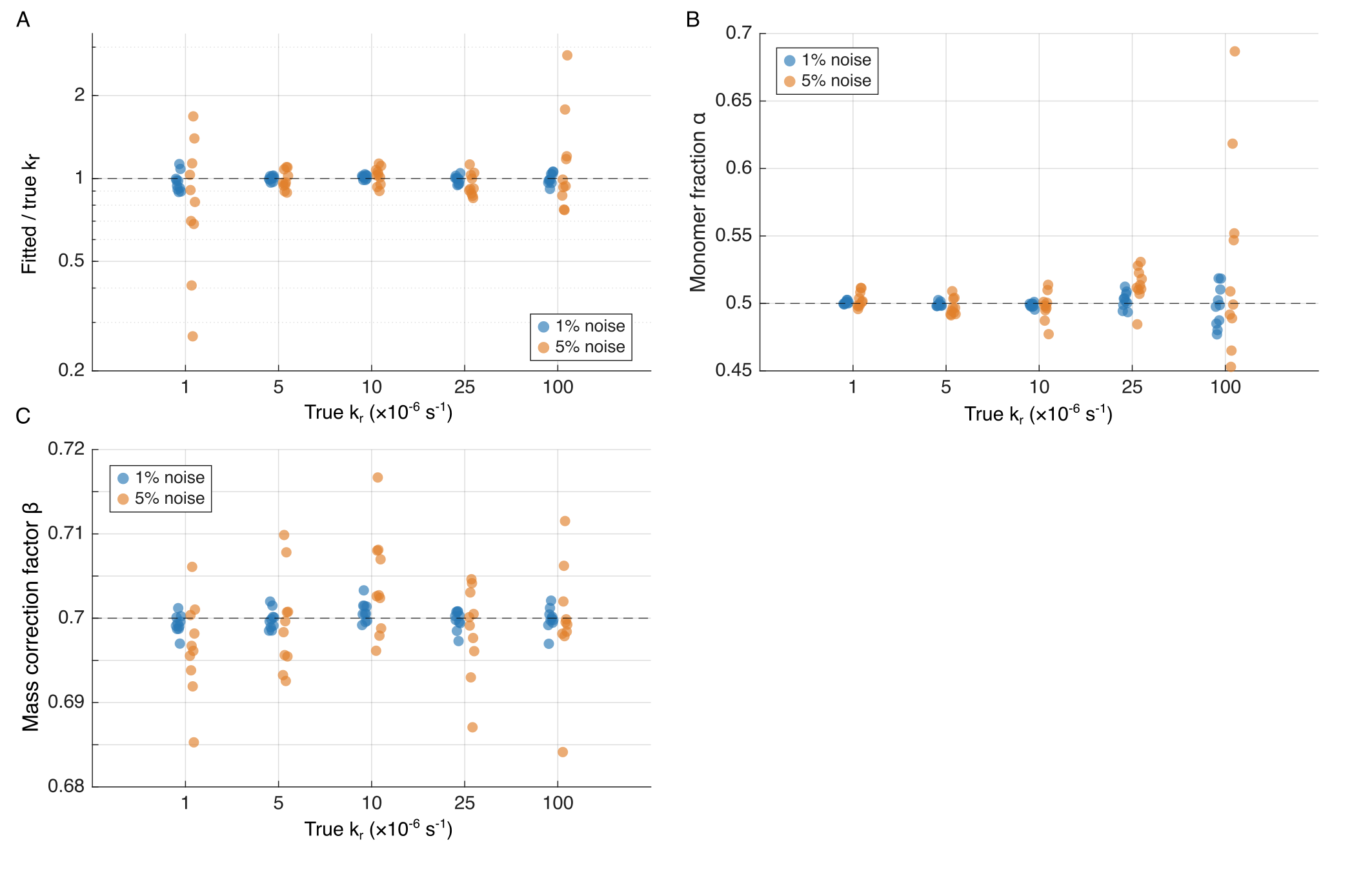}
\caption{\textbf{Parameter recovery across noise realizations.}
Fitted-to-true dissociation-rate ratios (A), fitted monomer fractions
$\alpha$ (B), and fitted mass correction factors $\beta$ (C) are plotted
against the generating dissociation rate.
Each point represents one fit; blue and orange indicate 1\%
and 5\% noise, respectively.
Dashed lines mark the generating values.
Each rate--noise condition contains ten repeats.}
 \label{SIfig:sensitivity_noise_recovery}
\end{figure*}

Figure~\ref{SIfig:sensitivity_noise_recovery} and
Table~\ref{tab:rate_recovery} summarize all 100 common-start fits.
At 1\% noise, median fitted-to-true rate ratios ranged from
0.961 to 1.014. At 5\% noise, the slowest and fastest rates showed
the greatest dispersion, with observed ratios of 0.267--1.682
and 0.768--2.802, respectively.
The standard deviation of the fitted-to-true ratio, multiplied by 100,
was below 10\% at the three intermediate rates but exceeded 40\%
at both extremes. These ranges summarize ten estimates per condition.

\begin{table}[h!]
\centering
\small
\begin{tabular}{|c|c|c|c|c|c|}
\hline
\shortstack{\textbf{True $k_r$}\\
($10^{-6}\,\mathrm{s^{-1}}$)}
& \textbf{Noise}
& \textbf{Median ratio}
& \textbf{Min--max ratio}
& \shortstack{\textbf{SD of ratio}\\($\times 100$)}
& \shortstack{\textbf{Other-bound}\\\textbf{fits / 10}} \\
\hline
1   & 1\% & 0.961 & 0.893--1.128 & 7.91  & 0 \\
\hline
1   & 5\% & 0.865 & 0.267--1.682 & 43.03 & 3 \\
\hline
5   & 1\% & 1.000 & 0.966--1.024 & 1.99  & 0 \\
\hline
5   & 5\% & 0.966 & 0.889--1.100 & 7.95  & 1 \\
\hline
10  & 1\% & 1.014 & 0.987--1.036 & 1.65  & 0 \\
\hline
10  & 5\% & 1.031 & 0.901--1.133 & 7.63  & 2 \\
\hline
25  & 1\% & 1.000 & 0.946--1.046 & 3.18  & 0 \\
\hline
25  & 5\% & 0.918 & 0.849--1.125 & 9.11  & 4 \\
\hline
100 & 1\% & 0.989 & 0.916--1.058 & 4.64  & 1 \\
\hline
100 & 5\% & 0.965 & 0.768--2.802 & 62.94 & 9 \\
\hline
\end{tabular}
\caption{\textbf{Rate recovery by noise level.}
Ratio = fitted / generating $k_r$.
SD $\times 100$ is expressed relative to the true rate,
not relative to the fitted mean.}
\label{tab:rate_recovery}
\end{table}

All 100 fits returned positive exit flags, and none placed $k_r$
at a fitting bound. Other parameters reached a bound in 20 fits,
including nine of ten fits at the highest rate with 5\% noise.
Positive exit flags indicate numerical convergence, but do not
establish global optimality.

Monomer-fraction and mass correction factor recovery are summarized in
Table~\ref{tab:monomer_scaling_recovery}.
For intermediate rates of $1$--$25\times10^{-6}\,\mathrm{s^{-1}}$,
fitted $\alpha$ values remained close to the generating value of 0.5;
the combined observed range at 5\% noise was 0.4772--0.5307.
At $100\times10^{-6}\,\mathrm{s^{-1}}$, this range widened to
0.4530--0.6868. This is expected because for fast reaction rate both monomer and dimer peaks merge to a single peak, resulting in harder for the model to extract the monomer fraction accurately. Median mass correction factors remained close to the generating value of 0.7 across all conditions.

\begin{table}[h!]
\centering
\small
\begin{tabular}{|c|c|c|c|}
\hline
\shortstack{\textbf{True $k_r$}\\
($10^{-6}\,\mathrm{s^{-1}}$)}
& \shortstack{\textbf{Median $\alpha$}\\
\textbf{1\% / 5\%}}
& \shortstack{\textbf{Observed $\alpha$ range}\\
\textbf{1\% / 5\%}}
& \shortstack{\textbf{Median $\beta$}\\
\textbf{1\% / 5\%}} \\
\hline
1
& 0.5005 / 0.5013
& 0.4993--0.5026 / 0.4958--0.5115
& 0.6992 / 0.6964 \\
\hline
5
& 0.4986 / 0.4956
& 0.4980--0.5025 / 0.4912--0.5091
& 0.6998 / 0.6990 \\
\hline
10
& 0.4985 / 0.4983
& 0.4954--0.5011 / 0.4772--0.5138
& 0.7005 / 0.7027 \\
\hline
25
& 0.5024 / 0.5126
& 0.4935--0.5124 / 0.4845--0.5307
& 0.7000 / 0.6996 \\
\hline
100
& 0.4982 / 0.5040
& 0.4771--0.5186 / 0.4530--0.6868
& 0.6999 / 0.6994 \\
\hline
\end{tabular}
\caption{\textbf{Monomer-fraction and mass correction factor recovery.}
Generating values are $\alpha = 0.5$ and $\beta = 0.7$.}
\label{tab:monomer_scaling_recovery}
\end{table}

\subsection{Joint profile-likelihood landscapes}

Joint profile-likelihood landscapes were calculated for noise repeat~1
at each rate and noise level, giving ten landscapes.
At each tested $(\alpha,k_r)$ pair, these two parameters were fixed
and the remaining 15 parameters were reoptimized within the original
bounds. We calculated
\begin{equation}
\Delta\chi^2(\alpha,k_r)
=
\chi^2_{\mathrm{profile}}(\alpha,k_r)-\chi^2_{\min},
\end{equation}
where $\chi^2_{\min}$ is the lowest objective found when all
17 parameters were free.
Initial $9\times9$ grids were extended where needed, yielding
962 grid-point fits.

The nominal joint 95\% region was defined by
$\Delta\chi^2\leq5.991$, using the asymptotic likelihood-ratio
threshold for two jointly tested parameters~\cite{wilks1938large}.
The color landscapes also show the nominal 68\% contour at
$\Delta\chi^2=2.30$.
These regions describe uncertainty for individual noisy realizations;
they are not averages over the ten repeats.

\begin{figure*}[h!]
 \centering
 \includegraphics[width=\textwidth]{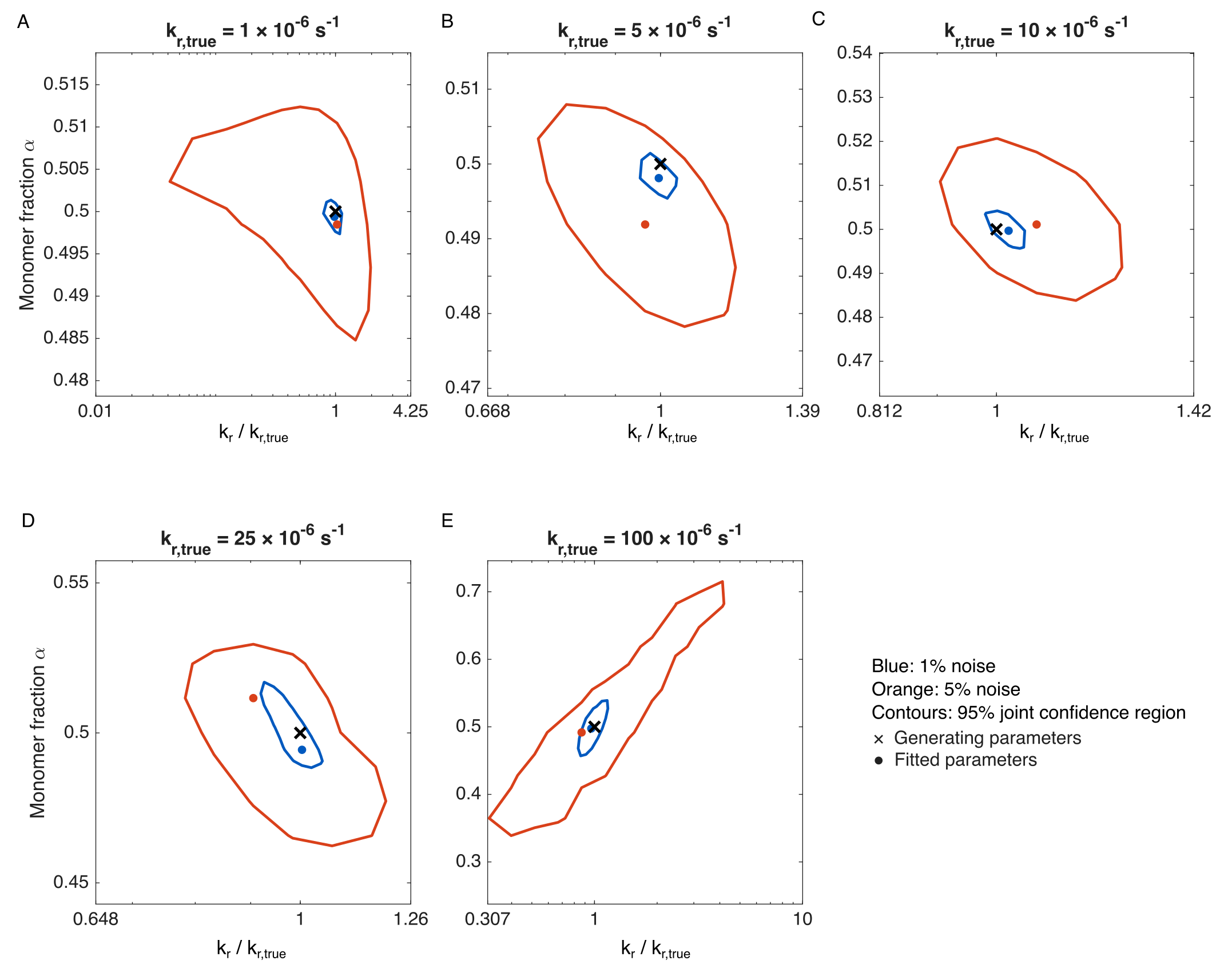}
\caption{\textbf{Joint profile-likelihood contours for
$\alpha$ and $k_r$.}
Panels~(A)--(E) correspond to generating rates of
$[1,5,10,25,100]\times10^{-6}\,\mathrm{s^{-1}}$.
Blue and orange contours show the nominal joint 95\% regions
($\Delta\chi^2\leq5.991$) for 1\% and 5\% noise, respectively,
using noise repeat~1.
Crosses mark generating parameters, and colored dots mark
unrestricted reference estimates.
Axes are shared between noise levels within each panel;
axis ranges differ between panels.}
 \label{SIfig:sensitivity_joint_regions}
\end{figure*}

\begin{figure*}[h!]
\centering
\includegraphics[width=0.9\textwidth]{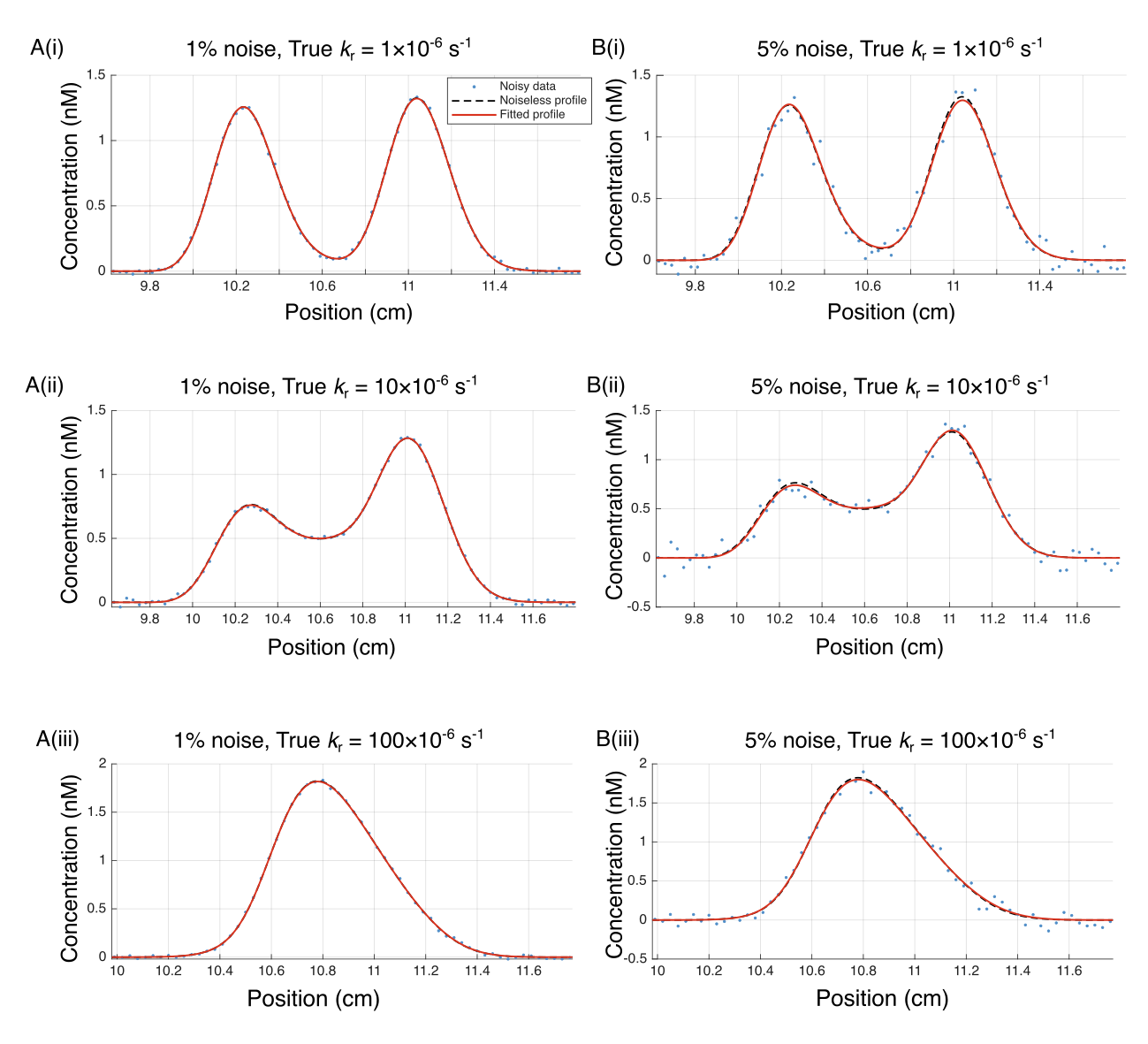}
\caption{\textbf{Representative noisy profile fits at 1440 min (lane 4), generated at different dissociation rate constants.}
Noise repeat~1 is shown at 1\% noise (A) and 5\% noise (B).
Rows~(\textit{i})--(\textit{iii}) show the synthetic profiles generated at $k_r=1\times10^{-6}\,\mathrm{s^{-1}}$, $k_r=10\times10^{-6}\,\mathrm{s^{-1}}$ and $k_r=100\times10^{-6}\,\mathrm{s^{-1}}$ respectively.
Points indicate noisy observations, black dashed lines indicate
noiseless profiles, and red solid lines indicate fitted profiles.}
\label{SIfig:sensitivity_profile}
\end{figure*}

Figure~\ref{SIfig:sensitivity_joint_regions} compares the nominal 95\% contours
at both noise levels on shared axes within each rate panel.
The horizontal coordinate is $k_r/k_{r,\mathrm{true}}$, and the
vertical coordinate is $\alpha$. Crosses mark the generating
parameters, while circles or colored dots mark the unrestricted
reference estimates.

Broader regions at 5\% noise indicate reduced precision.
Tilted or elongated regions indicate that changes in $\alpha$ and
$k_r$, together with adjustments of the other fitted parameters,
can produce similarly good fits.
The broader regions at the extreme rates are consistent with their
greater recovery dispersion, indicating poorer practical
identifiability under the tested conditions.
At the slowest rate, profiles retain largely separated peaks,
whereas at the fastest rate they approach a single peak.
These limiting behaviors provide fewer constraints on the reaction
parameters over the observation window.

The noise-based recovery tests and joint profile-likelihood landscapes
indicate that kinetic parameters are most precisely constrained at
intermediate dissociation rates under the tested conditions.
This behavior is consistent with the competition between reaction
and electrophoretic transport, characterized by the Damk\"ohler number
$Da=k_rL/v_M$. Using $L=0.125\,\mathrm{m}$ and
$v_M=1.21\times10^{-6}\,\mathrm{m\,s^{-1}}$ gives
$Da\approx0.1$, $1$, and $10$ for
$k_r=10^{-6}$, $10^{-5}$, and $10^{-4}\,\mathrm{s^{-1}}$,
respectively. Near $Da\sim1$, reaction and transport occur on
comparable timescales, producing evolving profile shapes that
provide stronger constraints on the kinetic parameters.
At the slow and fast extremes, largely separated peaks and
rapidly interconverting single-peak profiles, respectively,
provide weaker kinetic constraints, resulting in greater
rate dispersion and broader joint uncertainty regions.
Thus, the improved practical identifiability at intermediate
rates is consistent with enhanced kinetic sensitivity near
$Da\sim1$, although parameter compensation and measurement
noise also influence the precision of the recovered estimates.

\clearpage

\clearpage

\clearpage



\clearpage

\clearpage\subsection{Experimental detection limit for reaction rates}
\label{sec:experimental_detection_limit}

The preceding sensitivity analysis quantifies the uncertainty in the fitted reaction rates arising from noise in synthetic concentration profiles. To assess the influence of systematic errors in the experimental measurements, we applied the reaction--diffusion--advection model to the nonreactive monomer and dimer standards, allowing the reaction parameters to vary during fitting.

\begin{figure*}[htbp]
    \centering
    \includegraphics[width=0.6\textwidth]{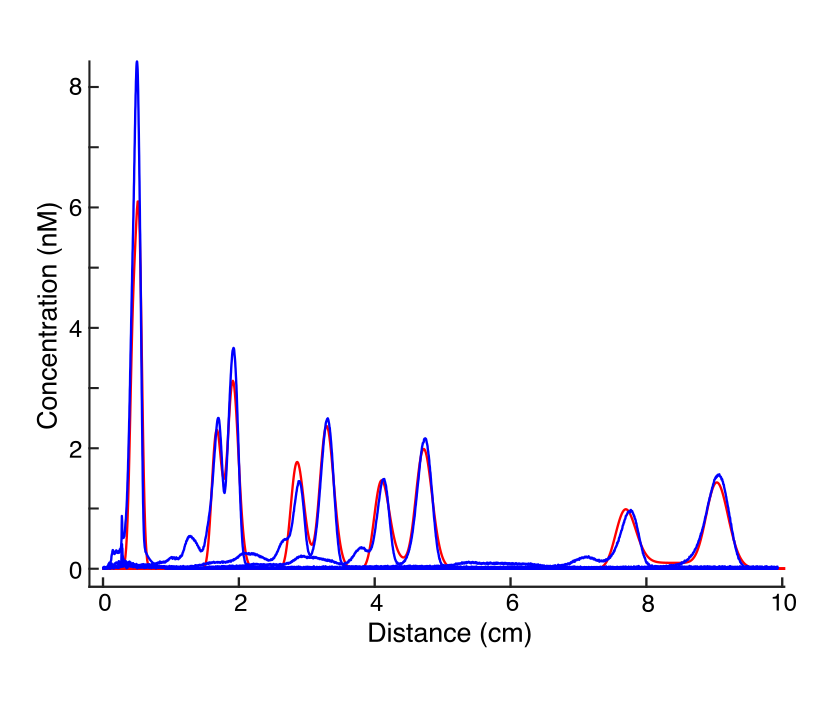}
    \caption{\textbf{Estimation of apparent reaction rates using nonreactive controls.} Concentration profiles of monomer and dimer standards measured in 1.5\% agarose at 50~V and $28^{\circ}$C and fitted using the reaction--diffusion--advection model with nonzero reaction rates permitted. The fit yields apparent rate constants of $k_f=240~\mathrm{M^{-1}s^{-1}}$ and $k_r=2.6\times10^{-6}~\mathrm{s^{-1}}$.}
    \label{SIfig:control_as_reactive}
\end{figure*}

For a control sample run in 1.5\% agarose at 50~V and $28^{\circ}$C, the fit yielded apparent reaction rate constants of
\[
k_f = 240~\mathrm{M^{-1}s^{-1}}
\]
and
\[
k_r = 2.6\times10^{-6}~\mathrm{s^{-1}}.
\]
The corresponding fitted concentration profiles are shown in Fig.~\ref{SIfig:control_as_reactive}. Since the control species do not appreciably interconvert, these nonzero fitted rates reflect experimental uncertainties and limitations of the fitting model rather than chemical interconversion.

The apparent dissociation rate corresponds to a characteristic time of approximately 107~h, considerably longer than the experimental duration of approximately 24~h. This result provides an empirical estimate of the scale of spurious reaction rates that can arise when fitting experimental concentration profiles, rather than a statistical detection threshold. For comparison, the smallest dissociation rate measured for the reactive samples was $5.3\times10^{-6}~\mathrm{s^{-1}}$ at $26^{\circ}$C, approximately twice the apparent rate obtained from the nonreactive control. Systematic uncertainties are therefore particularly important when interpreting the slowest measured reaction rates.

\clearpage
\section{Aggregate treatment and robustness of gel fits} \label{sec:aggregate}



Additional, slower-migrating peaks in the experimental profiles suggest
the presence of larger aggregates. We therefore tested how an unmodeled
aggregate component affects parameter recovery using the two-species
monomer--dimer model. No measurement noise was added, allowing us to
isolate systematic errors arising from the additional species.

Synthetic monomer--dimer profiles were generated using the legacy model
with $k_r=10^{-5}$~s$^{-1}$, monomer fraction $\alpha=0.5$, mass correction factor $\beta=0.7$, and initial concentration $9$~nM (Fig.~\ref{SIfig:aggregate_synthetic}). The remaining
parameters and the original lane-specific velocities, generated with
4\% variability (table~\ref{table:generating_velocity}), were retained from the preceding analysis.

A stable, nonreacting aggregate component was added to these profiles.
Its initial Gaussian center and width matched those of the
monomer--dimer component, and its diffusion coefficient was
$D_A=5\times10^{-12}$~m$^2$\,s$^{-1}$. Its velocity in lane $j$ was
\begin{equation}
v_{A,j}=\rho v_{D,j},
\end{equation}
where $v_{D,j}$ is the generating dimer velocity and
$\rho=0.80$, $0.95$, or $0.99$. Increasing $\rho$ increased the
overlap between the aggregate and dimer peaks. The aggregate evolved
by advection and diffusion without exchanging material with the
monomer--dimer population.

The aggregate contribution was defined as the fraction of the initial
integrated signal,
\begin{equation}
g_A=
\frac{\int I_A(x,0)\,dx}
{\int \left[I_{MD}(x,0)+I_A(x,0)\right]\,dx},
\end{equation}
with $g_A=0$, $0.02$, $0.05$, $0.10$, $0.20$, and $0.30$.
The original monomer--dimer component remained unchanged as aggregate
signal was added. A shared aggregate-free control and the fifteen
aggregate-containing conditions yielded 16 distinct datasets.

\begin{figure*}[h!]
 \centering
 \includegraphics[width=0.8\textwidth]{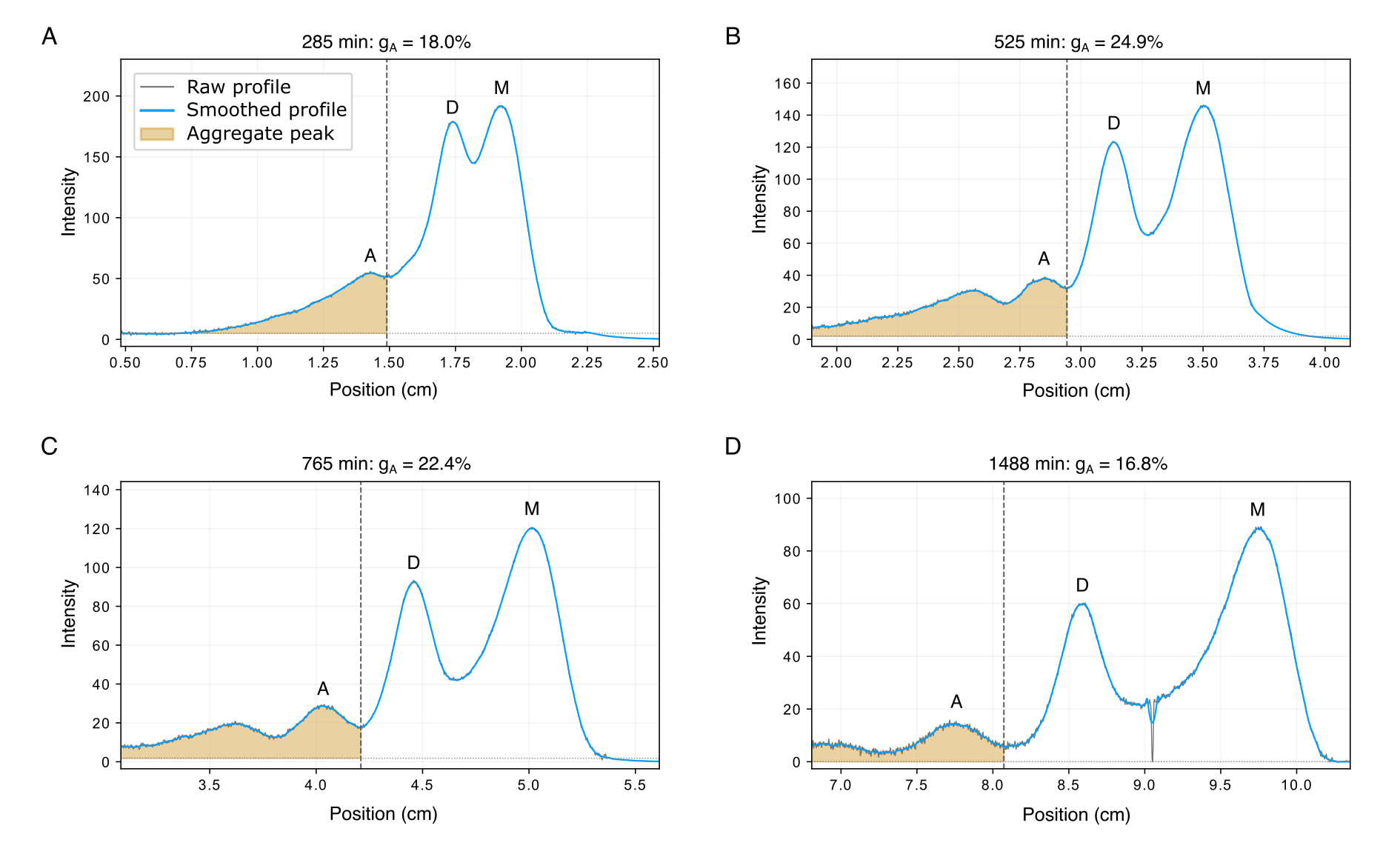}
\caption{\textbf{Estimation of aggregate-associated signal in experimental electrophoretic profiles.}
(A--D) Intensity profiles at 240, 480, 720, and 1443~min,
respectively. Gray curves show the supplied experimental profiles from Fig.~5C (reactive sample).
Blue curves show smoothed profiles used to locate
peaks and integration boundaries. Labels A, D, and M indicate the aggregate, dimer, and monomer peaks, respectively. Vertical dashed lines mark the local minimum separating the slower
aggregate-associated region from the dimer peak. Gold shading indicates the region integrated after background subtraction. Integration of the unsmoothed profiles yielded slower-region signal fractions of 18.0\%, 24.9\%, 22.4\%, and 16.8\%, respectively.}
 \label{SIfig:aggregate_data}
\end{figure*}

Each dataset was fitted using the legacy monomer--dimer model without
an aggregate component. The initial profile and four later lane profiles
were fitted in full, giving 2,070 observations per dataset. All 17 model
parameters were free, using the same common initial guess and bounds
as in the preceding analysis. 

Figure~\ref{SIfig:aggregate_ratebias} summarizes parameter recovery.
The aggregate-free control recovered the generating parameters.
For the slowest aggregate species ($v_A/v_D=0.80$), the fitted
dissociation rate remained within 2\% of its true value for aggregate
signal fractions up to 20\%. At 30\%, the fit assigned substantial
signal to the aggregate peak while failing to reproduce the original
dimer peak, and $k_r$ was overestimated by 15.6\% (Fig~\ref{SIfig:aggregate_ratebias}A).

For $v_A/v_D=0.95$, the fitted rate remained within 3.6\% of its true
value through 10\% aggregate signal. At higher aggregate fractions,
the fit increasingly accommodated the aggregate peak at the expense
of the dimer profile, producing substantial kinetic bias (Fig.~\ref{SIfig:aggregate_profile}B\textit{ii}, C\textit{ii}).

For the strongest overlap ($v_A/v_D=0.99$), the aggregate contribution
primarily increased the apparent dimer signal (Fig.~\ref{SIfig:aggregate_profile}, row \textit{iii}). As the aggregate fraction increased, the fitted dissociation rate decreased, with
underestimation of 15.3\%, 35.7\%, and 53.9\% at 10\%, 20\%, and
30\% aggregate signal, respectively (Fig~\ref{SIfig:aggregate_ratebias}A).

Increasing aggregate signal also shifted the fitted monomer fraction
$\alpha$ (Fig~\ref{SIfig:aggregate_ratebias}B) and mass correction factor $\beta$ (Fig~\ref{SIfig:aggregate_ratebias}C), particularly when the aggregate
overlapped the dimer peak. The fitted monomer fraction decreased substantially when the aggregate
overlapped the dimer peak, while the fitted mass correction factor increased.
At 30\% aggregate signal, mass correction factors approached their upper bound
of unity, making the results sensitive to this constraint.
Representative profiles (Fig.~\ref{SIfig:aggregate_profile}iii) show that overlapping aggregate
signal can produce a visually close fit despite substantial kinetic
bias. 

These results demonstrate that a aggregate signal can significantly bias the reaction--diffusion--advection model depending on its amplitude and overlap with the dimer peak. Hence it is important to run the electrophoresis sufficiently longer to separate the dimer from the aggregate peak.

\begin{figure*}[h!]
 \centering
 \includegraphics[width=0.9\textwidth]{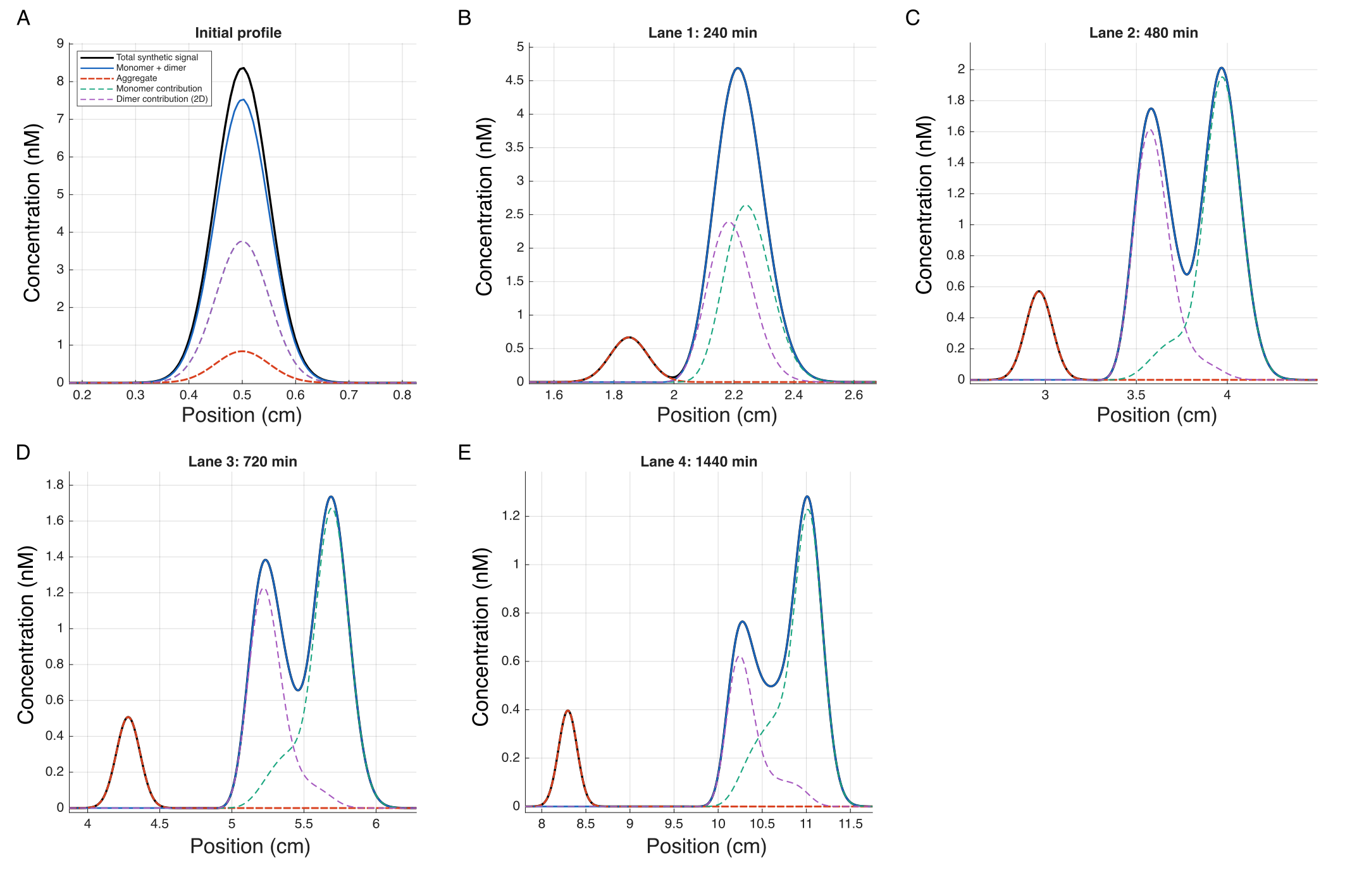}
 \caption{\textbf{Synthetic electrophoretic profiles with an
aggregate component.} (A) Initial profile and (B--E) profiles at 240, 480, 720, and
1440~min, respectively. The black solid curve shows the total
synthetic signal, and the blue solid curve shows the combined
monomer--dimer signal. Dashed curves indicate the aggregate
(red), monomer (green), and dimer (purple) contributions.
Profiles were generated with $k_r=10^{-5}$~s$^{-1}$,
$\alpha=0.5$, and $\beta=0.7$, $v_A/v_D = 0.80$, retaining the original lane-specific
monomer and dimer velocities. The slower aggregate species separates
from the monomer--dimer signal during migration. No measurement
noise was added.
 }
 \label{SIfig:aggregate_synthetic}
\end{figure*}

\begin{figure*}[h!]
 \centering
 \includegraphics[width=0.75\textwidth]{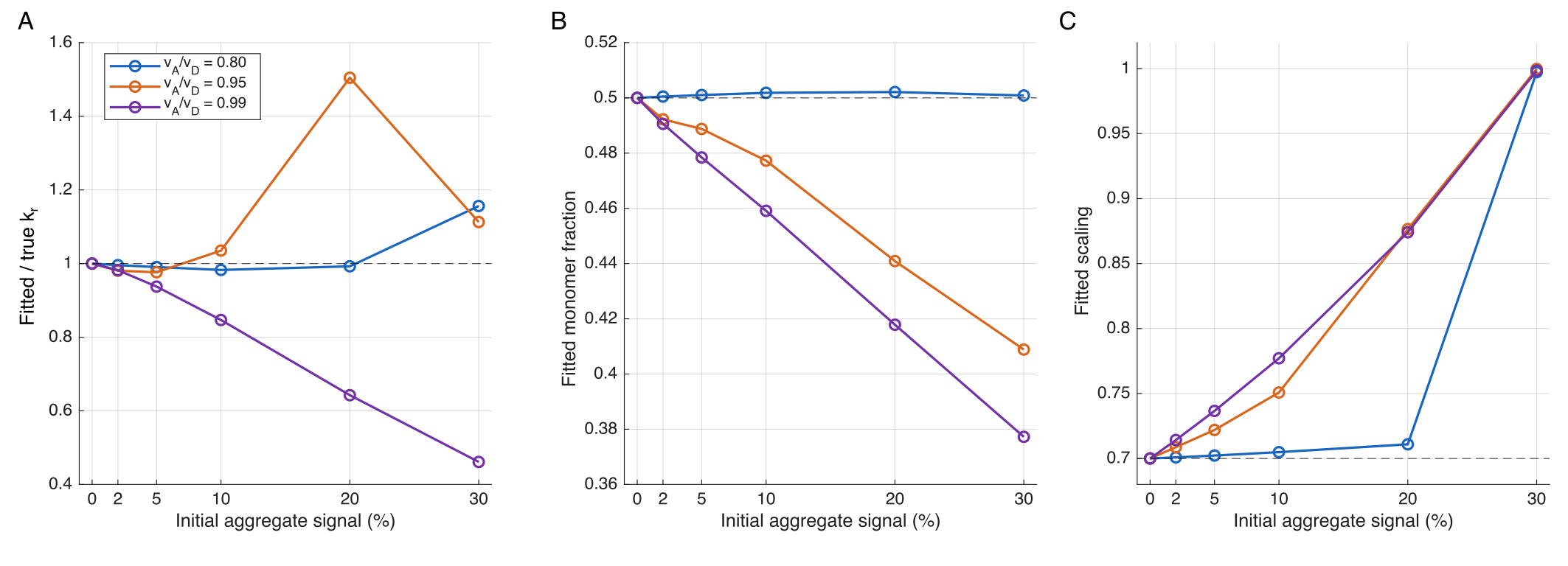}
 \caption{\textbf{Parameter recovery in the presence of unmodeled
    aggregates.} (A) Fitted-to-true dissociation-rate ratio,
    (B) fitted monomer fraction $\alpha$, and
    (C) fitted mass correction factor $\beta$, plotted against the initial
    aggregate signal fraction. Colors indicate aggregate-to-dimer
    velocity ratios $v_A/v_D=0.80$, $0.95$, and $0.99$, corresponding
    to increasing peak overlap. Dashed horizontal lines mark the
    generating values: $k_{r,\mathrm{fit}}/k_{r,\mathrm{true}}=1$,
    $\alpha=0.5$, and $\beta=0.7$. All datasets were noiseless and
    fitted using the two-species legacy model without an aggregate
    component. Lines connect the tested conditions to guide the eye.
 }
 \label{SIfig:aggregate_ratebias}
\end{figure*}

\begin{figure*}[h!]
 \centering
 \includegraphics[width=0.75\textwidth]{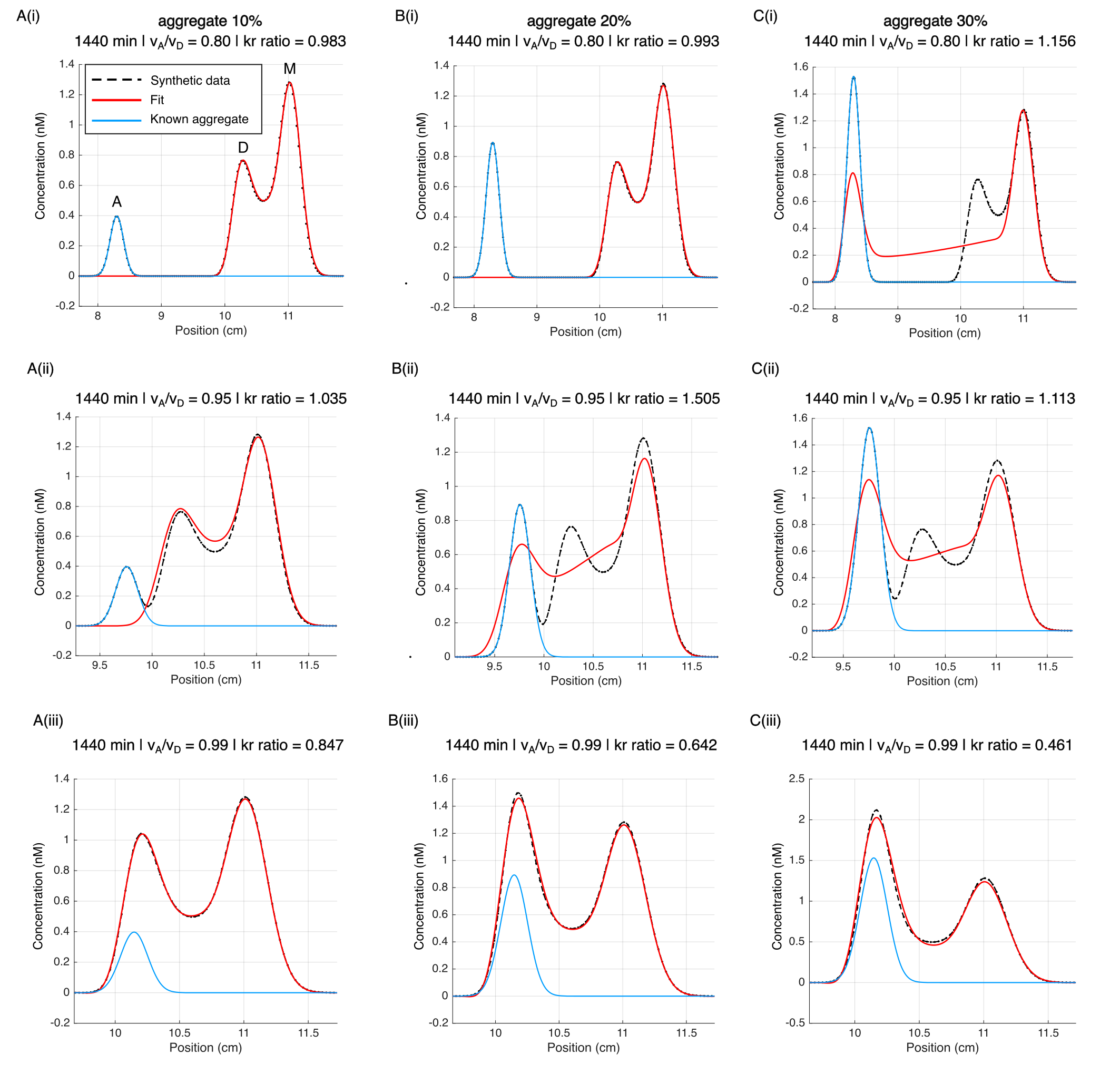}
 \caption{\textbf{Representative aggregate-containing profiles and
    two-species fits at 1440~min.}
    Columns A, B, and C show initial aggregate signal fractions of
    10\%, 20\%, and 30\%, respectively. Rows (\textit{i}), (\textit{ii}), and (\textit{iii})
    correspond to $v_A/v_D=0.80$, $0.95$, and $0.99$, respectively.
    Black dashed curves show the total noiseless synthetic signal,
    red curves show the fitted monomer--dimer profiles, and blue
    curves show the generating aggregate contribution.
    M, D, and A identify the monomer, dimer, and aggregate peaks.
    Panel titles report the fitted-to-true $k_r$ ratio.
    Although only the final-time profiles are displayed, each fit
    used the initial profile and all four later profiles in full.
    }
 \label{SIfig:aggregate_profile}
\end{figure*}

\clearpage

\clearpage
\section{Static light scattering measurements and analysis} \label{sec:SLS}

\subsection{Instrument, measurement protocol, and temperature jumps}
Static light scattering (SLS) measurements were performed using a DynaPro NanoStar II instrument (Wyatt Technology), which records scattered light at a fixed scattering angle of 90$^\circ$. 

To establish calibration curves, both the monomer and dimer standards were measured at 30$^\circ$C over a total monomer concentration range of 2.5--20~nM. 

For interaction measurements, reactive DNA origami monomers containing six overhangs were suspended at a total monomer concentration of 10~nM in a buffer containing 20~mM \ce{Mg^{2+}}. A detailed discussion on the sample preparation can be found in SI section~\ref{sec:methods}E. The scattering intensity of the reactive sample was monitored under a temperature-jump protocol designed to repeatedly dissociate and reassociate dimers. 

Specifically, the sample chamber was first maintained at 40$^\circ$C for 3~hours to fully dissociate the dimers. The temperature was then rapidly reduced to a target temperature (32, 30, 28, or 26$^\circ$C), where the sample was allowed to evolve for 3~hours while the scattering intensity was continuously recorded. Between successive measurements at different target temperatures, the sample was reheated to 40$^\circ$C for 3~hours to reset the system to the dissociated monomeric state before the next temperature jump.

\subsection{Equilibrium and kinetic analysis}
To calibrate the scattering response, we first prepared standard solutions containing either pure monomers or pure dimers, following the procedures previously described. The scattering intensity of the pure monomer standard was measured as a function of the total monomer (subunit) concentration, $\rho_\text{tot}$,  and fit using a linear relation:

\begin{equation}\label{eq:M_std}
R_\text{M} = a_\text{M}\rho_\text{tot} + b_\text{M}
\end{equation}

where $R_\text{M}$ is the scattering intensity of the pure monomer suspension, and $a_\text{M}$ and $b_\text{M}$ are fitting parameters. Similarly, the scattering intensity of the pure dimer standard was fit as:

\begin{equation}\label{eq:D_std}
R_\text{D} = a_\text{D}\frac{\rho_\text{tot}}{2} + b_\text{D}
\end{equation}

where $R_\text{D}$ is the scattering intensity of the pure dimer suspension, and $a_\text{D}$ and $b_\text{D}$ are fitting parameters.

Next, we measured the scattering intensity, $R_\mathrm{sample}$, of a reactive DNA origami sample containing six overhangs that reversibly self-associate into dimers under 20~mM \ce{MgCl2} conditions. At equilibrium, the reactive sample contains both monomers and dimers, such that its scattering intensity lies between the two limiting cases of pure monomer and pure dimer suspensions. Assuming linear superposition of the monomer and dimer contributions, the total scattering intensity can be written as:

\begin{equation}
\label{eq:sample}
R_\mathrm{sample} = (1-\alpha_D)R_\text{M} + \alpha_D R_\text{D}
\end{equation}

where $\alpha_D$ is the dimer completion fraction. Substituting Eqs.~\ref{eq:M_std} and \ref{eq:D_std} into Eq.~\ref{eq:sample} yields $\alpha_D$ for the reactive sample. The equilibrium monomer and dimer concentrations are then given by:

\begin{equation}
\rho_\text{M} = (1-\alpha_D)\rho_\text{tot}
\end{equation}

\begin{equation}
\rho_\text{D} = \frac{\alpha_D \rho_\text{tot}}{2}
\end{equation}

These concentrations were subsequently used to determine the standard Gibbs free energy of association and kinetic rate constants.

The reversible self-association of DNA origami monomers into dimers was modeled using the reaction:

\begin{equation}
2M \rightleftharpoons D
\end{equation}

where $M$ and $D$ denote monomers and dimers, respectively. 

The reversible dimerization kinetics were modeled using the rate equation:

\begin{equation} \label{eq:rate1}
\frac{d\rho_\text{D}}{dt}
=
k_{\mathrm{f}}\rho_\text{M}^2 - k_{\mathrm{r}}\rho_\text{D}
\end{equation}

where $k_{\mathrm{f}}$ and $k_{\mathrm{r}}$ are the forward association and reverse dissociation rate constants, respectively.


\subsubsection{Equilibrium Analysis}

At local equilibrium, the net reaction rate vanishes, i.e., 
\begin{equation}
  \frac{d\rho_\text{D}}{dt}
= 0  
\end{equation}

Hence, the association equilibrium constant is defined as:

\begin{equation} \label{eq:ka}
K_a = \frac{\rho_\text{D,eq}}{\rho_\text{M,eq}^2} = \frac{k_\text{f}}{k_\text{r}}
\end{equation}

where $\rho_\text{M,eq}$ and $\rho_\text{D,eq}$ are the equilibrium monomer and dimer concentrations, respectively. The standard Gibbs free energy of association was then calculated using:

\begin{equation} \label{eq:deltaG}
\Delta G_a^0 = -k_B T \ln(\Gamma K_a)
\end{equation}

where $k_B$ is the Boltzmann constant, $T$ is the absolute temperature, and $\Gamma$ is the standard reference concentration, taken to be 1~M, used to make the equilibrium constant dimensionless.

Using mass conservation,

\begin{equation} \label{eq:mass_cons1}
\rho_\text{tot} = \rho_\text{M} + 2\rho_\text{D}
\end{equation}

the equilibrium monomer and dimer concentrations were obtained directly from the experimentally measured dimer completion fraction, $\alpha_D$:

\begin{equation}
\rho_\text{M,eq} = (1-\alpha_D)\rho_\text{tot}
\end{equation}

\begin{equation}
\rho_\text{D,eq} = \frac{\alpha_D \rho_\text{tot}}{2}
\end{equation}

Substituting these concentrations into Eq.~\ref{eq:ka} and Eq.~\ref{eq:deltaG} yielded the equilibrium association constant and corresponding Gibbs free energy respectively.

During SLS experiment when we change the sample chamber temperature to the desired target temperature, we track the association process in real time, with detected scattering intensity, $R_\text{sample}(t)$ as shown in main figure~6B. Note that, $R_\text{sample}(t=\infty)$ indicates the scattering signal at equilibrium, which is the same as $R_\text{sample}$ mentioned in Eq.~\ref{eq:sample} and can be used to calculate $\Delta G_{a}^{0}$ of the sample following the methods described previously. 

\begin{figure*}[h!]
 \centering
 \includegraphics[width=0.5\textwidth]{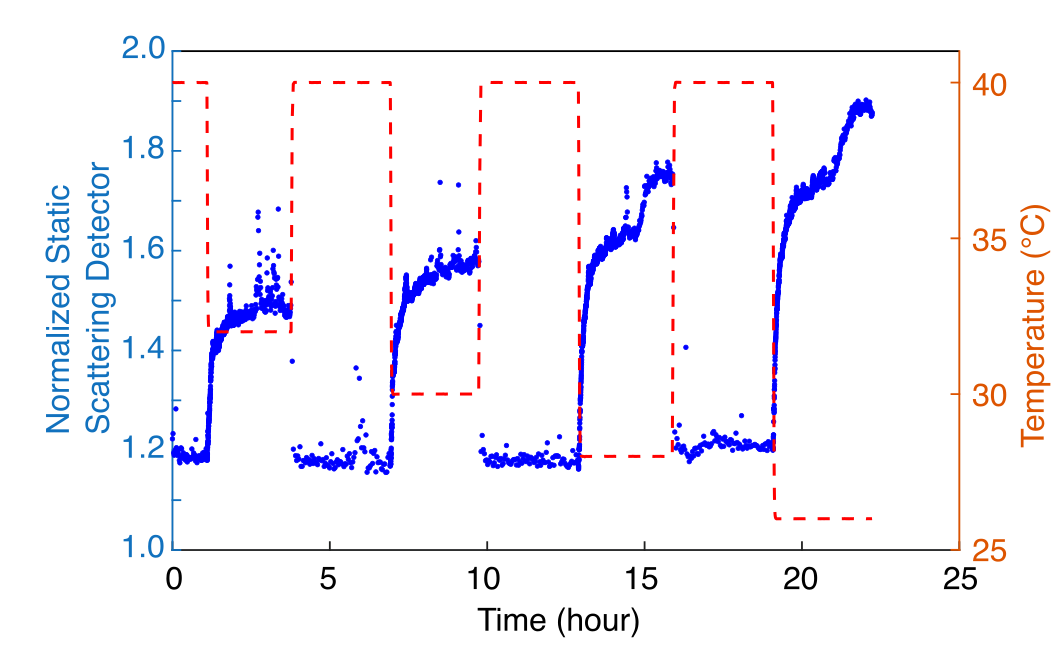}
 \caption{\textbf{Normalized scattering intensity collected from the reactive sample during a temperature-ramp protocol.} The normalized scattering intensity of the reactive DNA origami sample was monitored during sequential temperature jumps between 40$^\circ$C and lower target temperatures. At longer incubation times under 28$^\circ$C and 26$^\circ$C conditions, nonspecific aggregation begins to occur, leading to a pronounced increase in the scattering intensity signal.  
}
\label{SIfig:SLS_raw}
\end{figure*}

For samples maintained in the measurement chamber for longer than approximately 1.5 h at $28^\circ$C or $26^\circ$C, the scattering intensity exhibited a pronounced increase beyond the equilibrium level (less than 10\%) expected from the monomer--dimer association process (SI Fig.~\ref{SIfig:SLS_raw}). We attribute this late-time increase in scattering intensity to the formation of nonspecific aggregates. The delayed onset of the aggregation signal suggests that aggregate formation is governed by a secondary kinetic process, such as nucleation-limited aggregation or the gradual accumulation of aggregation-prone dimeric intermediates. In either case, aggregation becomes detectable only after a sufficient population of aggregation nuclei or aggregation-competent species has formed, resulting in the observed lag phase followed by a rapid increase in scattering intensity. Because the objective of the analysis was to quantify the thermodynamics of the specific monomer--dimer association reaction, data acquired after the onset of this secondary aggregation process were excluded. Only the scattering data collected prior to the observable aggregation regime were used for the Gibbs free-energy analysis.

\subsubsection{Kinetic Model}

At each time point, comparing $R_\text{sample}$ with the standard references ($R_\text{M}$ and $R_\text{D}$) and following the procedures detailed in Eqs. 72-76, the monomer concentration $\rho_\text{M}(t)$ and dimer concentration $\rho_\text{D}(t)$ in the sample were obtained as a function of time. 

Using equation~\ref{eq:rate1} and \ref{eq:mass_cons1}, the rate of change of monomer concentration can be expressed as

\begin{equation}
\frac{d\rho_\text{M}}{dt}
=
\left(
(\rho_\text{tot}-\rho_\text{M})\Gamma e^{\Delta G_a^0/k_BT}
-
2\rho_\text{M}^2
\right)k_\text{f}
\label{momomer_time}
\end{equation}

An analytical solution to this equation was used to fit the experimental time-course data:

\begin{equation} \label{eq:SLSanalytical}
\rho_\text{M}(t)
=
\frac{
a-\dfrac{b}{c}e^{-2k_{\mathrm{f}}(a-b)t}
}{
1-\dfrac{1}{c}e^{-2k_{\mathrm{f}}(a-b)t}
}
\end{equation}

where

\begin{equation}
a = \frac{-E+\sqrt{E^2+8\rho_\text{tot}E}}{4}
\end{equation}

\begin{equation}
b = \frac{-E-\sqrt{E^2+8\rho_\text{tot}E}}{4}
\end{equation}

\begin{equation}
c = \frac{\rho_\text{tot}-b}{\rho_\text{tot}-a}
\end{equation}

and

\begin{equation}
E = \Gamma e^{\Delta G_a^0/k_BT}
\end{equation}

\begin{figure*}[h!]
 \centering
 \includegraphics[width=\textwidth]{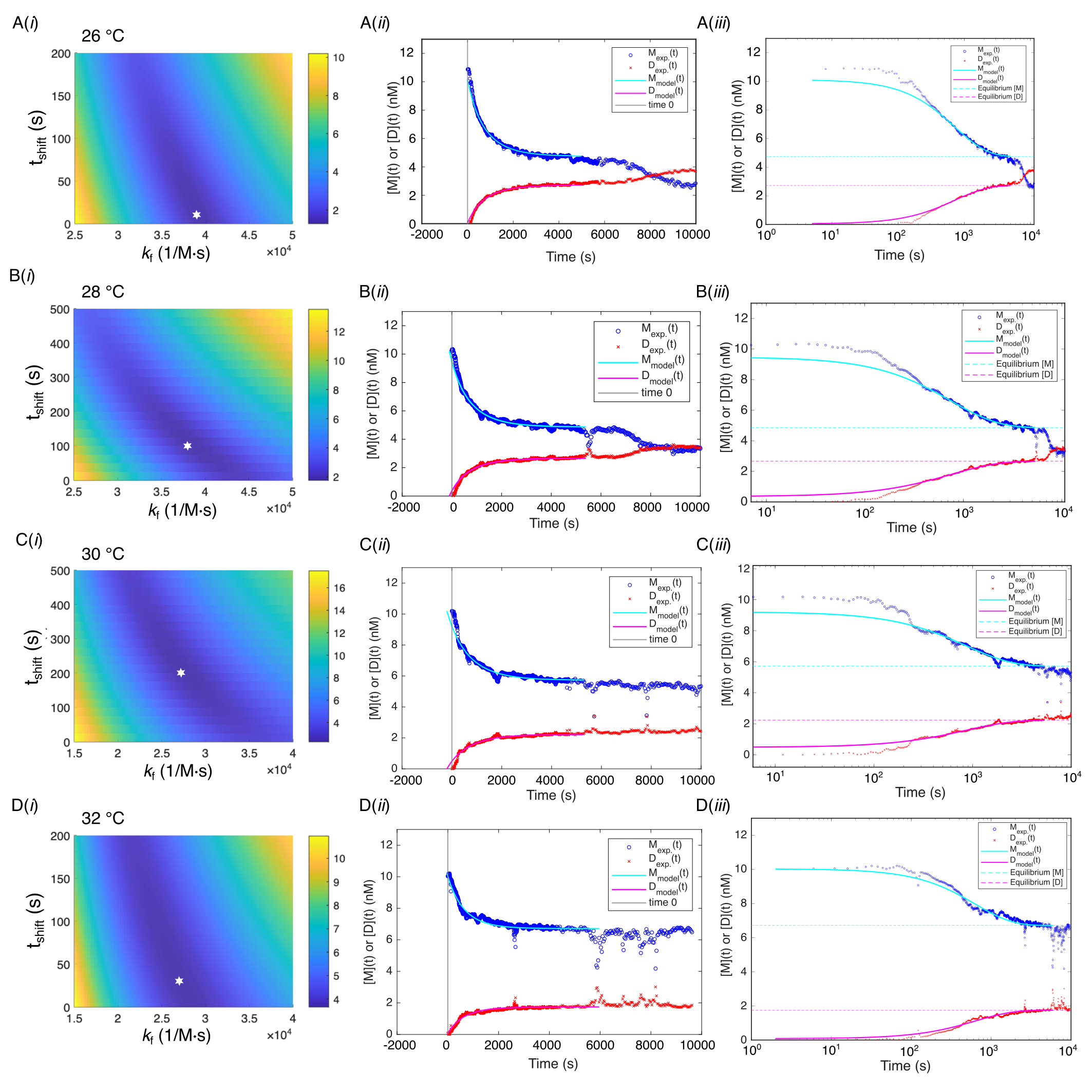}
 \caption{\textbf{Kinetic fitting of static light scattering data at different temperatures.} For each target temperature, the experimental data were fit using the analytical homodimer association model (Eqs.~\ref{eq:SLSanalytical}-\ref{eq:SLStshift}). \textit{(i)} Two-dimensional root mean square (RMS) fitting error landscape obtained by varying $t_{\mathrm{shift}}$ and $k_{\mathrm{f}}$, where the star marker indicates the global minimum of the least-squares error. \textit{(ii)} Time evolution of the monomer and dimer concentrations together with the corresponding least-squares fit on a linear time scale. \textit{(iii)} Same data and fits shown on a logarithmic time scale to highlight the early-stage association dynamics. Results are shown for target temperatures of 26$^\circ$C (A), 28$^\circ$C (B), 30$^\circ$C (C), and 32$^\circ$C (D). 
 }
 \label{SIfig:SLS_fit}
\end{figure*}

The experimental monomer concentration as a function of time~(Eq.~\ref{momomer_time}) was fit using nonlinear least-squares regression to determine $k_{\mathrm{f}}$ (SI Fig.~\ref{SIfig:SLS_fit}). The dissociation rate constant was subsequently obtained from the thermodynamic relation, Eq.~\ref{eq:ka}. 

\subsubsection{Time-Shift Parameter ($t_{\mathrm{shift}}$)}

In practice, there exists a finite time lag between the actual temperature of the sample inside the cuvette and the measured temperature of the cuvette, which is taken outside the sample containing cuvette. Furthermore, the temperature transition from 40$^\circ$C to the target quench temperature is not instantaneous. For example, when the chamber temperature is rapidly lowered from 40$^\circ$C to 32$^\circ$C, the sample begins cooling gradually and the association reaction has already partially progressed toward equilibrium before the target temperature is fully reached. 

To account for this non-instantaneous thermal equilibration and the associated early-stage reaction progress, a time-shift parameter, $t_{\mathrm{shift}}$, was introduced into the kinetic fitting model.


Instead of fitting the experimental data directly using $\rho_\text{M}(t)$, the model used:

\begin{equation} \label{eq:SLStshift}
\rho_\text{M,fit}(t)
=
\rho_\text{M}(t+t_{\mathrm{shift}})
\end{equation}


Here, \(t=0\) is the time at which the sample chamber reaches the target temperature. The time shift \(t_{\mathrm{shift}}\) accounts for association that occurs during cooling before this reference time. At each target temperature, we fixed \(\Delta G_a^0\) at the value obtained from the equilibrium scattering plateau and jointly fitted \(k_f\) and \(t_{\mathrm{shift}}\) by minimizing the sum of squared residuals between the measured and modeled monomer concentrations. We then calculated \(k_r\) from the fitted \(k_f\) and the equilibrium association constant using Eq.~\ref{eq:ka}.

\clearpage


\clearpage

\section{Secondary tests and physical interpretation} \label{sec:secondary_test}

\subsection{Effect of Agarose Concentration on Parameter Estimation}

\begin{figure*}[h!]
 \centering
 \includegraphics[width=\textwidth]{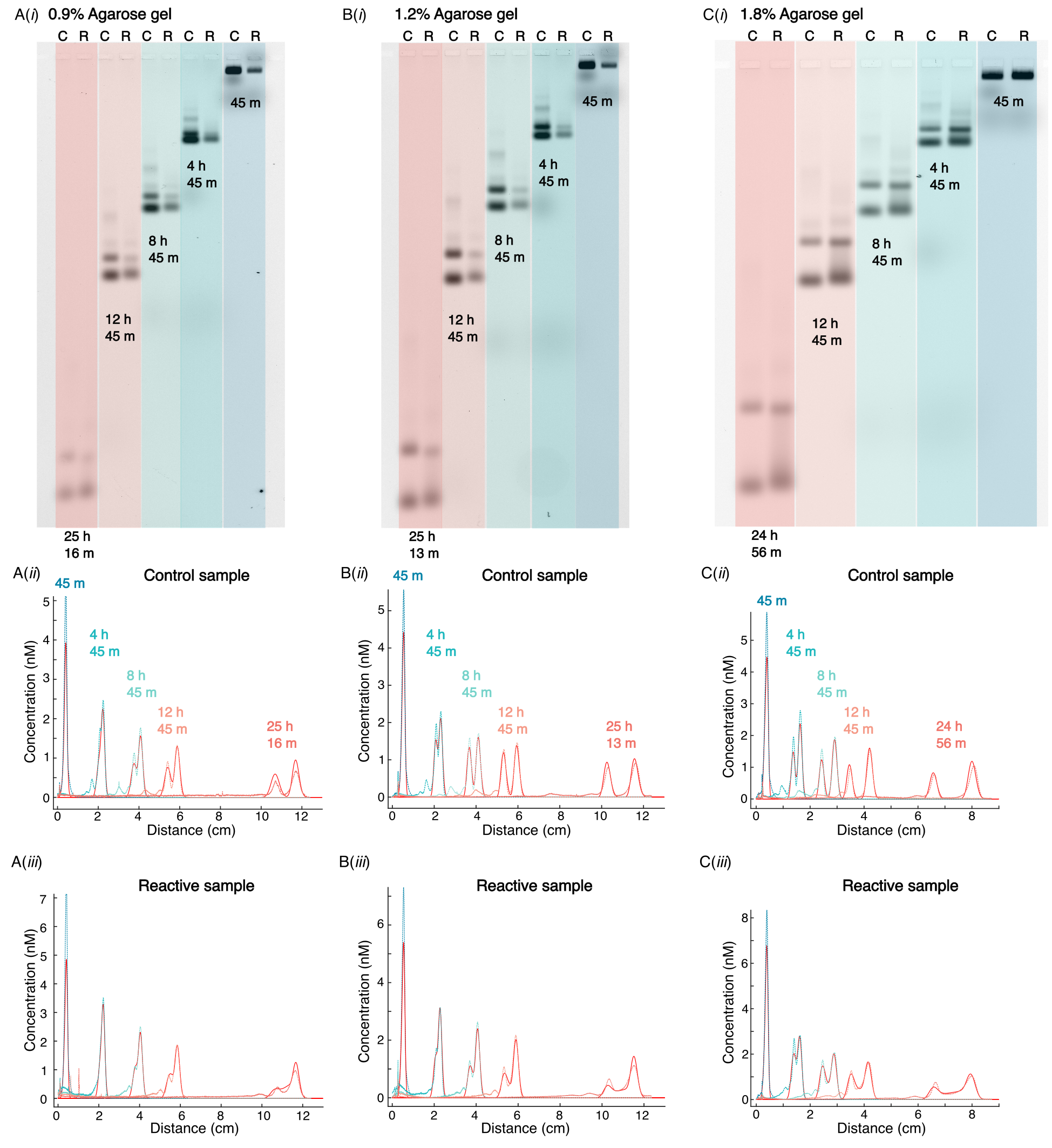}
 \caption{\textbf{Load and run gel electrophoresis at different agarose concentration.} Gel electrophoresis of control [C] and reactive [R] samples at 50~V, $30^{\circ}$C for different agarose concentrations (w/w) including 0.9\% (A), 1.2\% (B) and 1.8\% (C). Data for 1.5\% w/w agarose concentration is included in Fig.~5 in the main text. The image of the gel for each concentration is shown in (\textit{i}). The corresponding intensity profiles and their fits for the control and reactive samples are shown in (\textit{ii}) and (\textit{iii}) respectively. Dotted lines represent experimental data and solid line (red) denotes the fitted result.
}
 \label{SIfig:agarose}
\end{figure*}

To evaluate whether the reaction--diffusion--advection model can reliably extract the intrinsic thermodynamic parameters of reversible DNA origami association under different transport conditions, electrophoretic experiments were performed using agarose concentrations ranging from 0.9\% to 1.8\% (w/w) (Fig.~\ref{SIfig:agarose}(\textit{i})). All experiments were conducted under identical operating conditions (30$^\circ$C, 50 V and 20~mM Mg$^{2+}$ concentration). For each agarose concentration, monomer and dimer control samples were first analyzed to determine the corresponding transport parameters (Fig.~\ref{SIfig:agarose}(\textit{ii}). The fitted monomer and dimer diffusion coefficients ($D_M$ and $D_D$) together with the electrophoretic velocities ($v_M$ and $v_D$) were subsequently used as the initial guesses for fitting the reactive samples (Fig.~\ref{SIfig:agarose}(\textit{iii}). The resulting fitted parameters are summarized in Table~\ref{table:agarose}.

The fitted standard free energy of association, $\Delta G_a^0$, remains nearly constant over the investigated agarose concentration range (0.9--1.8\%), varying only from $-17.9$ to $-18.5~k_\mathrm{B}T$. Since all experiments were performed at the same temperature ($30^{\circ}\mathrm{C}$) and the samples were pre-equilibrated prior to electrophoresis, the equilibrium free energy is expected to be independent of agarose concentration. The model predicts values within approximately $0.6~k_\mathrm{B}T$ (about 3\%) of one another, demonstrating that our framework reliably recovers the equilibrium thermodynamics despite changes in the agarose concentration.

In contrast, the fitted association and dissociation rate constants exhibit greater variability. Both $k_f$ and $k_r$ differ by up to approximately a factor of two. In principle, changes in agarose concentration alter the pore size and local environment experienced by the DNA origami structures, which could influence the effective reaction kinetics. Jayawardena \emph{et al.} reported that the average pore diameter decreases from approximately 230~nm at 1\% agarose to 150~nm at 2\% agarose~\cite{jayawardena2023evaluation}. These pore sizes exceed the characteristic dimensions of the assembled DNA origami dimer. Larger pores (lower agarose concentration) may facilitate molecular encounters and increase the apparent reaction rates. The fitted association rate constant \(k_f\) was highest at 1.5\% agarose, whereas the fitted dissociation rate constant \(k_r\) was highest at 0.9\%. Neither rate showed a monotonic trend with agarose concentration. Because only the 1.5\% condition was replicated, additional measurements are needed to determine whether the observed differences reflect an effect of agarose concentration or experimental variability.

As expected, increasing the agarose-concentration produced a systematic decrease in electrophoretic mobility. The fitted monomer velocity decreased from $12.7 \times 10^{-5}$ to $8.6 \times 10^{-5}~\mathrm{cm\,s^{-1}}$, while the dimer velocity decreases from $11.8 \times 10^{-5}$ to $7.2 \times 10^{-5}~\mathrm{cm\,s^{-1}}$ over the investigated agarose concentration range. These trends are consistent with the increased hydrodynamic resistance of a denser agarose network, which slows the migration of both species.

In contrast, the fitted diffusion coefficients exhibit a relatively weak dependence on agarose concentration. The dimer diffusion coefficient reaches the upper fitting bound for all four datasets, while the monomer diffusion coefficient reaches the lower fitting bound for the 0.9\% agarose gel. These observations suggest the limitation of the reaction-diffusion-advection model to accurately predict the diffusion coefficients. 

Overall, these results demonstrate that the reaction-diffusion-advection framework robustly recovers a consistent equilibrium free energy despite substantial changes in electrophoretic transport arising from variations in agarose concentration. The systematic decrease in migration velocity with increasing gel concentration agrees with the expected physical behavior, while the larger variability in the kinetic parameters highlights the need for additional replicate experiments.

\begin{table}[h!]
\centering
\begin{tabular}{|c|c|c|c|c|c|c|c|} 
\hline
C\textsubscript{agarose} & $\Delta G_{a}^{0}$ & $k_{f}$ & $k_{r}$ & $D_M$ & $D_D$ & $v_M$ & $v_D$ \\
\hline
(w/w) & (k\textsubscript{B}T) &  ($10^{3}$ M\textsuperscript{-1}s\textsuperscript{-1}) &  ($10^{-5}$ s\textsuperscript{-1}) & ($10^{-7}$ cm\textsuperscript{2}/s) & ($10^{-7}$ cm\textsuperscript{2}/s) & ($10^{-5}$ cm/s) & ($10^{-5}$ cm/s) \\
\hline
0.9\% & -18.2 & 1.2 & 1.5 & 0.8$^{\dag}$ & 1.8$^{\ast}$ & 12.7 & 11.8 \\
\hline
1.2\% & -17.9 & 0.6 & 1.0 & 1.1 & 1.5$^{\ast}$ & 12.3 & 11.2 \\
\hline
1.5\% & -18.4 & 1.3 & 1.1 & 1.1 & 1.5$^{\ast}$ & 10.5 & 9.4 \\
\hline
1.8\% & -18.5 & 1.2 & 1.1 & 1.2 & 1.2$^{\ast}$ & 8.6 & 7.2 \\
\hline
\end{tabular}

\caption{\textbf{Fitted results at different agarose concentrations.} One experiment performed for 0.9\%, 1.2\% and 1.8\% agarose concentration (SI Fig.~\ref{SIfig:agarose}) while the experiment for 1.5\% is repeated (Fig.~5C). The ${\ast}$ and ${\dag}$ symbols represent the upper bound and lower bound of the fitting range respectively. }
\label{table:agarose}
\end{table}

\clearpage

\subsection{Configurational penalties and gel-induced kinetic slowdown} 

DINAMelt two-state hybridization calculations for the six 6-nt sticky-end duplexes in the reversible interface give an isolated-duplex hybridization free energy of approximately
\[
\Delta G_{\mathrm{hyb}}
\simeq -28~\mathrm{kcal\,mol^{-1}}
\simeq -46\,k_BT
\]
at $30^\circ\mathrm{C}$ (SI section~\ref{sec:methods}B). The measured origami-scale association free energy (main Fig. 7A) is instead approximately
\[
\Delta G_{\mathrm{origami}}
\simeq -18\,k_BT .
\]
The difference,
\[
\Delta G_{\mathrm{penalty}}
=
\Delta G_{\mathrm{origami}}
-
\Delta G_{\mathrm{hyb}}
\simeq +28\,k_BT ,
\]
represents the non-hybridization penalty associated with forming a dimer from two large DNA origami monomers. This penalty includes loss of translational and rotational entropy, electrostatic and steric repulsion, elastic strain, imperfect registry of the binding edge, and the fact that not all six sticky-end duplexes need be simultaneously formed (see main text section~IVE).

A rough estimate shows that ordinary rigid-body capture entropy accounts for only part of this penalty. If productive binding requires the two origami to lie within a translational capture volume
\[
V_{\mathrm{bind}} \sim L_1 L_2 \delta ,
\]
with $L_1\sim 5~\mathrm{nm}$, $L_2\sim 5~\mathrm{nm}$, and $\delta\sim 1~\mathrm{nm}$, then
\[
V_{\mathrm{bind}}\sim 25~\mathrm{nm^3}.
\]
The standard-state volume for a 1 M reference concentration is
\[
V^\circ = \frac{1}{N_A C^\circ}
\simeq 1.66~\mathrm{nm^3}.
\]
If productive binding also requires alignment within angular tolerances of order $\theta\sim 10^\circ=0.17~\mathrm{rad}$ for three rotational degrees of freedom, the orientational probability is approximately
\[
p_\Omega \sim \frac{\theta^3}{8\pi^2}
\simeq 6\times 10^{-5}.
\]
The corresponding configurational free-energy penalty is
\[
\frac{\Delta G_{\mathrm{conf}}}{k_BT}
=
-\ln\left[
\frac{V_{\mathrm{bind}}}{V^\circ}p_\Omega
\right]
\simeq
7 .
\]
Changing the capture dimensions or angular tolerance within reasonable ranges gives a penalty of order $5$--$12\,k_BT$, still smaller than the approximately $28\,k_BT$ difference between isolated sticky-end hybridization and the measured origami association free energy. Thus, the measured association free energy cannot be explained by duplex hybridization plus simple rigid-body translational and rotational entropy alone. Additional penalties from tether geometry, inter-origami electrostatics, strain, incomplete simultaneous hybridization, and multivalent-fraying effects are likely important.

The gel-induced kinetic slowdown can be estimated separately. The zero-field diffusion coefficient in the gel is reduced relative to solution by a factor of approximately $3$--$4$, whereas the measured association rate is reduced by roughly $10$--$20$. Writing
\[
\frac{k_{\mathrm{on}}^{\mathrm{gel}}}{k_{\mathrm{on}}^{\mathrm{sol}}}
=
\frac{D_0^{\mathrm{gel}}}{D^{\mathrm{sol}}}\,\chi ,
\]
where $D_0^{\mathrm{gel}}$ is the zero-field gel diffusivity and $\chi$ is a non-diffusive confinement factor, gives
\[
\chi
\sim
\frac{1/10\text{--}1/20}{1/3\text{--}1/4}
\sim
0.2\text{--}0.3.
\]
Thus, reduced translational diffusion accounts for only part of the gel-induced association slowdown. The remaining factor is consistent with reduced orientational sampling, restricted pore accessibility, and transient interactions with the agarose network. The finite-field diffusion coefficient inferred from electrophoretic band broadening is not used in this estimate because it contains longitudinal dispersion caused by migration through heterogeneous streamlines and does not represent enhanced microscopic encounter diffusion.

\bibliography{main.bib}